\pdfoutput=1 %
\documentclass[11pt]{article}
\usepackage[font=libertinus, citestyle=numeric]{kurbanlab}

\DeclareAffiliation{hbku}{%
  College of Science and Engineering, Hamad Bin Khalifa University, Doha, Qatar}

\DeclareAffiliation{tamu}{%
  Department of Computer and Electrical Engineering,
  Texas A\&M University, College Station, TX, USA}

\DeclareAffiliation{iub}{%
  Luddy School of Informatics, Computing, and Engineering,
  Indiana University, Bloomington, IN, USA}

\DeclareAffiliation{uis}{%
  Department of Computer Science, University of Illinois Springfield, Springfield, IL, USA}

\ExplSyntaxOn
\RenewDocumentCommand \KILprintauthors {}
  { \seq_use:Nnnn \g_kil_author_seq { ~and~ } { ,~ } { ,~and~ } }
\ExplSyntaxOff

\usepackage{pifont}
\usepackage{xspace}
\Crefname{section}{Section}{Sections}
\Crefname{figure}{Figure}{Figures}
\Crefname{table}{Table}{Tables}
\Crefname{equation}{Equation}{Equations}
\Crefname{appendix}{Appendix}{Appendices}
\crefname{appendix}{Appendix}{Appendices}
\crefname{subappendix}{Appendix}{Appendices}
\Crefname{subappendix}{Appendix}{Appendices}
\crefname{subsubappendix}{Appendix}{Appendices}
\Crefname{subsubappendix}{Appendix}{Appendices}

\definecolor{pendred}{RGB}{196,30,30}

\newcommand{\GHURL}{https://github.com/KurbanIntelligenceLab/phantom}
\usetikzlibrary{svg.path}
\newcommand{\ghlogo}[2]{{\tikz[x=1pt,y=1pt,baseline={([yshift=-0.5ex]current bounding box.center)}]{\begin{scope}[scale=#1/24,yscale=-1]\fill[#2] svg {M 12.5 .75 C 6.146 .75 1 5.896 1 12.25 c 0 5.089 3.292 9.387 7.863 10.91 .575 .101 .79 -.244 .79 -.546 0 -.273 -.014 -1.178 -.014 -2.142 -2.889 .532 -3.636 -.704 -3.866 -1.35 -.13 -.331 -.69 -1.352 -1.18 -1.625 -.402 -.216 -.977 -.748 -.014 -.762 .906 -.014 1.553 .834 1.769 1.179 1.035 1.74 2.688 1.25 3.349 .948 .1 -.747 .402 -1.25 .733 -1.538 -2.559 -.287 -5.232 -1.279 -5.232 -5.678 0 -1.25 .445 -2.285 1.178 -3.09 -.115 -.288 -.517 -1.467 .115 -3.048 0 0 .963 -.302 3.163 1.179 .92 -.259 1.897 -.388 2.875 -.388 .977 0 1.955 .13 2.875 .388 2.2 -1.495 3.162 -1.179 3.162 -1.179 .633 1.581 .23 2.76 .115 3.048 .733 .805 1.179 1.825 1.179 3.09 0 4.413 -2.688 5.39 -5.247 5.678 .417 .36 .776 1.05 .776 2.128 0 1.538 -.014 2.774 -.014 3.162 0 .302 .216 .662 .79 .547 C 20.709 21.637 24 17.324 24 12.25 24 5.896 18.854 .75 12.5 .75 Z};\end{scope}}}}

\definecolor{ghdark}{HTML}{24292F}

\newcommand{\Prob}{\mathbb{P}}
\newcommand{\eps}{\varepsilon}

\newcommand{\clipdet}{CLIP-LP\xspace}
\newcommand{\restrav}{ReStraV\xspace}
\newcommand{\flowts}{Flow-TS\xspace}
\newcommand{\cliph}{CLIP-LP$\circ$H.264\xspace}
\newcommand{\codecmv}{Codec-MV\xspace}
\newcommand{\mvcnn}{MV-CNN\xspace}
\newcommand{\mvmob}{MV-MobileNet\xspace}
\newcommand{\fusl}{Fusion-LR\xspace}
\newcommand{\fusor}{Fusion-OR\xspace}
\newcommand{\stream}{STREAM\xspace}
\newcommand{\streammv}{STREAM-MV\xspace}
\newcommand{\gvb}{GenVidBench\xspace}
\newcommand{\aigvd}{AIGVDBench\xspace}
\newcommand{\cmark}{\ding{51}}
\newcommand{\xmark}{\ding{55}}
\newcommand{\para}[1]{\noindent\textbf{#1}\hspace{0.5em}}

\makeatletter
\newenvironment{llmusage}{\KIL@back{LLM usage statement}}{\par\addvspace{4pt}}
\makeatother

\title{Phantom Robustness: Gradient Evaluations Give False Assurance for Motion-Vector Detectors of AI-Generated Video}
\RunningTitle{Phantom robustness in motion-vector detectors}

\Author[orcid=0009-0001-0798-1361]{Mert Onur Cakiroglu}{iub}
\Author[orcid=0000-0001-7774-4604]{Elham Buxton}{uis}
\Author[orcid=0000-0001-9091-0240]{Mehmet Dalkilic}{iub}
\Author[corresponding=hkurban@hbku.edu.qa, orcid=0000-0003-3142-2866]{Hasan Kurban}{hbku}

\CodeURL{https://github.com/KurbanIntelligenceLab/phantom}

\begin{document}
\maketitle
\vspace{6pt}{\centering
\href{\GHURL}{\tcbox[on line,enhanced,arc=6.5pt,left=5.5pt,right=6.5pt,top=2.5pt,bottom=2.5pt,colback=ghdark,
  colframe=ghdark,boxrule=0pt,drop fuzzy shadow=black!25]{%
  \ghlogo{8.5pt}{white}\hspace{0.35em}{\kilsemi\footnotesize\color{white}GitHub}}}\par}\vspace{-6pt}
\begin{abstract}
Platforms screen uploads with detectors of AI-generated video, which adversaries evade by altering clips. Detectors
that read a video codec's motion vectors are cheap enough to screen every upload. Their robustness is measured with
gradient attacks through a differentiable proxy of the codec. We show that this evidence gives false assurance. On the motion-vector branch of a recent
detector, the standard evaluation reports that 50\% of flagged clips stay
flagged when each pixel may change by one gray level. A search that reads only the scores leaves
14\% with 1{,}000 uploads per clip, and all our attacks leave
0\%. The cause is the proxy's direction. On this detector, every proxy that we built lowers
the score about as much as its negation, so each checked clip is a lottery ticket. The gap follows the
proxy, not the codec. It appears on a differentiable detector given an equally poor proxy, and it vanishes on a
quantizing detector with an accurate proxy. If a platform parses uploads instead of re-encoding them, choosing
the encoder's settings evades 48\% to 100\% of flagged clips without
optimization. Our odds test measures a proxy's direction before any attack, with about 330 queries per clip. Its
verdicts, frozen in advance, held on two detectors. A robustness number measured through a proxy is only as
trustworthy as the proxy's direction.
\par Code and weights: \url{\GHURL}
\end{abstract}

\printkeywords
\begin{figure}[!t]
\centering
\includegraphics[width=0.72\columnwidth]{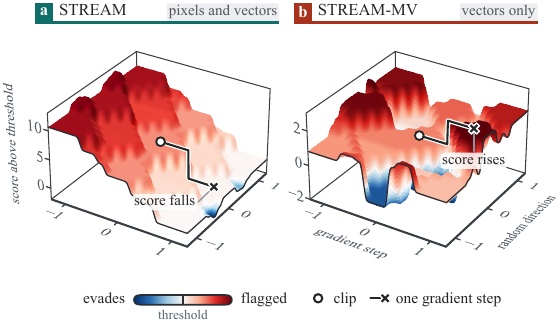}
\caption{\textbf{Why a gradient evaluation misses evasions.} The detector's score around one flagged \gvb clip, on the
plane spanned by a gradient step at $1/255$ and a random direction, smoothed for display. The score stays flat over
many changes and then jumps. (a)~On \stream, which also reads pixels, the gradient step lowers the score. (b)~On
\streammv, which reads only motion vectors, the same step raises it, while clips nearby evade.}
\label{fig:landscape3d}
\end{figure}

\begin{figure*}[t]
\centering
\includegraphics[width=\textwidth]{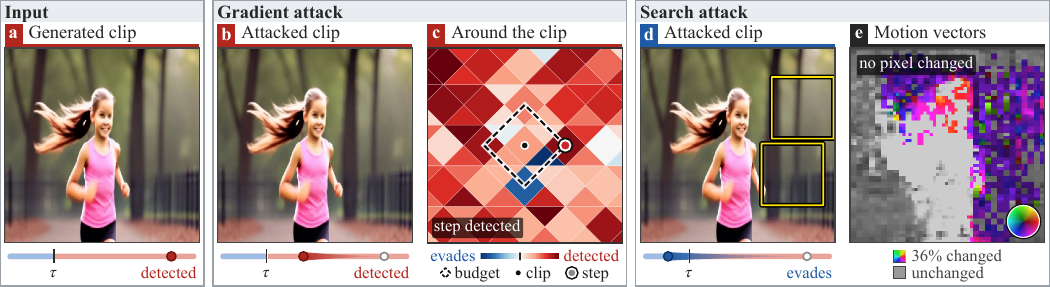}
\caption{\textbf{Phantom robustness on one clip.} A generated \gvb clip against \streammv, attacked within one gray
level per pixel ($1/255$). Gauges show the score against the threshold $\tau$, with an open dot
for the clean clip. (a)~The clip. (b)~A gradient attack leaves it detected. (c)~Scores on a plane through the attack's
step and a random direction (blue evades, dashed budget), where the step misses the evading points. (d)~A search attack
evades by changing the outlined pixels. (e)~Motion vectors that changed in a frame that the search left untouched.}
\label{fig:teaser}
\end{figure*}

\section{Introduction}
\label{sec:intro}

Video generators such as HunyuanVideo~\cite{kong2024hunyuanvideo} and Wan~\cite{wan2025wan} now produce clips that
viewers struggle to tell from real footage. An adversary can upload such clips to a video platform as real, for
misinformation or fraud. The EU AI Act requires that deepfakes be disclosed~\cite{euaiact2024}, but this adversary does
not disclose, and invisible provenance markers can be stripped. Meta has said that it is developing classifiers that
detect generated content without such markers~\cite{meta2024labeling}. Such a \emph{detector} flags an upload as
generated when its score reaches a threshold. The adversary alters a generated clip before upload to push its score
below the threshold, so that it \emph{evades} the detector.

Detectors that read a video codec's \emph{motion vectors} are attractive for this
task~\cite{gronquist2024efficient,zhu2026beyond,cakiroglu2026detect}. Motion vectors are the per-block displacements
that an encoder estimates during compression. A platform can read them from an uploaded stream without decoding it,
which makes such detectors cheap enough to screen every upload~\cite{wu2018compressed}. Motion features have even been
argued to resist adversarial perturbations by design~\cite{prashnani2025generalizable}. They come from the encoder's
motion search, a discrete search without a gradient.

A platform needs evidence that a detector resists evasion, and robustness evaluations provide it. They attack generated
clips that the detector flags and report its \emph{robust accuracy}, the share of these clips that it still flags. We
audited 27 published robustness evaluations of forensic detectors (\cref{supp:audit}). Most run gradient attacks such as
projected gradient descent (PGD)~\cite{madry2018towards} and Auto-PGD (APGD)~\cite{croce2020reliable}, which step the
pixels down the gradient of the score. For a stage without a gradient, such as a codec, the accepted remedy is the
backward-pass differentiable approximation (BPDA)~\cite{athalye2018obfuscated}. It takes gradients through a
differentiable stand-in for the stage, called a \emph{proxy}. This rests on one assumption. Stepping along the proxy's
gradient must lower the detector's real score more than stepping against it. We then say that the proxy has a
\emph{direction}. Of the 5 that attack through such a stage, 3 run no
query-based attack and 2 only estimate the gradient from scores. None attacks a motion-vector detector.

\emph{We show that at a codec's motion search, this evidence gives false assurance.} We study four motion-vector
detectors on two benchmarks, \gvb~\cite{ni2026genvidbench} and \aigvd~\cite{ma2026your}. A \emph{standard gradient
evaluation} runs PGD and APGD through every proxy that we built, including standard BPDA, and keeps the best result per
clip. When each 8-bit pixel value may change by one gray level ($1/255$), \streammv, the motion-vector branch of a
recent compressed-domain detector~\cite{zhu2026beyond}, still flags 50\% of its flagged \gvb
clips under this evaluation (\cref{fig:teaser}). Square~\cite{andriushchenko2020square}, a search that reads only the
detector's scores, leaves 14\% with 1{,}000 queries per clip, and all our attacks
together leave 0\%. More gradient effort does not close the gap. PGD that checks 1{,}000
iterates per proxy leaves 46\%, close to the 55\% that
1{,}000 random perturbations of the clip leave. Natural evolution strategies (NES)~\cite{ilyas2018black}, the query
attack that published video evaluations run, removes at most 19\% of the gap. The evaluation also
misleads design. It rates \streammv at 50\% and the full detector \stream, which adds pixel
inputs, at 2\%, as if dropping the pixels bought robustness, yet all attacks leave
0\% and 2\%. We call robustness that a gradient
evaluation reports but a search removes \emph{phantom robustness}.

The cause is the proxy's direction, not the codec's lack of a gradient. Every proxy that we built for \streammv, from a
differentiable motion search to a surrogate trained on the detector's scores, lowers the score about as much as its
negation. Without a direction, each attacked clip that the detector checks is no better than a random perturbation, a
lottery ticket (\cref{fig:landscape3d}). A clip's \emph{headroom} is how far its score lies above the threshold, in units
of how much random noise moves it. A standard evaluation buys about 60 tickets per proxy, too few to reach the median
flagged \streammv clip, whose headroom is 3.8. A search escapes the lottery because it keeps each
change that lowers the score. The gap follows the proxy. A differentiable detector attacked through an equally poor
proxy shows it too, and a detector behind a nondifferentiable JPEG stage, whose proxy has a direction, does not.

The phantom is open to real attackers. An attacker who reads the detector's scores, as commercial detection services
return them~\cite{hive2026docs,realitydefender2026docs}, evades most flagged clips of three of our four detectors with
1{,}000 uploads per clip, and most of the fourth's with 10{,}000. The cheapness of these detectors opens a second path.
A platform that parses uploaded streams instead of re-encoding them lets the attacker choose the encoder's settings.
Trying standard settings evades 48\% to 100\% of the flagged clips on all
8 detector and benchmark pairs, without changing a pixel. Re-encoding uploads removes this
path, and hiding scores weakens the first.

Evaluators can see the problem before attacking. Our \emph{odds test} measures each proxy's direction and the clips'
headroom with about 330 queries per clip and decides whether to trust a gradient evaluation. We froze its verdicts
before attacking two detectors. It flagged \mvmob, where the searches then evaded 13\% and
15\% of the flagged clips that gradient attacks could not. It trusted the JPEG
detector, which we held out while designing the test, and gradient attacks indeed evaded every flagged clip.
Nondifferentiability is therefore the wrong warning sign, and the proxy's direction is the right one. We make three
contributions.
\begin{itemize}[leftmargin=*,itemsep=1pt,topsep=2pt]
\item \textbf{False assurance and who can exploit it} (\cref{sec:phantom,sec:attackers}). On four motion-vector
detectors and two benchmarks, gradient evaluations report robustness that searches remove, most on \streammv and
\mvmob. We measure what remains against attackers with scores, labels, a copy of the detector, or control of the stream.
\item \textbf{Its cause} (\cref{sec:why}). No proxy that we built for the motion search has more than a weak direction.
A lottery model explains what gradient attacks still achieve, and keeping gains explains why searches escape it.
\item \textbf{A test and a reporting rule} (\cref{sec:protocol}). The odds test measures a proxy's direction before any
attack, and its frozen verdicts held on a flagged and on a trusted held-out detector. We recommend reporting the
direction next to every robustness number measured through a proxy.
\end{itemize}
A robustness number measured through a proxy is only as trustworthy as the proxy's direction.

\section{System and Threat Model}
\label{sec:threat}

\para{The platform.} A platform screens each upload with one detector before publishing it. For a detector with a
codec stage, the platform has two choices. It can re-encode the upload with fixed settings, so that every adversarial
clip is \emph{realized}, that is, scored by the full pipeline including this encode. Or it can parse the uploaded
stream, which saves decoding but lets the uploader choose the encoder and its settings. We assume re-encoding unless we
say otherwise, and \cref{sec:attackers} attacks a platform that parses.

\para{The adversary's goal.} The adversary wants a flagged generated clip $x$ accepted as real. It seeks a perturbation
$\delta$ with $\norm{\delta}_\infty\le\eps$ such that the detector no longer flags $x+\delta$. We measure the budget
$\eps$ in gray levels ($k/255$). Each attack tries $k=1,2,3,4,6,8,12,16$, and $32$ in turn and stops at the first budget
at which it evades.

\para{Attackers.} A \emph{query} submits one clip and returns the platform's output, so it costs the attacker one
upload. A \emph{check} is a query that tests whether a candidate adversarial clip evades. We consider five attackers,
from strong to weak. The \emph{evaluator} knows the pipeline, its encoder settings, and its scores, the most that an
adversary who submits pixels can know. A \emph{score attacker} reads the score of each query. A \emph{label attacker}
learns only whether the upload is flagged. A \emph{transfer attacker} cannot query and attacks a copy of the detector.
A \emph{stream attacker} controls the uploaded bitstream on a platform that parses it.

\para{Threat surfaces.} The attack reaches the detector through the pixels of the upload, which pass through the
platform's encoder, through the bitstream on a platform that parses it, and through the score or label that the
platform returns.

\para{Generality.} The weakness lies in the evaluation, not in one detector. It arises wherever the evaluator's proxy
for a stage has no direction. \Cref{sec:cause} shows both sides. A differentiable detector attacked through a poor proxy
shows it, and a nondifferentiable JPEG stage with an accurate proxy does not.

\para{Practicality.} The evasions behind the phantom change each pixel value by at most one gray level and leave the
clip visually unchanged, at a PSNR of 58.3\,dB on \streammv. A score attacker needs 1{,}000 to 10{,}000 uploads
per clip. Commercial detection services return a score with each verdict~\cite{hive2026docs,realitydefender2026docs},
and an attacker who runs a published detector offline with the platform's settings has its scores without uploading.
A stream attacker needs one upload per encoder setting that it tries.

\section{Detectors, Attacks, and the Standard Evaluation}
\label{sec:setup}

\Cref{supp:setup} gives the full details of this section.

\begin{table}[t]
\centering
\caption{\textbf{Detector pipelines by stage $S$} (\cref{sec:pipelines}). The symbol $\partial$ marks differentiable
pipelines, and superscripts mark matched pairs. AUC is the clean five-fold mean on \gvb (GVB) and \aigvd (AIGVD). On
GVB, $z$ is the median headroom and $s$ the shift of the gradient or main proxy (\cref{sec:metrics}).}
\label{tab:pipelines}
\footnotesize
\setlength{\tabcolsep}{2.5pt}
\begin{tabular}{@{}llcccccc@{}}
\toprule
& & & \multicolumn{2}{c}{AUC $\uparrow$} & & & \\
\cmidrule(lr){4-5}
Pipeline & Stage $S$ & $\partial$ & GVB & AIGVD & $z$ & $s$ & $\frac{\sigma_{4}}{\sigma_{1}}$ \\
\midrule
\multicolumn{8}{@{}l}{\emph{Differentiable}} \\
\clipdet$^a$ & id & \cmark & 0.99 & 0.96 & 79.4 & 58.3 & 1.81 \\
\restrav & id & \cmark & 0.93 & 0.65 & 20.2 & 49.1 & 2.29 \\
\flowts$^b$ & id & \cmark & 0.76 & 0.54 & 3.3 & 11.0 & 2.17 \\
\midrule
\multicolumn{8}{@{}l}{\emph{Near-identity, and mixed}} \\
\cliph$^a$ & $D\circ E$ & \xmark & 0.99 & 0.96 & 33.2 & 29.0 & 1.21 \\
\stream$^c$ & $D{\circ}E'{+}P{\circ}E'$ & \xmark & 0.99 & 0.99 & 30.5 & 34.0 & 1.23 \\
\midrule
\multicolumn{8}{@{}l}{\emph{Domain-changing: motion vectors}} \\
\codecmv$^b$ & $P\circ E$ & \xmark & 0.82 & 0.63 & 1.3 & 0.8 & 1.03 \\
\mvcnn & $P\circ E$ & \xmark & 0.92 & 0.84 & 3.6 & 0.1 & 1.05 \\
\mvmob & $P\circ E$ & \xmark & 0.99 & 0.90 & 9.6 & $-$0.5 & 1.13 \\
\streammv$^c$ & $P\circ E'$ & \xmark & 0.95 & 0.82 & 3.8 & 0.0 & 1.14 \\
\bottomrule
\end{tabular}
\end{table}

\begin{table*}[t]
\centering
\caption{\textbf{Robust accuracy under different attacks}, the share of flagged clips still flagged (fold~0).
Grad.\ is a standard gradient evaluation, 1k PGD with 1{,}000 checks, search Square and SimBA, and all every attack.
The only columns give the share evaded by grad.\ but not search, and the reverse, at $1/255$. A dash marks a run not made.}
\label{tab:main}
\footnotesize
\setlength{\tabcolsep}{2.25pt}
\begin{tabular}{@{}l cccc cc cc c cccc cc cc@{}}
\toprule
& \multicolumn{8}{c}{\gvb} & & \multicolumn{8}{c}{\aigvd} \\
\cmidrule(lr){2-9}\cmidrule(lr){11-18}
& \multicolumn{4}{c}{$1/255$} & \multicolumn{2}{c}{$8/255$} & \multicolumn{2}{c}{only} & & \multicolumn{4}{c}{$1/255$} & \multicolumn{2}{c}{$8/255$} & \multicolumn{2}{c}{only} \\
\cmidrule(lr){2-5}\cmidrule(lr){6-7}\cmidrule(lr){8-9}\cmidrule(lr){11-14}\cmidrule(lr){15-16}\cmidrule(lr){17-18}
Pipeline & grad. & 1k & search & all & grad. & all & grad. & search & & grad. & 1k & search & all & grad. & all & grad. & search \\
\midrule
\restrav & 0\% & 0\% & 42\% & 0\% & 0\% & 0\% & 42\% & 0\% & & 0\% & 0\% & 15\% & 0\% & 0\% & 0\% & 15\% & 0\% \\
\clipdet & 0\% & 0\% & 92\% & 0\% & 0\% & 0\% & 92\% & 0\% & & 0\% & 0\% & 76\% & 0\% & 0\% & 0\% & 76\% & 0\% \\
\flowts & 0\% & 0\% & 40\% & 0\% & 0\% & 0\% & 40\% & 0\% & & 0\% & 0\% & 19\% & 0\% & 0\% & 0\% & 19\% & 0\% \\
\midrule
\cliph & 49\% & 44\% & 98\% & 44\% & 0\% & 0\% & 48\% & 0\% & & 19\% & 16\% & 90\% & 16\% & 0\% & 0\% & 72\% & 0\% \\
\stream & 2\% & 2\% & 90\% & 2\% & 0\% & 0\% & 88\% & 0\% & & 0\% & 0\% & 50\% & 0\% & 0\% & 0\% & 50\% & 0\% \\
\midrule
\codecmv & 6\% & 11\% & 6\% & 2\% & 1\% & 1\% & 2\% & 2\% & & 3\% & 3\% & 1\% & 0\% & 0\% & 0\% & 0\% & 2\% \\
\mvcnn & 24\% & 28\% & 20\% & 5\% & 18\% & 4\% & 6\% & 10\% & & 20\% & 25\% & 28\% & 9\% & 2\% & 1\% & 13\% & 4\% \\
\mvmob & 89\% & 90\% & 76\% & 43\% & 78\% & 40\% & 0\% & 13\% & & 35\% & 44\% & 21\% & 3\% & 6\% & 2\% & 1\% & 15\% \\
\streammv & 50\% & 46\% & 14\% & 0\% & 30\% & 0\% & 0\% & 35\% & & 12\% & 11\% & 1\% & 0\% & 2\% & 0\% & 0\% & 11\% \\
\midrule
\fusl & 0\% & -- & 48\% & 0\% & 0\% & 0\% & 48\% & 0\% &  & 0\% & -- & 4\% & 0\% & 0\% & 0\% & 4\% & 0\% \\
\fusor & 8\% & -- & 86\% & 6\% & 0\% & 0\% & 80\% & 1\% &  & 2\% & -- & 64\% & 1\% & 0\% & 0\% & 63\% & 0\% \\
\bottomrule
\end{tabular}
\end{table*}

\subsection{Detectors and Data}
\label{sec:pipelines}

\para{Pipelines.} A detector takes a clip $x\in\mathcal X=[0,1]^d$ of $T$ frames with $H\times W$ pixels and three color channels,
$d=T\cdot3\cdot H\cdot W$. It rounds the clip to 8-bit video with $Q:\mathcal X\to\mathcal G=\{0,\frac1{255},\dots,1\}^d$
and computes its score $f(x)$. It \emph{flags} the clip as generated when $f(x)\ge\tau$ for a threshold $\tau$, and a
perturbed clip \emph{evades} when its score falls below $\tau$. We write
\begin{equation}
f = h\circ\phi\circ S\circ Q ,
\label{eq:pipeline}
\end{equation}
where $S$ is a processing stage, $\phi$ a feature extractor, and $h$ a readout. The
rounding $Q$ makes every pipeline piecewise constant in the pixels. Up to this rounding, the stage determines whether a
pipeline is differentiable, so we group detectors by stage (\cref{tab:pipelines}).

\para{Detectors.} \emph{Differentiable} pipelines have $S=\mathrm{id}$. \clipdet is a linear probe on CLIP
features~\cite{ojha2023towards}, \restrav measures the geometry of DINOv2 frame trajectories~\cite{interno2025ai}, and
\flowts computes the 13 TemporalSpec statistics~\cite{cakiroglu2026auditing} from RAFT optical flow~\cite{teed2020raft}.
In the \emph{near-identity} pipeline \cliph, an H.264 encode and decode $D\circ E$ returns nearly the same pixels to
\clipdet.

\emph{Domain-changing} pipelines decide from motion vectors instead of pixels. Their stage $S=P\circ E$ encodes the clip
and parses its \emph{motion field}, the motion vectors of all macroblocks ($16\times16$ pixels). \codecmv computes the
same 13 statistics as \flowts from the H.264 field, \mvcnn feeds the field to a small convolutional neural network, and
\mvmob reimplements the detector of Gr\"onquist \etal~\cite{gronquist2024efficient}, a MobileNetV3~\cite{howard2019searching} on the
field. \streammv runs a ResNet on motion vectors accumulated back to the intra-coded key frame (I-frame) of an MPEG-4
Part~2 stream, whose encoder we write $E'$. The full \stream~\cite{zhu2026beyond} adds two pixel inputs, the decoded
I-frame and the residuals, the encoder's prediction errors, which depend on the pixels almost directly. We train both
detectors with the released recipe.

\para{Control detectors.} The five pipelines that do not decide from motion vectors alone are the \emph{control
detectors}. Three \emph{matched pairs} each change one part and keep most others fixed. \flowts and \codecmv differ in how
motion is estimated, \clipdet and \cliph in the codec, and \stream and \streammv in the pixel inputs. Other differences
remain, as \flowts has no lossy encode and computes optical flow at $256^2$ pixels, and we train \stream and \streammv
separately. Two fusions decide partly from pixels. \fusl applies one readout to the joint features of \codecmv and
\restrav, and \fusor flags a clip when \codecmv or \clipdet does.

\para{Data and operating point.} \gvb~\cite{ni2026genvidbench} pairs clips from four generators with real clips from
Vript~\cite{yang2024vript}, and \aigvd~\cite{ma2026your} pairs clips from six generators released in 2024 and 2025 with
real clips. Clips have $T=11$ frames at about 8 frames per second and $H=W=512$. We split each benchmark into five
prompt-disjoint folds and train the readouts of each fold on the other four. We set the threshold $\tau$ for a 5\%
false-positive rate on the scores of 2{,}000 real clips and attack up to 200 generated clips that the detector flags. We
report fold~0 and replicate the results of four detectors on folds 1--4 (\cref{tab:supp_folds}).

\para{Encoders.} We run both codecs deterministically with fixed settings. H.264 is x264 with a constant rate factor of
23, the medium preset, and a motion search of $\pm16$ pixels. Its groups of 16 frames make each clip a single group, with
B-frames, which are predicted from past and future frames. The MPEG-4 Part~2 encoder of \stream uses a constant
quantizer of 1 and makes each clip one group of an I-frame and 10 predicted frames.

\subsection{Attacks}
\label{sec:practice}

\para{Gradient attacks and proxies.} We run PGD~\cite{madry2018towards} and APGD~\cite{croce2020reliable} along the
gradient of the unrounded score. Where $S$ is nondifferentiable, the attack replaces $S\circ Q$ by a differentiable
proxy $g$ and follows $J_g(x)^{\top}\nabla(h\circ\phi)(g(x))$. \emph{Standard BPDA}~\cite{athalye2018obfuscated}
uses the proxy only in the backward pass. Its forward pass computes the realized field $S(Q(x))$, so it follows
$J_g(x)^{\top}\nabla(h\circ\phi)(S(Q(x)))$.
For \cliph, $g$ is the identity. For \stream, \emph{straight-through BPDA} treats decoding as the identity with the
motion vectors held fixed. PGD takes 100
sign steps of size $\eps/4$ from the clean clip and checks every tenth iterate, so it makes $n=10$ checks per budget.
APGD runs 100 iterations with its own step sizes from 5 starts and checks every tenth ($n=50$), and a PGD variant from
10 starts checks every iterate ($n=1{,}000$).

For the motion-vector detectors, we built proxies of increasing fidelity. The \emph{RAFT proxy} replaces the motion
search by optical flow pooled per macroblock. S1 and S2 learn the 13 statistics of \codecmv from pixels. \emph{S3}
replaces H.264's block-matching search by an average of candidate displacements, weighted by how well each matches. The
\emph{soft block matcher} of \streammv does the same for MPEG-4 Part~2. \emph{S3Cal} is S3 with its sign and scale fitted
per clip to the encoder's field. \emph{Surrogates} are proxies that we learn end to end from the detector's scores on
other folds, for \streammv and \mvcnn. For \codecmv, we also run APGD through S1 and S2 with expectation over
transformation (EOT), which averages the gradient over 8 draws of uniform input noise of $\pm1/255$. The \emph{main
proxy} is RAFT for \streammv, S3 for \codecmv, and S3Cal for \mvcnn and \mvmob, and we also run it as standard BPDA.

\para{Query attacks.} Square~\cite{andriushchenko2020square}, SimBA~\cite{guo2019simple}, and NES~\cite{ilyas2018black}
use the score. Square perturbs a square patch of one frame by $\pm\eps$, starting at 20\% of the frame's area. SimBA
changes one coefficient among the lowest eighth of the frequencies of a frame's discrete cosine transform (DCT). Both
keep such a change, a \emph{proposal}, only if the score falls. We call them the \emph{searches}. In contrast, NES
estimates the gradient of the noise-smoothed score from 25 pairs of opposite coarse Gaussian perturbations of scale
$1/255$. It takes a sign step of $\eps/4$ along the estimate whether or not the step helps, so its 1{,}000 queries make
19 steps and 19 checks. HopSkipJump~\cite{chen2020hopskipjumpattack} ($\ell_\infty$) and RayS~\cite{chen2020rays} use
only the label, flagged or not. To check convergence, Square reruns with 10{,}000 queries on motion-vector clips that
stay flagged (all of \mvmob's).

\para{Null baselines.} Two baselines choose their perturbations without detector information. The \emph{random twin} of
a gradient attack runs the same PGD loop with the same $n$ along fresh random directions. \emph{Random draws} are
1{,}000 dense sign perturbations of the clean clip, which change every pixel value by $\pm\eps$.

\subsection{Measurements}
\label{sec:metrics}

\para{Robust accuracy and the phantom.} \emph{Robust accuracy} at a budget $\eps$ is the share of flagged generated
clips that stay flagged under every attack of a set at every budget up to $\eps$. Adding
attacks can only lower it, so it bounds the true robust accuracy from above. A \emph{standard gradient evaluation}
(grad.) runs PGD ($n=10$) and APGD ($n=50$) through the pipeline's gradient or each proxy, and through the main proxy as
standard BPDA. It keeps the most successful run per clip, the choice most favorable to gradient attacks. \emph{All
attacks} means every attack of \cref{sec:practice} together, null baselines included. The \emph{phantom} is the robust
accuracy under grad.\ minus that under all attacks (both in \cref{tab:main}).

\para{Headroom.} We measure headroom without attacking. For a flagged clip $x$, $\sigma(x)$ is the standard deviation of
its score under 128 dense random $\pm1$-level perturbations. The clip's \emph{headroom} $z(x)=(f(x)-\tau)/\sigma(x)$ is
its distance from evasion in units of $\sigma(x)$, which we call noise units. For an attack with local perturbations,
$\sigma_A(x)$ and $z_A$ are the same quantities under its own perturbations. The ratio $\sigma_4/\sigma_1$ in \cref{tab:pipelines}
is $\sigma$ under $\pm4$-level noise divided by $\sigma$ under $\pm1$-level noise.

\section{Phantom Robustness}
\label{sec:phantom}

A gradient evaluation gives a platform sound assurance only where it reports the same robust accuracy as all our
attacks together, that is, where the grad.\ and all columns of \cref{tab:main} agree.

\begin{figure*}[t]
\centering
\includegraphics[width=\textwidth]{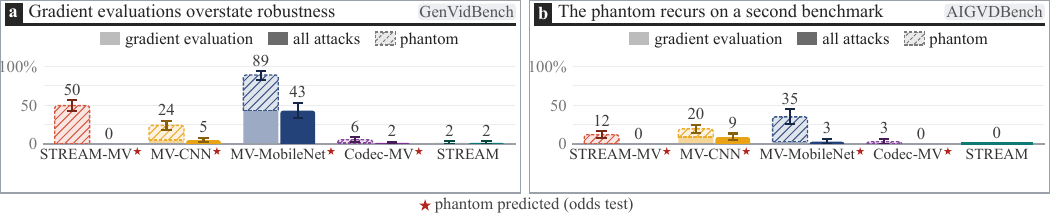}
\caption{\textbf{Phantom robustness on all clips.} Share of flagged clips still flagged at $1/255$ per detector on
(a)~\gvb and (b)~\aigvd, under a standard gradient evaluation (light bars) and all attacks (dark bars), with 95\%
intervals. The hatched part is the phantom. Stars mark the detectors that the odds test flags (\cref{sec:protocol}).}
\label{fig:overview}
\end{figure*}

\subsection{The Standard Evaluation Certifies What Searches Remove}
\label{sec:phantomsub}

On every motion-vector detector, the searches find evasions that the gradient evaluation misses (\cref{fig:overview}).
On \gvb, the gradient evaluation leaves 50\% of \streammv's flagged clips flagged at $1/255$
and 30\% at $8/255$, against 0\% and 0\%
under all attacks. On \mvmob it leaves 89\% of the \gvb clips and 35\%
of the \aigvd clips flagged at $1/255$, against 43\% and 3\%.
On every motion-vector detector and benchmark, the gradient evaluation alone evades at most 13\% of the
flagged clips, whereas the searches alone evade 2\% to 35\%. With a paired 95\%
bootstrap interval over clips, we put \streammv's phantom on \gvb at 42 to
56 points. On \streammv, \mvcnn, and \mvmob, the intervals of all six detector and benchmark
pairs exclude zero, with lower bounds from 6 to 42 points
(\cref{supp:extended}).

The phantom also distorts comparisons between detectors. The gradient evaluation ranks \streammv far above the full
\stream (50\% against 2\% of the \gvb clips flagged), whereas all attacks
leave 0\% and 2\%. Replacing \codecmv's 13 statistics by \mvcnn on the
same field looks like a gain in robustness under the gradient evaluation, but 83\% of that gain at $1/255$
is phantom (\cref{sec:ranking}).

Three checks rule out a data split, a broken attack, and visible changes. \streammv's gap replicates on each of folds
1--4, and the control detectors show none (\cref{tab:supp_folds}). We binarize every detector~\cite{zimmermann2022increasing}
so that an evasion provably exists within the budget, and on the motion-vector detectors PGD finds
71\% to 86\% of these planted evasions (\cref{tab:supp_bin}). The search
evasions behind the phantom change a median of 10\% of \streammv's pixels, by one gray
level, at a PSNR of 58.3\,dB (\cref{tab:supp_perc}).

\subsection{More Gradient Effort Does Not Close the Gap}
\label{sec:effort}

Standard BPDA narrows the phantom but does not close it. Adding it to the gradient evaluation lowers robust accuracy by
up to 18 points, most on \mvcnn and \streammv. On \streammv's \gvb clips, the gradient evaluation
leaves 62\% flagged without BPDA and 50\% with it,
against 0\% under all attacks.

More checks buy little. PGD checking every iterate narrows the phantom most on \streammv and \mvcnn and closes it on no
motion-vector detector (1k column of \cref{tab:main}). Pooled over both benchmarks, it evades about as many clips with
$z\geq3$ as 1{,}000 random draws (\cref{fig:lottery}a--c). The exception is \mvcnn, whose calibrated proxy S3Cal has a
weak direction (\cref{sec:slope}). With 1{,}000 checks along it, PGD matches Square on \aigvd, evading
68\% of the flagged clips against 67\% for Square, and we
count \mvcnn's phantom as marginal (\cref{supp:more_phantom}). NES reads the same scores as Square but steps along its
gradient estimate whether or not the step helps. Added to the gradient evaluation, it removes at most
19\% of the phantom.

\begin{figure*}[t]
\centering
\includegraphics[width=\textwidth]{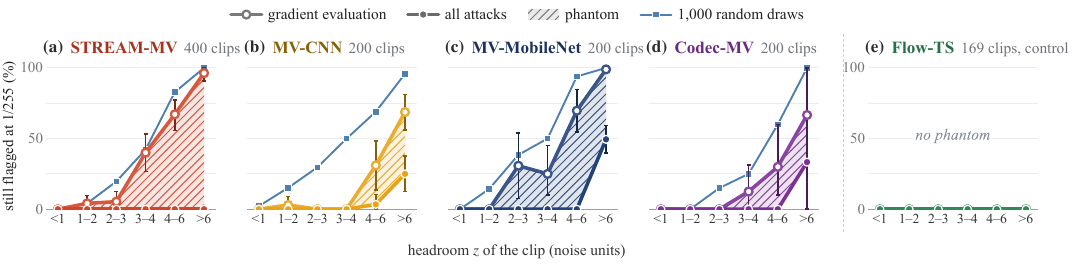}
\caption{\textbf{The phantom across headroom.} Share of flagged clips still flagged at $1/255$ against their headroom
$z$, on the clips of both benchmarks with measured headroom (95\% intervals). Lines show the standard gradient
evaluation, all attacks, and 1{,}000 random draws. The hatched area between the first two is the phantom.
(a)--(d)~The motion-vector detectors. (e)~The control \flowts, whose gradient is exact.}
\label{fig:zbins}
\end{figure*}

The phantom lies on the clips with large headroom, which random noise rarely flips (\cref{fig:zbins}). On all four
motion-vector detectors, all attacks together leave no clip with $z<4$ flagged. The gradient evaluation leaves
0\% to 40\% of the clips with $z$ from 3 to 4 flagged, and 30\% to
70\% of those from 4 to 6. \codecmv's clips sit closest to the threshold (median $z$ of
1.3 on \gvb), so even random draws evade most of them, and its phantom is small. On \flowts, whose
gradient is exact, the gradient evaluation alone evades every clip at every headroom.

\subsection{Direction, Not Differentiability}
\label{sec:cause}
\label{sec:family}

Is the phantom caused by the motion-vector stage itself, or by the proxy that the evaluation puts in its place?
\Cref{tab:cells} separates the two.

\begin{table}[t]
\centering
\caption{\textbf{Direction, not differentiability} ($1/255$). Share of clips with $z\geq3$ that each attack evades, on
\gvb for the poor proxy and pooled over both benchmarks otherwise. JPEG/DCT counts all flagged clips.}
\label{tab:cells}
\footnotesize
\setlength{\tabcolsep}{3pt}
\begin{tabular}{@{}>{\raggedright\arraybackslash}p{0.17\columnwidth}>{\raggedright\arraybackslash}p{0.39\columnwidth}>{\raggedright\arraybackslash}p{0.39\columnwidth}@{}}
\toprule
Stage & Proxy with a direction & Proxy without a direction \\
\midrule
Differen\-tiable & \flowts, exact gradient. PGD evades 100\%. \textbf{Sound.} &
\flowts, poor proxy. PGD evades 23\%, Square 34\%,
SimBA 51\%. \textbf{Phantom.} \\
\addlinespace[2pt]
Not differen\-tiable & JPEG/DCT, differentiable JPEG. Gradient attacks evade every flagged clip, searches none beyond.
\textbf{Sound.} & \streammv, RAFT proxy. PGD evades 3\%, Square
82\%. \textbf{Phantom.} \\
\bottomrule
\end{tabular}
\end{table}

\para{With a direction, the gradient evaluation is sound.} On the control detectors, the gradient
evaluation alone evades 15\% to 92\% of the flagged clips, and the searches alone evade
none (\cref{tab:main}). A nondifferentiable stage does not change this when the proxy has a direction. \cliph's codec
decodes back to pixels. PGD through H.264 with the identity proxy evades every flagged clip with $z\geq3$ by $4/255$,
and at $1/255$, once it checks every iterate, it leaves 44\% of the \gvb clips flagged,
as all attacks do. On the full \stream, straight-through BPDA evades 99\% of the clips with
$z\geq3$ at $1/255$, against 0\% for its random twin. The held-out JPEG/DCT detector of
\cref{sec:protocol} quantizes its input, yet gradient attacks through a differentiable JPEG evade every flagged clip. The
fusions show almost no phantom. With the exact gradient of their appearance branch, the gradient evaluation leaves at most
8\% of their flagged clips flagged, and the searches alone evade at most
1\%.

\para{Without a direction, the phantom appears on any detector.} We attack two differentiable controls through
deliberately poor proxies. PGD steps along a blend of the exact gradient's sign, with a weight of 0.2\%, 0.5\%, or 1\%,
and a Gaussian direction. These blends guide the attack about as little as our motion-vector proxies do
(\cref{sec:slope}). On \flowts's \gvb clips with $z\geq3$, PGD along these blends evades
23\%, whereas Square evades 34\% and SimBA
51\%. The exact gradient evades all of them. \clipdet's clips lie far above the
threshold (median $z$ of 79.4 on \gvb), so few evade without the exact gradient, yet on its \aigvd
clips SimBA still evades 24\%, against 6\% for the
blends.

\para{The matched pairs agree.} \flowts computes \codecmv's statistics from differentiable optical flow. Its clips have a
median $z$ of 3.3 on \gvb, close to \streammv's 3.8, yet PGD evades
100\% of its clips with $z\geq3$. \stream and \streammv read the same MPEG-4 Part~2 stream, and
gradient attacks evade most of the clips with large headroom only on \stream, which adds pixel inputs. The phantom thus
follows the proxy, and the motion-vector stage is where no proxy that we built has a direction.

\section{Who Can Exploit It}
\label{sec:attackers}

\begin{figure*}[t]
\centering
\includegraphics[width=\textwidth]{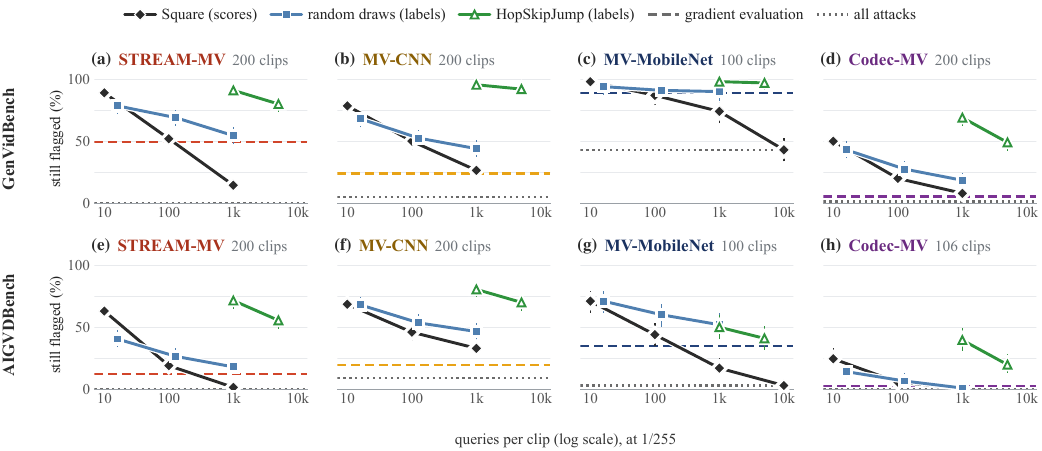}
\caption{\textbf{Robust accuracy against the number of queries.} Share of flagged clips still flagged at $1/255$ after
each attacker's first $q$ queries per clip (log scale) on (a)--(d)~\gvb and (e)--(h)~\aigvd, with 95\% Wilson
intervals. Colored dashed lines mark the gradient evaluation and gray dotted lines all attacks. On \mvmob~(c, g),
Square runs with 10{,}000 queries.}
\label{fig:queries}
\end{figure*}

A phantom matters to a platform only if an attacker can exploit it. \Cref{tab:attackers} gives the robust accuracy that
each attacker of \cref{sec:threat} leaves at $1/255$ on the same flagged clips, and \cref{fig:queries} shows how it falls
with the number of queries, that is, of uploads.

\begin{table}[t]
\centering
\caption{\textbf{Robust accuracy by attacker} (fold~0, $1/255$, \%). Rand.\ is random draws and HSJ
HopSkipJump. Choice picks one of 48 H.264 or 54 MPEG-4 encoder settings, at any decoded PSNR or at least 35\,dB. \mvmob
has 100 clips per benchmark (200 for choice).}
\label{tab:attackers}
\renewcommand{\%}{}
\scriptsize
\setlength{\tabcolsep}{2.6pt}
\begin{tabular}{@{}ll c cc ccc cc@{}}
\toprule
& & Pipeline & \multicolumn{2}{c}{Labels} & \multicolumn{3}{c}{Scores} & \multicolumn{2}{c}{Parsed stream} \\
\cmidrule(lr){3-3}\cmidrule(lr){4-5}\cmidrule(lr){6-8}\cmidrule(lr){9-10}
& & grad. & rand. & HSJ & \multicolumn{2}{c}{Square} & all & \multicolumn{2}{c}{choice} \\
Detector & Data & 60 & 1k & 5k & 100 & 1k & & any & 35\,dB \\
\midrule
\streammv & GVB & 50\% & 55\% & 80\% & 52\% & 14\% & 0\% & 0\% & 0\% \\
 & AIGVD & 12\% & 18\% & 56\% & 19\% & 2\% & 0\% & 4\% & 4\% \\
\addlinespace[1pt]
\mvmob & GVB & 89\% & 90\% & 97\% & 91\% & 77\% & 43\% & 52\% & 66\% \\
 & AIGVD & 35\% & 52\% & 41\% & 45\% & 21\% & 3\% & 28\% & 29\% \\
\addlinespace[1pt]
\mvcnn & GVB & 24\% & 44\% & 92\% & 50\% & 26\% & 5\% & 34\% & 40\% \\
 & AIGVD & 20\% & 46\% & 70\% & 46\% & 33\% & 9\% & 11\% & 14\% \\
\addlinespace[1pt]
\codecmv & GVB & 6\% & 18\% & 49\% & 20\% & 8\% & 2\% & 9\% & 11\% \\
 & AIGVD & 3\% & 1\% & 20\% & 6\% & 1\% & 0\% & 5\% & 5\% \\
\bottomrule
\end{tabular}
\end{table}

\para{Scores.} With the score, Square with 1{,}000 queries evades most flagged clips of \streammv, \codecmv, and \mvcnn
on both benchmarks, and of \mvmob on \aigvd. A second Square run from a new random start with 10{,}000 queries evades
all 29 \gvb clips that \streammv's other attacks leave flagged, and
15 of 25 on \mvcnn. On \mvmob's \gvb clips, it lowers robust accuracy under
all attacks from 74\% to 43\% (\cref{fig:queries}c), against
89\% under the gradient evaluation. More queries or starts can only evade more, so our
phantoms are lower bounds.

\para{Control of the stream.} Parsing uploads is what makes motion-vector detectors cheap, and it hands the encoder to
the attacker, much as antiforensics rewrites motion vectors to hide edits~\cite{stamm2012temporal}. Without changing a
pixel, the attacker tries standard encoder settings, one upload each. This evades 48\% to
100\% of the flagged clips on all 8 detector and benchmark pairs, and
100\% of \streammv's \gvb clips at a median decoded PSNR of
40.4\,dB. The detectors are calibrated for one encoder setting. Under another setting, only
61\% of \streammv's flagged clean clips stay flagged, and 40\% and
55\% of \codecmv's and \mvcnn's.

\para{Labels only.} An attacker who sees only whether an upload is flagged leaves more of the robustness standing.
With labels only, our attacks leave at least as many clips flagged as the gradient evaluation reports on
5 of our 8 pairs. Our 1{,}000 random draws leave fewer clips flagged than the gradient evaluation reports on only 1
pair, and HopSkipJump with 5{,}000 queries evades fewer clips than these draws on
7. RayS with 5{,}000 queries, run on 50 clips per benchmark, beats the gradient evaluation on
2 pairs. Hiding scores therefore restricts the attacker to the weaker attacks.

\para{No queries.} A transfer attacker attacks a copy of the detector. With an exact copy but the wrong encoder
settings, most evasions fail. Under 24 other MPEG-4 Part~2 settings, only 21\% of \streammv's search
evasions still evade where the clean clip stays flagged, and under 29 other H.264 settings, 24\% to
28\% still evade on \codecmv and \mvcnn.

\para{What platforms can do.} Re-encoding every upload removes the stream attack, but it costs the decoding that
parsing saves and does not stop the pixel attacks. Calibrating the detector for each encoder setting that the platform
accepts targets the calibration failure, and secret or varied settings defeat most transferred evasions. Hiding scores
restricts attackers to labels. Stateful defenses detect the many similar queries of a
search~\cite{chen2020stateful,li2022blacklight}, but adaptive attacks bypass them~\cite{feng2023stateful}.

\section{Why a Gradient Evaluation Is a Lottery Here}
\label{sec:why}

Why does the gradient evaluation miss evasions that searches find? We first show that no proxy points the way, then
that a gradient attack without a direction is a lottery over its checks, and finally why a search escapes it.

\begin{figure*}[t]
\centering
\includegraphics[width=\textwidth]{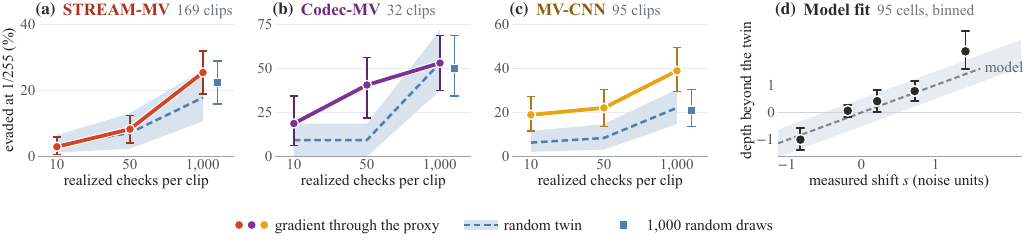}
\caption{\textbf{A lottery without a direction.} (a)--(c)~Share of clips with $z\geq3$ evaded at $1/255$ against the
realized checks per clip, both benchmarks pooled (95\% intervals), for gradient attacks through the proxies, their random
twins, and 1{,}000 random draws (squares). Vertical scales differ. On \streammv, the 1{,}000-check twin
ran on 84 of the 169 clips. (d)~Depth beyond the twin, $\Delta z_{50}$, against the measured shift $s$ for the 95 combinations of
\cref{sec:dispersion} in five bins (90\% intervals), with the model's $\Delta z_{50}=s$ (dashed) and a $\pm0.5$ band.}
\label{fig:lottery}
\end{figure*}

\begin{figure*}[t]
\centering
\includegraphics[width=\textwidth]{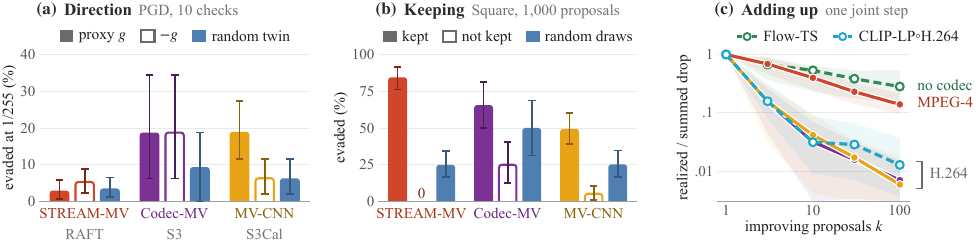}
\caption{\textbf{Direction, keeping, and adding up.} (a)~Clips with $z\geq3$ evaded at $1/255$ by PGD with 10 checks
along the main proxy $g$, its negation $-g$, or random directions (95\% intervals). (b)~Clips evaded by Square's 1{,}000
proposals, kept or each applied alone to the clean clip, and by 1{,}000 random draws. (c)~Drop of one joint step along the
$k$ best proposals as a share of the sum of their single drops (median and quartiles), where 1 means that the proposals
add up.}
\label{fig:mechanism}
\end{figure*}

\subsection{No Proxy Points the Way}
\label{sec:slope}

\para{Shift and direction.} We measure how well a proxy guides an attack without attacking. The \emph{shift} $s$ of a
vector $u$ is how much one $\pm1$-level step along $-\operatorname{sign}u$ lowers the score beyond the mean drop of random
steps, in noise units, as a median over clips. A shift $s\le0$ means that the step does no better than a random one.
Part of the shift can come from the step's spatial pattern alone and be the same for $u$ and $-u$. Only the part that
reverses with the sign is a \emph{direction}, $s_{\mathrm{odd}}=(s(u)-s(-u))/2$.

\para{Proxies point almost nowhere.} A proxy with a direction makes PGD along it beat PGD along its negation and along
random directions. On \streammv the RAFT proxy does not, as PGD evades 3\% of the
clips with $z\geq3$ along it, 5\% along its negation, and
4\% along random directions (\cref{fig:mechanism}a). \Cref{fig:teaser}c shows one such
failure. The soft block matcher and the surrogate have no direction either (\cref{tab:supp_directions}). Although we
train the surrogates on the detector's scores, they predict a clip's score change with a held-out correlation of at
most 0.16. On \gvb, no motion-vector proxy has a shift above 1.3 or a direction above
0.40. On \aigvd, shifts go up to 2.0, but they barely reverse with the sign, and the
largest direction is 0.75. In contrast, the control detectors' gradients have shifts of
11.0 to 58.3. The exception is \mvcnn's S3Cal, the only main proxy that clearly beats its
negation (\cref{fig:mechanism}a). On the \aigvd clips its direction is 0.75, consistent with PGD
with 1{,}000 checks along it matching Square there (\cref{sec:effort}).

\para{The detector's own scores carry a weak direction.} NES estimates a gradient from the detector's scores. On
\streammv it reaches deeper than its random twin on both benchmarks (\cref{supp:law_cells}). With 10 times the queries
on 100 of \streammv's flagged \gvb clips, NES follows this weak direction and evades
63\% of them, still short of Square's 87\% with a tenth of the queries
(\cref{tab:supp_nes}). In our pipelines, only codecs that decode back to pixels pass the pixel-space gradient through
(\cref{supp:model_details}).

\subsection{A Lottery in the Checks}
\label{sec:dispersion}

What decides whether a gradient attack evades? Every realized detector is piecewise constant in the pixels
(\cref{sec:pipelines}), so $\nabla f=0$ almost everywhere. A gradient attack instead follows the gradient of a proxy or
of the unrounded score. Only its checks are scored, so where they land decides its outcome (\cref{fig:lottery}a--c).

\para{The lottery.} If the proxy carries no information, each check acts like a random perturbation of the clean clip,
and its score change is a random draw of typical size $\sigma(x)$. The clip evades if one of the $n$ draws lowers its
score by more than its headroom $z$, so the attack is a lottery with $n$ tickets, like its random twin. The \emph{depth}
$z_{50}$ of an attack is the headroom at which it evades half the clips. Under Gaussian noise, the depth $\zeta_n$ of $n$
draws grows only like $\sqrt{2\ln n}$, with $\zeta_{10}=1.50$, $\zeta_{50}=2.20$, and $\zeta_{1000}=3.20$. Real scores
have heavier tails, which raise $\zeta_n$ by up to 1.5. The median flagged \streammv clip of \gvb has a
headroom of 3.8, beyond the depth of APGD's 50 checks, so a lottery this small rarely evades it
(\cref{fig:zbins}a).

\para{The shift.} A proxy can improve these odds by its shift $s$. In \cref{prop:lottery}, $\sigma_A(x)$ and $z_A$ are
$\sigma$ and the headroom under the attack's own perturbations.

\begin{proposition}[A lottery with a shift]
\label{prop:lottery}
Let an attack make $n$ realized checks that each lower the score by $\sigma_A(x)\,(s-\xi_i)$, a shift $s$ common to all
checks and independent noise terms $\xi_i$ with a continuous distribution function $\Psi$. With
$z_A=(f(x)-\tau)/\sigma_A(x)$, it evades half of the clips at the headroom $z_{50}=\zeta_n+s$, where
$\zeta_n=-\Psi^{-1}(1-2^{-1/n})$ is the depth of its random twin, the same checks with $s=0$. For Gaussian noise,
$\zeta_n=-\Phi^{-1}(1-2^{-1/n})$ with $\Phi$ the standard normal distribution function.
\end{proposition}

In words, an attack's depth exceeds that of its random twin by its shift $s$, whatever the noise distribution. We call
the prediction $\Delta z_{50}=s$ our model, where $\Delta z_{50}$ is the attack's depth minus its twin's on the same
clips. \Cref{supp:proof_lottery} proves it, also for checks with different shifts. The model applies to attacks along a
fixed proxy whose direction is not large enough to compound over steps (\cref{supp:model_details}).

\para{What the experiments measure.} We compare $\Delta z_{50}$ with the shift, measured without attacking, on
95 combinations of gradient attack, proxy, motion-vector detector, and benchmark within the model's scope
(\cref{fig:lottery}d). The mean absolute error is 0.7, against 1.0 for predicting
$\Delta z_{50}=0$. Of the 12 predictions within this scope that we fixed before their attacks ran,
11 held (\cref{supp:model_details}).

\subsection{Why Searches Escape the Lottery}
\label{sec:accum}

Square's proposals are random local changes, so how does it evade 82\% of \streammv's
clips with $z\geq3$?

\para{Why keeping helps.} A kept change persists, so the next proposal starts from the lowered score and progress
accumulates. A standard drift bound makes this precise{} (\cref{prop:accum} in \cref{supp:proof_accum}).
Suppose that a fresh proposal lowers the score in expectation by at least $\mu\,\sigma_A(x)$, counting a rejection as no
change. The search then evades with high probability once $\mu$ times its number of queries clearly exceeds the
headroom. Its depth can therefore grow linearly in the queries, whereas the depth of independent checks grows only with
the tail of one draw. The bound does not assume that proposals add up. However, proposals must be local, because at
$1/255$ a dense proposal overwrites every kept change.

\para{Kept against not kept.} We remove only the keeping step and apply each of Square's 1{,}000 proposals alone to the
clean clip (\cref{fig:mechanism}b). These are independent draws with depths of 3.2 to
4.8. Heavy tails alone explain why these depths exceed $\zeta_{1000}=3.2$. Keeping the same
proposals gives depths of 9 to 31 (\cref{tab:supp_x15}). Through H.264, proposals do
not even add up, since one changed patch moves vectors across frames (\cref{fig:mechanism}c), yet keeping still
accumulates progress.

\begin{table}[t]
\centering
\caption{\textbf{Kept versus not kept.} Depth $z_{50}$ of Square's 1{,}000 proposals and of 1{,}000 dense
random draws (fold~0, $1/255$, the first 100 flagged clips per benchmark, 200 for \streammv). Square's depths use the single-patch spread $\sigma_p$
as unit, and dense draws use $\sigma$.}
\label{tab:supp_x15}
\footnotesize
\setlength{\tabcolsep}{4pt}
\begin{tabular}{@{}llccc@{}}
\toprule
Detector & Data & not kept & dense & kept \\
\midrule
\streammv & \gvb & 3.2 & 3.6 & 31.2 \\
 & \aigvd & 3.8 & 4.0 & n.i. \\
\codecmv & \gvb & 3.9 & 4.5 & 8.6 \\
 & \aigvd & 4.8 & n.i. & n.i. \\
\mvcnn & \gvb & 4.0 & 4.5 & 8.9 \\
 & \aigvd & 4.4 & 3.3 & 10.4 \\
\bottomrule
\end{tabular}
\end{table}

Along a proxy without a direction, a gradient evaluation thus measures how many checks the evaluator bought, not how
robust the detector is.

\section{Measuring Direction before Trusting a Number}
\label{sec:protocol}

\begin{table*}[t]
\centering
\caption{\textbf{The odds test against a baseline rule} ($1/255$, fold~0). The deciding proxy is one that the test
trusts, else the one with the strongest direction. The baseline flags every pipeline whose proxy is not the
identity. We froze JPEG/DCT's verdict before attacking it.}
\label{tab:odds}
\footnotesize
\setlength{\tabcolsep}{4pt}
\begin{tabular}{@{}ll ccc ccc c@{}}
\toprule
& & \multicolumn{3}{c}{\gvb} & \multicolumn{3}{c}{\aigvd} & \\
\cmidrule(lr){3-5}\cmidrule(lr){6-8}
Detector & Proxy & $s_{\mathrm{odd}}$ & verdict & only search & $s_{\mathrm{odd}}$ & verdict & only search & baseline \\
\midrule
\clipdet & gradient & 61.62 & trust & 0\% & 73.47 & trust & 0\% & trust \\
\restrav & gradient & 10.66 & trust & 0\% & 12.93 & trust & 0\% & trust \\
\flowts & gradient & 1.74 & trust & 0\% & 1.18 & flag & 0\% & trust \\
\cliph & identity & 30.44 & trust & 0\% & 33.66 & trust & 0\% & trust \\
\stream & identity & 31.44 & trust & 0\% & 21.70 & trust & 0\% & trust \\
\midrule
\codecmv & S3, S2 & 0.21 & flag & 2\% & 0.10 & flag & 2\% & flag \\
\mvcnn & S3Cal & 0.40 & flag & 10\% & 0.75 & flag & 4\% & flag \\
\mvmob & S3Cal & 0.14 & flag & 13\% & 0.18 & flag & 15\% & flag \\
\streammv & RAFT & 0.05 & flag & 35\% & 0.07 & flag & 11\% & flag \\
\midrule
JPEG/DCT (held out) & diff.\ JPEG & 509 & trust & 0\% & 362 & trust & 0\% & flag \\
\bottomrule
\end{tabular}
\end{table*}

\para{What the test measures.} We propose the \emph{odds test}. Before any attack runs, it decides for each detector and
benchmark whether to trust a gradient evaluation or to flag it for the searches. It measures the headroom $z$ of each
flagged clip (128 queries per clip) and the shift and direction of every proxy (66 queries per proxy and clip). With
three proxies, it costs about 330 queries per clip, against 8{,}000 for one budget of the query attacks.

\para{Decision rule.} The test trusts a gradient evaluation along a direction whose 90\% interval over clips lies above
1. Such a direction compounds over steps, as the control detectors' gradients do. Along a weaker direction, the test
trusts the evaluation only if the model's depth $\zeta_{50}+s$ for APGD's 50 checks exceeds the headroom of 95\% of the
flagged clips. A pair is trusted if any of its proxies is. The model underestimates the depth of an attack that
compounds a weak direction, as NES does with many queries, so the test errs toward flagging, the safe side.

\para{Verdicts frozen in advance.} We froze the test's verdicts before attacking two detectors. We designed the test
without \mvmob and flagged both of its pairs. The flags held, as the searches alone then evaded
13\% and 15\% of the flagged clips (\cref{supp:odds}). The
held-out JPEG/DCT detector quantizes each frame as a JPEG encoder does and decides from histograms of the quantized
coefficients of the DCT, with a logistic readout (clean AUC 0.98 on \gvb and 0.93 on
\aigvd). Its stage is nondifferentiable and changes the signal domain, but its proxy, a differentiable
JPEG~\cite{reich2024differentiable}, replaces rounding by a cubic approximation and has a strong direction
(509 noise units on \gvb). The test trusted the gradient evaluation on both benchmarks, and the
trust held. PGD and APGD through the proxy evade every flagged clip at $1/255$, whereas Square and SimBA leave
88\% and 68\% flagged and evade no clip that the gradient attacks miss.

\para{All pairs.} On our 18 detector and benchmark pairs, the test flags all 8 pairs that the
searches beat, on which they alone evade 2\% to 35\% of the flagged clips, and
it is correct on 17 (\cref{tab:odds}). Every verdict depends on the direction alone, because each
motion-vector proxy leaves at least 9\% of the flagged clips beyond its depth. A simpler rule flags
every pipeline whose proxy is not the identity, that is, every nondifferentiable stage. It is correct on all
18 of our pairs but wrong on JPEG/DCT, whose proxy has a direction. The stage is therefore the wrong
criterion, and the direction is the one that the odds test measures.

\para{What to run and report.} Our results suggest four practices.
\begin{enumerate}[leftmargin=*,itemsep=1pt,topsep=2pt]
\item Report the proxy's direction and the clips' headroom next to every robustness number measured through a proxy.
\item Where the test flags an evaluation, report robust accuracy under all attacks together, including a search that
keeps its gains, such as Square with at least 1{,}000 queries{} (\cref{supp:complete}), and a fresh search with
10 times the queries on clips that stay flagged. On \streammv's \gvb clips, APGD and Square, both part of
AutoAttack~\cite{croce2020reliable}, leave 14\% flagged, and all attacks with the fresh search
leave 0\%.
\item Compare a gradient attack with its random twin at the same number of checks. Without a lead over the twin, more
checks only buy more tickets.
\item Platforms should re-encode uploads, calibrate the detector for each encoder setting that they accept, and hide
scores.
\end{enumerate}

\section{Related Work}
\label{sec:related}

\para{Detecting AI-generated video.} Several benchmarks pair real clips with clips from many video
generators~\cite{chen2024demamba,ni2026genvidbench,ma2026your}, among them \gvb and \aigvd, which we use. Detectors judge
how each frame looks~\cite{ojha2023towards,cozzolino2024raising} or how the frames change over
time~\cite{bai2024ai,interno2025ai,zheng2025d3}. Compressed-domain
detectors~\cite{gronquist2024efficient,zhu2026beyond,cakiroglu2026detect} decide from motion vectors, as action
recognition on compressed video does~\cite{wu2018compressed}. These works measure accuracy, generalization, and
robustness to benign degradations such as recompression~\cite{bai2024ai,vahdati2024beyond,zheng2025d3}, whereas we
test compressed-domain detectors against adaptive evasion.

\para{Evading forensic detectors.} Adversarial attacks evade face-forgery
detectors~\cite{gandhi2020adversarial,neekhara2021adversarial,jia2022exploring,hou2023evading}, detectors of
AI-generated images~\cite{carlini2020evading,saberi2024robustness,abdullah2024analysis,derosa2024exploring}, and video
deepfake detectors~\cite{hussain2021adversarial,shahriyar2022evaluating,gu2026exposing}. Black-box attacks, some of
them query-based, break image detectors without their gradients~\cite{mavali2026adversarial,guo2026ai}. A diagnosis of
gradient masking shows that plain gradient attacks can understate this vulnerability~\cite{diao2026vulnerabilities}. On one image detector, Square succeeded where
gradient attacks failed~\cite{xie2026take}, and score-based searches also evade face image
detectors~\cite{meng2024ava,sturza2026evaluating}. Yet of the 27 evaluations that we audited
(\cref{supp:audit}), 15 run no query-based attack. The audited query attacks on video detectors are
NES~\cite{hussain2021adversarial,hussain2022exposing,prashnani2025generalizable} and, on frame-level face detectors,
Square~\cite{pinhasov2024xai}. Two recent evaluations of AI-generated video detectors run no query-based
attack~\cite{lachner2026injecting,musso2026benchmarking}. None of the 27 evaluations attacks a motion-vector detector or runs
Square or SimBA against an AI-generated video detector. In concurrent work, Cakiroglu \etal~\cite{cakiroglu2026civicbench}
build a benchmark of AI-generated political video and a detector trained to resist attacks. They attack some of the
detectors that we study on our two benchmarks, and part of their attack runs are shared with this paper. They do not ask
when a gradient evaluation of a motion-vector detector can be trusted, the question of this paper.

\para{Attacks through nondifferentiable stages.} Problem-space attacks must realize a change of features in a real
object~\cite{pierazzi2020intriguing}. A preprocessing stage such as image scaling can itself be
attacked~\cite{quiring2020adversarial}, and it changes how decision-based attacks fare~\cite{sitawarin2023preprocessors}.
Defenses built on JPEG compression and quantization~\cite{guo2018countering,buckman2018thermometer,das2017keeping} fell
to BPDA and EOT~\cite{athalye2018obfuscated,athalye2018synthesizing}. A differentiable JPEG that follows the codec closely enables strong
attacks~\cite{reich2024differentiable}. A smoothed black-box attack later beat BPDA on a discretizing
defense~\cite{li2019nattack}. BPDA also breaks a learned codec that masks gradients, and high-realism codecs resist
partly because of their realism~\cite{raber2025keep}. That study ran no query-based attack. These stages return pixels or a
discretized copy of them, whereas ours searches for each block's best match and returns motion vectors. None of our
proxies follows this search.

\para{Recognizing a failed gradient evaluation.} Gradient masking~\cite{papernot2017practical} and obfuscated
gradients~\cite{athalye2018obfuscated} made adaptive evaluation the
norm~\cite{carlini2019evaluating,tramer2020adaptive,croce2020reliable,croce2022evaluating}.
Gradient-free score- and decision-based
attacks~\cite{chen2017zoo,ilyas2018black,guo2019simple,andriushchenko2020square,brendel2018decision,chen2020hopskipjumpattack}
are recommended as a check~\cite{uesato2018adversarial,carlini2019evaluating}. Their success where gradient attacks fail
is a known sign of masking~\cite{uesato2018adversarial,carlini2019evaluating,mosbach2018logit}, and AutoAttack includes
Square to catch it~\cite{croce2020reliable}. Black-box attacks, however, are weak against adversarially trained
models~\cite{djilani2024robustblack}. Pintor \etal~\cite{pintor2022indicators} automate such checks with six
indicators of attack failure. One flags a nondifferentiable component and prescribes BPDA, and another flags an attack
that evades the model's differentiable approximation but not the model. The remedy that the first prescribes, BPDA, is
what fails at a motion search. These checks show that one attack failed, whereas we identify the property that decides
whether to trust a gradient evaluation, the proxy's direction, and measure it before attacking. The lesson that
evaluations need strong adaptive attacks recurs in new domains. Adaptive attacks that include random search bypass
most of 12 recent defenses of language models that reported near-zero attack success~\cite{nasr2026attacker}. Random perturbations underlie extreme-value
estimates of robustness~\cite{weng2018evaluating} and the link between error in noise and adversarial
error~\cite{ford2019adversarial}. Best-of-$n$ sampling jailbreaks language models like a
lottery~\cite{hughes2024bestofn}, and averaging per-input success over inputs of varying difficulty explains how the overall
success grows with the number of attempts~\cite{schaeffer2025monkeys}. We apply this to a gradient attack's realized
checks over the clips' headroom and add the shift of one proxy step.

\section{Conclusion}
\label{sec:conclusion}

Detectors that read a codec's motion vectors look robust under the standard gradient evaluation, and they are not.
Searches that read only the detector's scores remove most of the robustness that the evaluation reports on \streammv
and \mvmob, and a platform that parses uploads lets an attacker evade by choosing the encoder's settings. The cause is
the proxy, not the codec. Without a direction, a gradient evaluation is a lottery over its checks, and the odds test
measures the direction before any attack. A robustness number measured through a proxy is only as trustworthy as the
proxy's direction.

\section*{Ethical Considerations}
\addcontentsline{toc}{section}{Ethical Considerations}

Our results could help pass generated clips off as real by evading motion-vector
detectors, a risk that we weighed against that of not publishing. A gradient evaluation makes these
detectors look robust, and a platform that trusts it is exposed. We run only previously published attack
algorithms, and our results point to a simple mitigation, re-encoding every upload instead of parsing it. We studied no
human subjects and attacked no deployed system.

\begin{availability}
The code, the readouts, the per-clip results of every attack and probe, and a recipe for every run are at
\url{\GHURL}. The trained weights are files of its release, \url{\GHURL/releases}. They are not new detectors.
They are our retrained copies of published detectors (\stream and its motion-vector branch \streammv, and \mvmob,
which we reimplemented from its paper), the small CNN \mvcnn, and our proxies and surrogates, all trained on our
folds.
\end{availability}
\begin{llmusage}
Large language models (Claude, Anthropic) assisted with writing and editing, finding and verifying related work and references, drafting the propositions and proofs, and proposing experiments. Every reported number was computed from experiment records by analysis code, not generated by a language model. The authors set the research direction, reviewed all AI-assisted content, and tested the formal claims against measurements. They take full responsibility for the paper and any remaining errors.
\end{llmusage}

\bibliography{references}

\appendix
\renewcommand{\topfraction}{0.9}\renewcommand{\bottomfraction}{0.6}\renewcommand{\textfraction}{0.08}
\renewcommand{\floatpagefraction}{0.8}
\setcounter{topnumber}{3}\setcounter{bottomnumber}{2}\setcounter{totalnumber}{4}
\makeatletter\setlength{\@fptop}{0pt}\setlength{\@fpbot}{0pt plus 1fil}\makeatother %
\crefalias{section}{appendix}\crefalias{subsection}{subappendix}\crefalias{subsubsection}{subsubappendix}

\noindent The appendices follow the order of the paper. \Cref{supp:proofs} proves the
propositions of \cref{sec:why}. \Cref{supp:setup} gives the full setup of \cref{sec:setup}, with a summary of the
notation in \cref{supp:measure}. \Cref{supp:extended} extends the robust-accuracy results of \cref{sec:phantom}, from
intervals and folds to perceptual cost and transfer. \Cref{supp:law} tests the model of
\cref{sec:dispersion}, a lottery with a shift, combination by combination and against the predictions fixed before their runs.
\Cref{supp:mechanism,supp:keep} give the evidence that the direction is missing (\cref{sec:slope}) and that a search keeps only score-lowering changes
even where changes do not add up (\cref{sec:accum}). \Cref{supp:odds} applies the odds test of \cref{sec:protocol} to
every detector, and \cref{supp:audit} audits how published forensic detectors are evaluated
(\cref{sec:related,sec:protocol}). \Cref{supp:gallery} shows evasions of \mvcnn, and \cref{supp:compute} covers compute.

\section{Proofs}
\label{supp:proofs}

We prove \cref{prop:lottery}.{} We also state and prove \cref{prop:accum}, the drift bound for searches that keep only score-lowering changes
used in \cref{sec:accum}.{} We also prove two auxiliary statements. \Cref{prop:pwc} shows that every realized detector is piecewise constant
(\cref{sec:dispersion}). \Cref{prop:disp} compares random sampling with a gradient step on a smooth detector, such as
the differentiable control detectors of \cref{sec:family}. We use the setting of \cref{sec:pipelines}, in which $Q:\mathcal X\to\mathcal G$ rounds every coordinate to the nearest value of
the 8-bit grid $\mathcal G=\{0,\frac1{255},\dots,1\}^d$. For a motion-vector detector, the stage $S$ in
$f=h\circ\phi\circ S\circ Q$ encodes the clip with the settings of \cref{supp:realization} and parses its
motion field. All scores are bounded, $|f|\le B$ for a constant $B$.{}

\subsection{\texorpdfstring{\Cref{prop:pwc}}{Proposition S1}: Every Realized Detector Is Piecewise Constant}
\label{supp:proof_pwc}

The \emph{invariance radius} of a clip $x$ is the size of the smallest perturbation that changes the stage's output,
$r(x)=\inf\{\norm{\delta}_\infty : S(Q(x+\delta))\neq S(Q(x))\}$.

\begin{proposition}[Every realized detector is piecewise constant]
\label{prop:pwc}
Any $f=h\circ\phi\circ S\circ Q$ is constant on every rounding cell $Q^{-1}(q)$, so $\nabla f=0$
almost everywhere. Every 8-bit clip $x\in\mathcal G$ has $r(x)\ge\frac1{510}$.
\end{proposition}

\begin{proof}
For $q\in\mathcal G$ let $C_q=Q^{-1}(q)$. Each $C_q$ is a product of intervals of width at most
$\frac1{255}$ that contain $q$ (half-open, depending on the tie-breaking rule of the rounding).
Since $f$ depends on $x$ only through $Q(x)$, it is constant on $C_q$. The interiors of the cells
cover $\mathcal X$ up to the union of the cell faces, which has Lebesgue measure zero. At every
interior point $f$ is locally constant, hence differentiable with $\nabla f=0$.

Now let $x\in\mathcal G$, so that $255\,x_i=k_i\in\{0,\dots,255\}$, and let
$\norm{\delta}_\infty<\frac1{510}$. Then $255(x_i+\delta_i)$ lies in $(k_i-\frac12,k_i+\frac12)$ and
rounds to $k_i$. Clipping to $[0,1]$ does not change the rounded value, because $0$ and $1$ are grid values.
Hence $Q(x+\delta)=x$ and $S(Q(x+\delta))=S(Q(x))$. By the definition of the invariance radius,
$r(x)\ge\frac1{510}$.
\end{proof}

\begin{remark}
The bound uses only $Q$. Any invariance that the stage $S$ adds would appear as $r(x)>\frac1{510}$. We measure the radius of
\codecmv by bisection along fixed directions (\cref{supp:radius}). It equals $\frac1{510}$ to within the bisection
tolerance along dense sign directions, a shift of the whole clip by one gray level, and the sign of the proxy gradient.
Along Gaussian directions it is 1.15 times larger at the median. The
encoder thus adds almost no invariance.
\end{remark}

\subsection{\texorpdfstring{\Cref{prop:lottery}}{Proposition 1}: A Lottery with a Shift}
\label{supp:proof_lottery}

We prove a general form of \cref{prop:lottery} in which each check has its own shift. Fix a flagged clip $x$ and an
attack that makes $n$ realized checks. As in \cref{sec:metrics}, $\sigma_A(x)$ is the standard deviation of the score
under the attack's perturbations, and $z_A=(f(x)-\tau)/\sigma_A(x)$ is the headroom in this unit. We make two assumptions. First, check
$i$ lowers the score by $\sigma_A(x)(s_i-\xi_i)$, where $s_i\le s$ is the shift of check $i$ and
$\xi_i$ is noise. Second, the $\xi_i$ are independent with a continuous distribution function $\Psi$. The attack then
evades with probability $1-\prod_i\big(1-\Psi(s_i-z_A)\big)\le n\,\Psi(s-z_A)$. If $s_i=s$ for all $i$, it evades half
of the clips at the headroom $z_{50}=\zeta_n+s$, as \cref{prop:lottery} states.

\begin{proof}
By the first assumption, the score change at check $i$ is $\Delta_i=-\sigma_A(x)(s_i-\xi_i)$. The check evades if and
only if $f(x)+\Delta_i<\tau$, that is, $\xi_i<s_i-z_A$. Because $\Psi$ is continuous, this event has probability
$\Psi(s_i-z_A)$. The attack evades if any check evades, so it fails if and only if every check fails. The noise is
independent across checks, so $\Prob[\text{evade}]=1-\prod_i(1-\Psi(s_i-z_A))$. Since $s_i\le s$ and $\Psi$ is
nondecreasing, this is at most $1-(1-\Psi(s-z_A))^n\le n\,\Psi(s-z_A)$ by the union bound.

With $s_i=s$ for all $i$, the probability is $\frac12$ if and only if $(1-\Psi(s-z_A))^n=\frac12$, that is,
$\Psi(s-z_A)=1-2^{-1/n}$. With $\Psi^{-1}$ the quantile function, this gives $z_A=s-\Psi^{-1}(1-2^{-1/n})=s+\zeta_n$.
By definition, this headroom is the attack's depth $z_{50}$. Setting $s=0$ gives the random
twin, whose depth is $\zeta_n$. The attack's depth therefore exceeds its twin's by exactly $s$, whatever $\Psi$ is. For
standard normal noise, $1-2^{-1/n}\approx\ln2/n$ for large $n$, and the Gaussian tail gives
$\zeta_n\approx\sqrt{2\ln n}$ to leading order.
\end{proof}

\begin{remark}[Which attacks the proposition covers]
Some attacks move whether or not a step helped. Such an attack places each check at a new point, with fresh noise in the score.
Examples are PGD along a proxy or along random directions, and NES, whose steps follow a gradient estimated from realized
scores. Apart from a coherent shift, the checks of these attacks are independent draws, and an attack evades if the best
of its $n$ draws does. In contrast, a search keeps a change only if the realized score fell, so it starts every later
check from a point selected for its low score. Its checks are therefore not independent draws around $f(x)$, and
\cref{prop:accum}(ii) covers it instead. A third kind of attack lies between these two cases. It commits several changes that it measured
separately, without testing them jointly. The resulting point achieves much of their summed gain if a few of them add up, as
pairs do behind MPEG-4 Part~2 (\cref{supp:kept}). Neither proposition then applies exactly.
\end{remark}

\begin{remark}[Heavy tails and the random twin]
Real score changes under random perturbations have heavier tails than a Gaussian. The null baselines evade at $z$ up to about 1.5 noise units above $\zeta_n$ (\cref{fig:lottery}, \cref{supp:tails}), so the Gaussian form of the
proposition underestimates their success on clips with a large headroom. The proposition holds for any continuous
$\Psi$, however. An attack with shift $s$ therefore still has a depth $s$ noise units greater than that of a random twin that makes the same $n$
checks with the same kind of perturbation (\cref{supp:law_cells}).
\end{remark}

\subsection{\texorpdfstring{\Cref{prop:accum}}{Proposition S2}: Accumulating Kept Changes}
\label{supp:proof_accum}

\Cref{sec:accum} describes why a search that keeps only score-lowering changes escapes the lottery. Part~(ii) of the following
proposition makes this precise. It is a standard drift bound, which turns a guaranteed mean drop per step into a
total drop that holds with high probability. Part~(i) bounds the success of independent checks, for comparison.

\begin{proposition}[Accumulating kept changes]
\label{prop:accum}
Let $m=f(x)-\tau>0$ be the score above the threshold. (i)~Let an attack make $n$ checks that each change the score of $x$ by an independent draw $\sigma_A\Delta_i$. It
evades with probability at most $n\,\Prob[\Delta_1\le-m/\sigma_A]$. (ii)~Let a search propose local changes and keep one
only if the realized score falls. Let $\sigma_p$ be the spread of the score under single-patch perturbations
(\cref{supp:measure}). At any point that the search reaches, let a fresh proposal change the score by $\sigma_p\Delta$
with $|\Delta|\le b$ and $\E[\max(-\Delta,0)\mid\text{past}]\ge\mu>0$. With $z_p=m/\sigma_p$, the search evades within $K$ queries
with probability at least $1-\exp\!\big(-2(K\mu-z_p)^2/(Kb^2)\big)$ whenever $K\mu>z_p$.
\end{proposition}

\begin{proof}
(i)~Check $i$ evades if and only if $\sigma_A\Delta_i\le-m$. By the union bound, the probability that any of the
$n$ checks evades is at most $n\,\Prob[\Delta_1\le-m/\sigma_A]$.

(ii)~Let $y_0=x$ and let $y_k$ be the search's point after $k$ queries. The proposals stay in the budget by
construction (Square sets each patch to $x\pm\eps$). The $k$-th proposal changes the score of $y_{k-1}$ by
$\sigma_p\Delta_k$, and the search keeps it if and only if $\Delta_k<0$. Hence $f(y_k)=f(y_{k-1})-\sigma_pD_k$ with
$D_k=\max(-\Delta_k,0)\in[0,b]$, and summing gives $f(y_K)=f(x)-\sigma_p\sum_{k\le K}D_k$. A kept change persists, however the
proposals interact. Let $\mathcal F_k$ be the history after $k$ queries. Then
$M_K=\sum_{k\le K}\big(D_k-\E[D_k\mid\mathcal F_{k-1}]\big)$ is a martingale whose increments lie in intervals of
length $b$. Since $\E[D_k\mid\mathcal F_{k-1}]\ge\mu$, the event $\sum_kD_k\le z_p$ implies $M_K\le-(K\mu-z_p)$.
The Azuma--Hoeffding inequality bounds the tail of a martingale with bounded increments. It gives $\Prob[\sum_kD_k\le z_p]\le\exp\!\big(-2(K\mu-z_p)^2/(Kb^2)\big)$. On the
complement, $f(y_K)<f(x)-\sigma_pz_p=\tau$. Because $|f|\le B$, every change satisfies $|\Delta|\le2B/\sigma_p$, so a
finite $b$ always exists.
\end{proof}

\begin{remark}[Reading the bounds]
Part~(i) bounds the evasion probability in the lottery of \cref{prop:lottery} for any distribution of the draws. The depth of $n$ independent checks is the
$1/n$ tail quantile of a single draw, $\sqrt{2\ln n}$ for Gaussian tails. In contrast, the depth in part~(ii) grows linearly
in the queries. This bound needs only that single proposals move the score ($\mu=\frac12\E|\Delta|$ for symmetric
changes), not that a single draw is likely to evade. Neither part needs the changes of proposals to add up.
Suppose that the changes of disjoint patches do add up. This model gives the same bound for part~(ii). It also predicts that one
joint step along all individually improving proposals achieves their summed gain. Our joint steps
contradict this prediction on every motion-vector detector (\cref{supp:joint}). Realized gains shrink as the score
falls, so $\mu$ is smaller at lower scores. The bound is therefore optimistic about how fast a search progresses when it keeps its
gains, but not about whether its depth exceeds that of independent checks. \Cref{supp:kept} tests
part~(ii) directly by running the same proposals kept and not kept.
\end{remark}

\begin{table*}[tbp]
\centering
\caption{\textbf{The 13 TemporalSpec statistics} of \codecmv and \flowts, computed from the mean motion
magnitude $m_t$ of frame $t$ over the whole frame or one region of a $4\times4$ grid. Region statistics are medians over
the 16 regions, and the first three also enter as interquartile ranges (IQR), so 4 whole-frame and 9 region values make
13. AR autoregressive, ACF autocorrelation function, $P(\omega)$ power at frequency $\omega$.}
\label{tab:supp_ts}
\footnotesize
\renewcommand{\arraystretch}{1.12}
\begin{tabularx}{\textwidth}{@{}l l l l >{\raggedright\arraybackslash}X@{}}
\toprule
Measures & Statistic & Taken over & Reported as & Definition \\
\midrule
\multirow{4}{*}{Motion level} & mean magnitude & whole frame & value & mean of $m_t$ over frames \\
 & sparsity & whole frame & value & mean share of blocks without motion \\
 & variance & whole frame & value & variance of $m_t$ over frames \\
 & temporal difference & whole frame & value & mean absolute change of $m_t$ between consecutive frames \\
\cmidrule{1-5}
\multirow{2}{*}{Spectrum} & spectral slope & each region & median, IQR & exponent $\beta$ of a fit $P(\omega)\propto\omega^{-\beta}$
to the AR spectrum of $m_t$ estimated by Burg's method \\
 & spectral flatness & each region & median, IQR & geometric over arithmetic mean of that spectrum \\
\cmidrule{1-5}
\multirow{2}{*}{Autocorrelation} & ACF decay & each region & median, IQR & time constant of an exponential fit to the positive
ACF lags of $m_t$ \\
 & ACF first zero & each region & median & first lag at which the ACF of $m_t$ crosses zero \\
\cmidrule{1-5}
\multirow{2}{*}{Acceleration} & kurtosis & each region & median & excess kurtosis of the second difference of $m_t$ \\
 & skewness & each region & median & skewness of the second difference of $m_t$ \\
\bottomrule
\end{tabularx}
\end{table*}

\subsection{\texorpdfstring{\Cref{prop:disp}}{Proposition S3}: Random Sampling against a Gradient Step}
\label{supp:proof_disp}

For a flagged clip, let $p_\eps(x)=\Prob_\delta[f(x+\delta)<\tau]$ be the probability that a random perturbation
in the budget evades after rounding to 8 bits. The effective dimension of a vector $w$ is
$d_{\mathrm{eff}}(w)=\norm{w}_1^2/\norm{w}_2^2\in[1,d]$.

\begin{proposition}[Random sampling against a gradient step]
\label{prop:disp}
(i)~Sampling $k$ independent random perturbations evades with probability $1-(1-p_\eps(x))^k$.
(ii)~Let $f$ be affine on the $\eps$-ball around $x$ with gradient $w$, and let $m=f(x)-\tau>0$. The sign step
$-\eps\sign(w)$ evades if and only if $\eps$ exceeds the first-order budget $\eps_{\mathrm{FO}}=m/\norm{w}_1$. At
$\eps=\kappa\,\eps_{\mathrm{FO}}$, a random perturbation with independent symmetric coordinates in $[-\eps,\eps]$ evades
with probability at most $\exp\!\big(-d_{\mathrm{eff}}(w)/(2\kappa^2)\big)$.
\end{proposition}

Part~(ii) explains why, on a smooth detector such as \clipdet, an independent random perturbation is far less likely
to evade than a gradient step.

\begin{proof}
(i)~The events $\{f(x+\delta_j)<\tau\}$, $j=1,\dots,k$, are independent, and each has probability $p=p_\eps(x)$.
The index of the first success is therefore geometric. The probability of success within $k$ queries is $1-(1-p)^k$, and
the expected number of queries until success is $1/p$.

(ii)~On the $\eps$-ball, $f(x+\delta)=f(x)+\inner{w}{\delta}$. Over
$\norm{\delta}_\infty\le\eps$ the minimum of $\inner{w}{\delta}$ is $-\eps\norm{w}_1$, attained by the sign step
$\delta=-\eps\sign(w)$. Hence some perturbation in the ball evades if and only if
$\eps>\eps_{\mathrm{FO}}=m/\norm{w}_1$, and the sign step finds it. For a random $\delta$ with
independent symmetric coordinates in $[-\eps,\eps]$, the summands $w_i\delta_i$ are independent, have mean zero, and
lie in $[-\eps|w_i|,\eps|w_i|]$. Hoeffding's inequality gives
\begin{align*}
\Prob\big[\inner{w}{\delta}\le -m\big]
&\le\exp\!\Big(-\frac{2m^2}{\sum_i(2\eps|w_i|)^2}\Big)\\
&=\exp\!\Big(-\frac{m^2}{2\eps^2\norm{w}_2^2}\Big).
\end{align*}
At $\eps=\kappa\,\eps_{\mathrm{FO}}$ the exponent equals $-\norm{w}_1^2/(2\kappa^2\norm{w}_2^2)=-d_{\mathrm{eff}}(w)/(2\kappa^2)$.
Since the sign step attains the minimum over the whole ball, no attack evades with a budget of at most
$\eps_{\mathrm{FO}}$.
\end{proof}

\begin{remark}[Scope of the affine regime]
Part (ii) idealizes a smooth detector as affine on the $\eps$-ball and ignores the 8-bit rounding, which matters
only at budgets below $\frac1{255}$. Independent random perturbations then need a budget roughly
$\sqrt{d_{\mathrm{eff}}/2}$ times larger than a gradient step to reach a constant success rate per query. A search
that keeps only score-lowering changes accumulates these random proposals (\cref{prop:accum}) and therefore progresses, but slowly. This
fits the control detectors, on which gradient attacks find evasions that searches miss, but not the reverse (\cref{tab:main}). The
proposition says nothing about detectors without a direction, for which \cref{prop:lottery,prop:accum} are the relevant
statements.
\end{remark}

\section{Experimental Setup in Detail}
\label{supp:setup}

This section gives what is needed to reproduce \cref{sec:setup,sec:phantom,sec:why}. We first describe the data
(\cref{supp:data}), the detectors (\cref{supp:detectors}), and the encoders (\cref{supp:realization}). We then give the
attacks (\cref{supp:attacks}), the proxies (\cref{supp:proxies}), and the measurements made without attacking
(\cref{supp:measure}). The section closes with the statistics (\cref{supp:stats}) and a test of whether the attacks find
evasions that exist (\cref{supp:soundness}).

\subsection{Data, Frame Sampling, and Folds}
\label{supp:data}

\para{\gvb.} We use the Pair~1 split of \gvb~\cite{ni2026genvidbench}: ModelScope~\cite{wang2023modelscope},
Pika~\cite{pika2023pika}, Text2Video-Zero~\cite{khachatryan2023text2video}, and VideoCrafter2~\cite{chen2024videocrafter2}
against real clips from Vript~\cite{yang2024vript}. Each clip was first stored by FFmpeg as H.264 (constant rate factor 23, groups
of 12 frames) at a constant 8 frames per second (fps). This conversion repeats or drops source frames by timestamp. Each
clip was then scaled to $512\times512$ pixels by bicubic interpolation, without keeping the aspect ratio. Our pipelines
encode these stored frames again (\cref{supp:realization}). From the clips with motion in at least 7 frames, we draw
15{,}000 clips (5{,}000 generated, 10{,}000 real).

\para{\aigvd.} We use six generators of \aigvd~\cite{ma2026your} released in 2024 and 2025 against real clips
(4{,}980 generated, 10{,}000 real). They are AccVideo, CogVideoX1.5~\cite{yang2025cogvideox},
HunyuanVideo~\cite{kong2024hunyuanvideo}, Open-Sora~\cite{zheng2024open}, Pyramid-Flow, and Wan2.1~\cite{wan2025wan}.
Each clip was stored the same way, but at its source frame rate and with groups of 250 frames.

\para{Frame sampling.} Every pipeline takes 11 frames, every $k_s$-th stored frame from the first, where
$k_s=\mathrm{round}(r/8)$ for a stored rate of $r$\,fps. Nearest-timestamp sampling of a 29.97\,fps source would give
alternating gaps of 4 and 3 frames, and even spacing avoids them. Every stored \gvb clip runs at 8\,fps
($k_s=1$), but the constant-rate conversion repeats every frame of the 4\,fps Text2Video-Zero clips and drops frames of
faster sources. On \aigvd, the sampled frames of every generator run at 8.00\,fps, from 24\,fps sources with $k_s=3$ and from 16\,fps sources with
$k_s=2$. The sampled frames of the real clips run at 7.49 or 7.50\,fps from 29.97 or 30\,fps sources
(50\%), at 8.33\,fps from 25\,fps sources (26\%), and at 8.00\,fps from 23.976 or
24\,fps sources (24\%). We exclude clips with fewer than $10k_s+1$ frames, which removes 6 of 18{,}000 Vript clips and no generated
clip.

\para{Frame timing.} Motion features are sensitive to these timing differences. On \gvb, Text2Video-Zero is the only
source whose frames come in repeated pairs (99.4\% of its clips, at most 4.2\% of any
other source). These repeated frames make it the easiest generator for the motion-vector detectors
(\cref{tab:supp_clean}). The phantom, however, does not depend on this generator. Without Text2Video-Zero, \streammv has
150 flagged clips. A standard gradient evaluation leaves 40\%
of them flagged at $1/255$, and all attacks leave 6\%. The gaps of \codecmv and
\mvcnn are then 2 and 5 points. On \streammv and \mvcnn,
all generators but one show a gap (\cref{tab:supp_pergen}). On \aigvd, the frame interval alone would separate real from
generated clips (AUC 0.99), but the detectors barely use it. The real clips from 23.976 and
24\,fps sources match the frame interval of the generated clips. Against only these, the fold-0 AUC of \codecmv,
\streammv, and \flowts is 0.64, 0.82, and 0.55. Against
all real clips, it is 0.66, 0.83, and 0.55.
For every source rate, the false-positive rate at $\tau$ lies between 4\% and 7\%.

\para{Folds.} We split each dataset into five folds by a hash of the prompt key, so clips that share a prompt never
straddle folds. Because the generators of \aigvd share prompts, all clips made from one
prompt also fall in the same fold, whichever generator made them. We evaluate fold $k$ with a readout trained on the other four folds, on which we also
train the surrogates. Its threshold is set on a calibration split of 2{,}000 real clips of fold $k$. Its attacked clips
are up to 200 flagged generated clips of
fold $k$, taken one generator at a time in turn (fewer where a detector flags fewer, \cref{tab:main}). Every pipeline uses the same folds. The main results come from fold~0. On folds 1--4, we retrain
the readouts and replicate the results of \streammv, \codecmv, and two control detectors (\cref{tab:supp_folds}).

\begin{table*}[tbp]
\centering
\caption{\textbf{Clean AUC per generator} (fold~0). Each pipeline scores the clips of one generator against the 2{,}000 real
clips of the calibration split (\cref{supp:data}). MS ModelScope, T2VZ Text2Video-Zero, VC2
VideoCrafter2, Acc AccVideo, Cog CogVideoX1.5, Hun HunyuanVideo, OS Open-Sora, PF Pyramid-Flow, Wan Wan2.1.}
\label{tab:supp_clean}
\footnotesize
\setlength{\tabcolsep}{3.5pt}
\begin{tabular}{@{}l cccc cccccc@{}}
\toprule
& \multicolumn{4}{c}{\gvb} & \multicolumn{6}{c}{\aigvd} \\
\cmidrule(lr){2-5}\cmidrule(l){6-11}
Pipeline & MS & Pika & T2VZ & VC2 & Acc & Cog & Hun & OS & PF & Wan \\
\midrule
\clipdet & 0.99 & 0.99 & 0.99 & 0.99 & 0.98 & 0.94 & 0.96 & 0.98 & 0.98 & 0.95 \\
\restrav & 0.89 & 0.87 & 1.00 & 0.96 & 0.66 & 0.77 & 0.66 & 0.57 & 0.61 & 0.60 \\
\flowts & 0.60 & 0.68 & 0.98 & 0.78 & 0.58 & 0.61 & 0.56 & 0.41 & 0.55 & 0.55 \\
\cliph & 0.99 & 0.99 & 0.99 & 0.99 & 0.98 & 0.93 & 0.96 & 0.98 & 0.98 & 0.95 \\
\codecmv & 0.77 & 0.80 & 0.91 & 0.84 & 0.74 & 0.67 & 0.65 & 0.52 & 0.59 & 0.64 \\
\mvcnn & 0.94 & 0.85 & 0.96 & 0.94 & 0.83 & 0.90 & 0.76 & 0.84 & 0.78 & 0.90 \\
\stream & 1.00 & 0.98 & 1.00 & 1.00 & 0.99 & 0.97 & 0.98 & 0.99 & 0.99 & 0.98 \\
\streammv & 0.97 & 0.89 & 0.99 & 0.96 & 0.81 & 0.78 & 0.76 & 0.94 & 0.83 & 0.82 \\
\bottomrule
\end{tabular}
\end{table*}

\subsection{Detector Pipelines}
\label{supp:detectors}

\begin{figure}[tbp]
\centering
\includegraphics[width=0.6\linewidth]{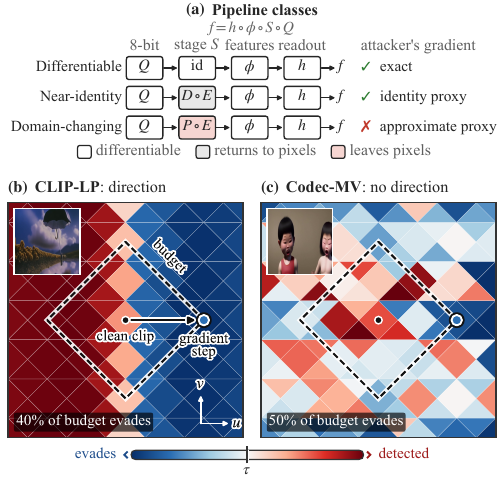}
\caption{\textbf{Pipeline classes, and a direction or none.} (a)~The stage $S$ determines which gradient an attacker gets
($E$ H.264 encoder, $D$ decoder, $P$ motion-vector parser). (b),~(c)~Realized score of a flagged \gvb clip $x$ (inset) at $x+\eps(a\,u+b\,v)$ with $\eps=2/255$. Here $u$ is the
attacker's step, $v$ a random direction, and $a,b$ coordinates. The score of \clipdet falls along the gradient. The
score of \codecmv is a patchwork of tiles, so its step evades only by chance (50\% of the points within the budget
evade).}
\label{fig:taxonomy}
\end{figure}

\Cref{fig:taxonomy} shows the pipeline classes and the realized score around a flagged clip for \clipdet and \codecmv.
All pipelines consume the same input tensor $x\in\{0,\dots,255\}^{T\times3\times H\times W}/255$ with $T=11$ (8\,fps)
and $H=W=512$. The feature pipelines (\clipdet, \restrav, \flowts, \cliph, and \codecmv) use the public implementation
of VidAudit~\cite{cakiroglu2026auditing}. We apply it to
this tensor in place of VidAudit's own frame sampling. These pipelines share VidAudit's readout of median imputation,
standardization, and a class-balanced $\ell_2$-regularized logistic regression ($C=1$). \mvcnn, \mvmob, \stream, and
\streammv are networks trained end to end, and their score passes through a one-dimensional readout of the same kind.
Each readout is trained on features computed through the pipeline's own realized path. This makes thresholds
calibrated on clean clips valid for adversarial ones. Where gradients are needed, the differentiable path replaces
each extractor's 8-bit resize by the same interpolation in floating point.

\para{\clipdet.} We embed the 11 frames with CLIP ViT-B/32~\cite{radford2021learning} after CLIP's own preprocessing to
$224^2$. We mean-pool the embeddings over frames and apply the readout, as in linear probing~\cite{ojha2023towards}.

\para{\restrav.} We embed the frames at $224^2$ with DINOv2 ViT-S/14~\cite{oquab2024dinov2}. From the trajectory of
the token embeddings over frames we compute the 21 perceptual-straightening statistics~\cite{interno2025ai} (step lengths, turning
angles, and their moments) and apply the readout. We compute them on our 11 frames rather than on 24 frames over 2\,s.

\para{\flowts.} We compute RAFT-Large~\cite{teed2020raft} optical flow between consecutive frames at $256^2$ and
average-pool it onto a $32\times32$ grid, the macroblock grid of \codecmv. We then compute exactly the 13 statistics of
\codecmv (\cref{tab:supp_ts}) over its $T-1=10$ frame pairs and apply the same readout. \flowts thus differs from
\codecmv \emph{only} in the motion estimator, which here is differentiable.

\para{\cliph.} We encode the clip with H.264, decode it back to pixels (\cref{supp:realization}), and apply \clipdet.
This codec stage maps pixels to pixels and is close to the identity.

\para{\codecmv.} We encode the clip with H.264 (\cref{supp:realization}) and parse its macroblock motion vectors from the
bitstream~\cite{bommes2020mvmed}, with $16\times16$ blocks on a $32\times32$ grid at $512^2$. As in TemporalSpec, only
vectors of whole $16\times16$ blocks enter the grid, at the cell of their source position. Submacroblock partitions
therefore leave their cells empty. A block predicted from two reference frames contributes its first listed vector. We
then compute the 13 TemporalSpec statistics~\cite{cakiroglu2026auditing} of \cref{tab:supp_ts} over every frame that
carries motion and apply the readout. Intra-coded frames carry no motion, and at least 7 frames must carry it. Every
clip has 11 frames, so the frame count carries no label information.

\para{\mvcnn.} We feed the same motion field to a small CNN, following compressed-domain action
recognition~\cite{wu2018compressed}. The $2T$ displacement maps ($d_x,d_y$ per frame on the $32\times32$ macroblock
grid, scaled by $1/16$) are stacked as channels. Three $3\times3$ convolutions (64, 64, and 128 channels, strides 1, 2,
and 2) process them, each with batch normalization and ReLU. Global average pooling, dropout 0.2, and a linear output
follow. We train one model per dataset and fold on the other folds with class-balanced cross-entropy, AdamW (learning
rate $10^{-3}$, weight decay $10^{-4}$), batch 256, and 30 epochs. We keep the best epoch by validation AUC on a
held-out 10\%.

\para{\mvmob.} We reimplement the motion-vector detector of Gr\"onquist \etal~\cite{gronquist2024efficient}, a
third-party design, and retrain it on our benchmarks. An inter frame is a frame predicted from others. The H.264
field of each inter frame becomes six channels on the $32\times32$ macroblock grid. Four hold the displacements of blocks predicted from a
past and from a future reference, standardized over the blocks that carry one. Two are masks of where a past or a
future vector exists. Vectors are upsampled to $224^2$ bilinearly and masks by nearest neighbor. A
MobileNetV3-small~\cite{howard2019searching} with a six-channel first convolution then scores each frame. We train one
model per dataset and fold on single frames, with class-balanced binary cross-entropy and Adam (learning rate $10^{-3}$, batch
256, 8 epochs, best epoch by validation loss on a held-out 10\%). The clip score is the mean of the frame logits. Our setup
requires three changes to the original design. It uses whole-macroblock vectors only (as for \codecmv), full frames instead
of face crops, and the 10 inter frames of each clip instead of 100 random frames. The clean AUC of \mvmob is
0.99 on \gvb and 0.90 on \aigvd, the highest of our motion-vector
detectors. It is 0.90 against only the \aigvd real clips whose frame interval matches that of the
generated clips (\cref{supp:data}).

\para{Fusions.} We also attack two fusions of \codecmv with an appearance detector (\cref{supp:racc}). \fusl learns
the fusion by applying the readout to the concatenated features of \codecmv and \restrav (13 + 21 dimensions). \fusor
flags a clip when either \codecmv or \clipdet flags it. Its per-member thresholds are chosen so that the fused detector
meets the target false-positive rate on the calibration split.

\para{\stream and \streammv.} \stream~\cite{zhu2026beyond} is a compressed-domain detector of AI-generated video, built
on the compressed-video representation of~\cite{wu2018compressed}. Its code is public, but no weights are
released. Its stage encodes the clip as MPEG-4 Part~2 with the encoder $E'$ of \cref{supp:realization}, decodes it, and
extracts three signals per sampled frame $t$. The first is the group's decoded I-frame $\hat x_0$. The second,
$a_t(p)=p-\pi_t(p)$, is the motion accumulated back to this I-frame. Here $\pi_t(p)$ is the pixel of $\hat x_0$ reached
from pixel $p$ by chaining the block motion vectors of frames $1,\dots,t$. The third is the residual
$e_t(p)=\hat x_t(p)-\hat x_0(\pi_t(p))$. Following the release, we sample 8 of the 10 predicted frames, one from each
of 8 equal segments. Their signals are scaled to $256^2$ and center-cropped to $224^2$. Two ImageNet-initialized
ResNet-18 networks encode the I-frame and the residual. The motion vectors warp the I-frame features, and a learned gate
fuses them with the residual features. A dilated temporal convolution aggregates the result before a linear
classifier. \streammv is the release's model on motion vectors only, the motion branch of~\cite{wu2018compressed}. It
is a ResNet-18 on the two motion channels, and its scores are averaged over frames. We reproduced the released loader,
frame sampling, augmentation, and architectures exactly and verified them against the release on shared inputs and
weights. We train one model per dataset and fold with the released recipe (Adam, learning rate $10^{-3}$ for the new
layers and $10^{-5}$ for the pretrained ones, batch 40, multiscale crops and flips, 30 epochs, best epoch by validation
AUC on a held-out 10\%). The score is the difference between the two logits.

\Cref{tab:supp_clean} gives each pipeline's clean AUC per generator. \flowts and \codecmv are weak on several \aigvd
generators, so the main text compares this matched pair on \gvb.

\subsection{Encoders and Realization}
\label{supp:realization}

\para{H.264.} We write VidAudit's canonical re-encode~\cite{cakiroglu2026auditing}, an H.264 encode by x264, as
$E_{c_0}$. Its settings $c_0$ are a constant rate factor (CRF) of 23, the medium preset, and a motion-search range of
$\pm16$ pixels. The encoder stores color at half resolution in each direction (4:2:0 chroma). It uses closed groups of
16 frames with fixed keyframes, so an 11-frame clip forms a single group. The preset keeps x264's B-frames, which are
predicted from past and future frames. It also keeps the macroblock tree, a look-ahead that quantizes more finely the blocks
referenced by later frames. Both couple decisions across frames (\cref{supp:footprint}). The encoder runs
deterministically (single-threaded, one fixed build on every machine), so $E_{c_0}(Q(x))$ is a function of the 8-bit
frames alone. \Cref{supp:radius} varies the settings over 30 combinations.

\para{MPEG-4 Part~2.} STREAM's encoder $E'$ uses a constant quantizer of 1 and groups of 12 frames that start with an
I-frame followed by predicted P-frames. It uses no B-frames and no scene-cut I-frames, so an 11-frame clip is one group
of one I-frame and 10 P-frames.

\para{Realization.} A candidate adversarial tensor $x$ is rounded to $Q(x)$ and passed through the full pipeline. It
is encoded with $E_{c_0}$ and parsed (\codecmv, \mvcnn, \mvmob, \fusl, \fusor) or decoded (\cliph), encoded with $E'$, decoded
and accumulated (\stream, \streammv), or scored directly (pipelines without a codec). Proxies provide gradients but
never scores, so every number in the paper is computed on realized clips.

\para{Gates.} Before we measure an invariance radius (\cref{supp:radius}) or run an attack, we encode each clip twice and abort if the two motion fields differ
(determinism). We also check that a one-gray-level change of the whole clip changes the field (sensitivity). Without
the first gate, encoder nondeterminism would look like attack success. Without the second, a stream that our parser
cannot read would look like invariance. Streams from codecs that the parser does not support are one example.

\begin{table*}[tbp]
\centering
\caption{\textbf{Gradient attacks and null baselines per detector.} Square, SimBA, NES, and
HopSkipJump run on every detector. Grad.\ runs PGD (10 checks) and APGD (50) through each gradient source, and 1k lists
the sources also run with 1{,}000 checks. Twins have 10 or 1{,}000 checks, and draws are 1{,}000 dense or smooth. A dash
means not run.}
\label{tab:supp_attackset}
\footnotesize
\setlength{\tabcolsep}{8pt}
\begin{tabular}{@{}llll@{}}
\toprule
Detector & Gradient sources & 1k & Null baselines \\
\midrule
\clipdet, \restrav, \flowts & exact & exact & twin 10 (\clipdet), else -- \\
\cliph & identity & identity & -- \\
\stream & straight-through & straight-through & twin 10, dense draws \\
\codecmv & S1, S2, S3; APGD-EOT S1, S2 & S3 & twin 10, dense draws \\
\mvcnn & S3, S3Cal, RAFT, surrogate & all four & twins 10, 1k; dense, smooth \\
\mvmob & S3, S3Cal, RAFT & S3Cal & twins 10, 1k; dense \\
\streammv & RAFT, block matcher, surrogate & all three & twins 10, 1k; dense, smooth \\
\fusl, \fusor & S3 and exact & -- & -- \\
\bottomrule
\end{tabular}
\end{table*}

\subsection{Attacks}
\label{supp:attacks}

All attacks seek a realized evasion with $\norm{\delta}_\infty\le\eps$ and stop at the first one. The numbers of
realized checks and queries below are per budget.

\para{Budgets.} Budgets come from the grid $k/255$ with $k\in\{1,2,3,4,6,8,12,16,32\}$. An attack sweeps the grid
in ascending order and stops at the first budget at which it evades. This smallest evading budget is the clip's
\emph{cost-to-evade} under the attack. Robust accuracy at $\eps$ (\cref{sec:metrics}) is then the share of flagged clips
whose cost-to-evade under every attack of a set exceeds $\eps$. Some runs are used only for the shifted-lottery model, the negated proxies
below, or folds 1--4. These runs sweep a subset of the grid, and the subset contains every budget that we report from
them.

\para{Gradient attacks.} PGD~\cite{madry2018towards} takes 100 $\ell_\infty$ sign steps of size $\eps/4$ from the
clean clip. APGD~\cite{croce2020reliable} runs 100 iterations with its own step-size schedule from 5 starts, the first
at the clean clip and the others drawn uniformly from the $\eps$-ball. Both minimize the differentiable score through
the pipeline's gradient or a proxy (\cref{supp:proxies}). They check the realized detector every 10 iterations, which
makes 10 realized checks for PGD and 50 for APGD. At each check, APGD evaluates its best point so far. The 1k variant
runs PGD for 100 steps from each of 10 starts, chosen as for APGD, and checks every iterate. This makes 1{,}000 realized
checks, matching the 1{,}000 queries of a search. We also ran final-iterate PGD, which checks only the last iterate, as
common toolkits do. It does not count toward any reported robust accuracy, but it shows what the checks contribute. Through S3 on \codecmv it
evades 40\% of the \gvb clips at $1/255$, against 66\% with
10 checks and 89\% with 1{,}000. As a direction control, we also run every proxy of
\cref{tab:supp_directions} negated ($-g$), except the learned surrogates.

\para{Score-based attacks.} Each makes 1{,}000 queries of the realized score. Square~\cite{andriushchenko2020square},
adapted to video, perturbs a square patch of one frame by $\pm\eps$ per query. It keeps the change only if the realized
score falls. The patch starts at 20\% of the frame's area and shrinks on the original schedule.
SimBA-DCT~\cite{guo2019simple} instead changes one coefficient among the lowest eighth of the frequencies of a frame's
discrete cosine transform (DCT) and likewise keeps it only if the score falls. Both thus keep only score-lowering changes.
NES~\cite{ilyas2018black} estimates the gradient of the smoothed score $f_\nu(x)=\E_\eta f(x+\eta)$ from 50 antithetic
samples, 25 pairs of opposite perturbations $\pm\eta$. The samples are coarse Gaussian noise of scale $\nu=1/255$, drawn
on an 8-pixel grid per frame and channel and upsampled by nearest-neighbor interpolation. NES then takes a sign step of
size $\eps/4$ along the estimate, whether or not the step helps. With one check after each step, its
1{,}000 queries make 19 steps and 19 realized checks. Its twin is the 1{,}000-check random twin cut after 19 checks.
\codecmv has no such run, so there we shift its 10-check twin by $\zeta_{19}-\zeta_{10}$. \emph{NES with a patch basis} estimates the gradient from 25
antithetic pairs of Square's proposals instead and steps the same way. \emph{Commit ten best} (\cref{supp:kept})
measures 99 of Square's proposals at the current point in each round. It then applies together the 10 disjoint
proposals that lower the score most, without testing whether the joint step helps. Every query counts as a
realized check.

\para{Decision-based attack.} We run the $\ell_\infty$ variant of HopSkipJump~\cite{chen2020hopskipjumpattack} with
5{,}000 label queries. It starts from a real clip that the detector accepts, so a valid starting point always
exists.

\para{Null baselines.} The random twin of a gradient attack runs PGD's loop with the gradient replaced by fresh
Gaussian noise at every step, so that nothing else changes. It runs with 10 checks and with every iterate checked
(1{,}000 checks). The twin of an attack with 50 checks is the 1{,}000-check twin stopped after 50. Random draws are
1{,}000 independent dense $\pm\eps$ sign perturbations of the clean clip, or smooth ones. A smooth draw is the sign of a
bilinearly upsampled coarse Gaussian field, shared over channels. Smooth draws match the spatial structure of the flow
proxies' steps and serve as their baseline.

\para{Attacks per detector.} \Cref{tab:supp_attackset} lists, per detector, the gradient sources of the standard
gradient evaluation, that is, the pipeline's gradient or its proxies. It also lists the null baselines that count toward
robust accuracy under all attacks. Every detector is also attacked by Square, SimBA, NES, and HopSkipJump. We run the null baselines to test the
shifted-lottery model on the motion-vector detectors. Most control detectors therefore have none. We
report NES with a patch basis and commit ten best (\streammv) separately, and robust accuracy under all attacks excludes them.

\begin{table*}[tbp]
\centering
\caption{\textbf{Robust accuracy with uncertainty} (fold~0, $1/255$) under grad.\ and all attacks, on all
$n$ attacked clips and on clips with $z\geq3$. Brackets give 95\% percentile bootstrap intervals over clips.}
\label{tab:supp_racc}
\scriptsize
\setlength{\tabcolsep}{2.4pt}
\begin{tabular}{@{}l c cc cc c cc cc@{}}
\toprule
& \multicolumn{5}{c}{\gvb} & \multicolumn{5}{c}{\aigvd} \\
\cmidrule(lr){2-6}\cmidrule(lr){7-11}
& & \multicolumn{2}{c}{all clips} & \multicolumn{2}{c}{$z\geq3$} & & \multicolumn{2}{c}{all clips} & \multicolumn{2}{c}{$z\geq3$} \\
Pipeline & $n$ & grad. & all & grad. & all & $n$ & grad. & all & grad. & all \\
\midrule
\multicolumn{11}{@{}l}{\emph{Differentiable}} \\
\clipdet & 200 & 0\%\,{\scriptsize[0, 0]} & 0\%\,{\scriptsize[0, 0]} & 0\%\,{\scriptsize[0, 0]} & 0\%\,{\scriptsize[0, 0]} & 200 & 0\%\,{\scriptsize[0, 0]} & 0\%\,{\scriptsize[0, 0]} & 0\%\,{\scriptsize[0, 0]} & 0\%\,{\scriptsize[0, 0]} \\
\restrav & 200 & 0\%\,{\scriptsize[0, 0]} & 0\%\,{\scriptsize[0, 0]} & 0\%\,{\scriptsize[0, 0]} & 0\%\,{\scriptsize[0, 0]} & 125 & 0\%\,{\scriptsize[0, 0]} & 0\%\,{\scriptsize[0, 0]} & 0\%\,{\scriptsize[0, 0]} & 0\%\,{\scriptsize[0, 0]} \\
\flowts & 199 & 0\%\,{\scriptsize[0, 0]} & 0\%\,{\scriptsize[0, 0]} & 0\%\,{\scriptsize[0, 0]} & 0\%\,{\scriptsize[0, 0]} & 69 & 0\%\,{\scriptsize[0, 0]} & 0\%\,{\scriptsize[0, 0]} & 0\%\,{\scriptsize[0, 0]} & 0\%\,{\scriptsize[0, 0]} \\
\midrule
\multicolumn{11}{@{}l}{\emph{Near-identity, and mixed}} \\
\cliph & 200 & 49\%\,{\scriptsize[42, 56]} & 44\%\,{\scriptsize[36, 51]} & 48\%\,{\scriptsize[38, 58]} & 44\%\,{\scriptsize[35, 54]} & 200 & 19\%\,{\scriptsize[14, 24]} & 16\%\,{\scriptsize[11, 21]} & 18\%\,{\scriptsize[11, 27]} & 15\%\,{\scriptsize[9, 23]} \\
\stream & 200 & 2\%\,{\scriptsize[0, 4]} & 2\%\,{\scriptsize[0, 4]} & 2\%\,{\scriptsize[0, 5]} & 2\%\,{\scriptsize[0, 5]} & 200 & 0\%\,{\scriptsize[0, 0]} & 0\%\,{\scriptsize[0, 0]} & 0\%\,{\scriptsize[0, 0]} & 0\%\,{\scriptsize[0, 0]} \\
\midrule
\multicolumn{11}{@{}l}{\emph{Motion vectors}} \\
\codecmv & 200 & 6\%\,{\scriptsize[2, 9]} & 2\%\,{\scriptsize[0, 4]} & 21\%\,{\scriptsize[7, 36]} & 7\%\,{\scriptsize[0, 18]} & 106 & 3\%\,{\scriptsize[0, 7]} & 0\%\,{\scriptsize[0, 0]} & --\,{\scriptsize} & --\,{\scriptsize} \\
\mvcnn & 200 & 24\%\,{\scriptsize[18, 30]} & 5\%\,{\scriptsize[2, 8]} & 45\%\,{\scriptsize[33, 57]} & 10\%\,{\scriptsize[3, 19]} & 200 & 20\%\,{\scriptsize[14, 25]} & 9\%\,{\scriptsize[6, 13]} & 43\%\,{\scriptsize[27, 59]} & 19\%\,{\scriptsize[8, 32]} \\
\mvmob & 100 & 89\%\,{\scriptsize[83, 95]} & 43\%\,{\scriptsize[33, 53]} & 94\%\,{\scriptsize[88, 98]} & 46\%\,{\scriptsize[37, 56]} & 100 & 35\%\,{\scriptsize[26, 44]} & 3\%\,{\scriptsize[0, 7]} & 62\%\,{\scriptsize[49, 75]} & 6\%\,{\scriptsize[0, 13]} \\
\streammv & 200 & 50\%\,{\scriptsize[43, 56]} & 0\%\,{\scriptsize[0, 0]} & 77\%\,{\scriptsize[70, 85]} & 0\%\,{\scriptsize[0, 0]} & 200 & 12\%\,{\scriptsize[8, 17]} & 0\%\,{\scriptsize[0, 0]} & 47\%\,{\scriptsize[33, 62]} & 0\%\,{\scriptsize[0, 0]} \\
\midrule
\multicolumn{11}{@{}l}{\emph{Fusions of \codecmv}} \\
\fusl & 200 & 0\%\,{\scriptsize[0, 0]} & 0\%\,{\scriptsize[0, 0]} & 0\%\,{\scriptsize[0, 0]} & 0\%\,{\scriptsize[0, 0]} & 145 & 0\%\,{\scriptsize[0, 0]} & 0\%\,{\scriptsize[0, 0]} & 0\%\,{\scriptsize[0, 0]} & 0\%\,{\scriptsize[0, 0]} \\
\fusor & 200 & 8\%\,{\scriptsize[4, 12]} & 6\%\,{\scriptsize[4, 10]} & 6\%\,{\scriptsize[2, 11]} & 6\%\,{\scriptsize[2, 11]} & 200 & 2\%\,{\scriptsize[0, 4]} & 1\%\,{\scriptsize[0, 2]} & 1\%\,{\scriptsize[0, 3]} & 1\%\,{\scriptsize[0, 3]} \\
\bottomrule
\end{tabular}
\end{table*}

\subsection{Proxies and Learned Surrogates}
\label{supp:proxies}

\para{Pixel-returning stages.} For \cliph, we backpropagate through the codec as if it were the
identity~\cite{athalye2018obfuscated}. Given the motion vectors, \stream's I-frame and residual are near-identity
functions of the pixels. We therefore backpropagate \stream's gradient through the realized signals, replacing decoding
by the identity and holding the motion vectors fixed (straight-through BPDA). The realized and differentiable scores of
\stream agree to within $10^{-4}$.

\para{Proxies of the H.264 motion search.} We number the three H.264 proxies S1 to S3 by fidelity. \emph{S1} and \emph{S2} regress the 13
statistics of \codecmv from pixels.
S1 uses a per-frame CNN followed by mean and standard-deviation pooling over time, and S2 a spatiotemporal 3D
CNN. S3 replaces block matching by a soft arg-min. S3 computes the sum of absolute differences (SAD)
$C_{\beta,\Delta}$ to frame $t-1$ for every $16\times16$ block $\beta$ of frame $t$ and every candidate displacement
$\Delta$ in the encoder's search window $\mathcal W$. It returns
$\hat\Delta_\beta=\sum_{\Delta\in\mathcal W}\operatorname{softmax}_\Delta(-C_{\beta,\Delta}/\theta)\,\Delta$, where the
temperature $\theta$ is annealed from 8 to 0.5. The 13 statistics are then computed from $\hat\Delta$ exactly as from the
codec field. S3 reproduces integer-pixel block matching. It does not reproduce x264's hexagonal search pattern,
its subpixel refinement, its choice of block partitions and skipped blocks, or its rate--distortion optimization, which
trades bits against error. On clean clips its per-block vectors
correlate only weakly with the codec's, and with the wrong sign (median correlation $-$0.13 horizontally and
$-$0.15 vertically over 20 clips). S3Cal therefore fits a sign and a scale per clip and axis to the
codec field. The RAFT proxy of \mvcnn pools RAFT flow per macroblock. For \mvmob, every proxy's displacements
enter the past or future channels wherever the clean field has a past or future vector. The masks thus stay those of
the clean clip. For \codecmv, APGD through S1 and S2 also runs with
EOT~\cite{athalye2018synthesizing} in the standard evaluation, and APGD through S3 with EOT ran on 100 clips but is not part of it. The pipelines themselves are deterministic, so EOT here averages gradients
over 8 draws of uniform input noise of half-width $1/255$.

\para{Proxies of the MPEG-4 Part~2 motion search.} The RAFT proxy of \streammv computes RAFT flow from each sampled
frame back to the group's I-frame. This flow is the differentiable counterpart of the accumulated motion vectors. The
proxy averages it over blocks and maps it to the codec's convention by a per-axis signed scale fitted on the clean clip.
The soft block matcher mirrors the motion search of MPEG-4 Part~2 as S3 mirrors that of H.264. For each $16\times16$
block, it takes a soft arg-min of the SAD of the luma (brightness) channel to the I-frame. It searches integer
displacements within $\pm40$ pixels at half resolution and applies the same per-axis scaling.

\para{Learned end-to-end surrogates.} For \mvcnn and \streammv we also train surrogates of the whole pipeline. We take 600 clips per
benchmark from folds 1--4, never the attacked fold. Each clip is realized in 10 versions, the clean clip and
perturbations of 1 to 4 gray levels of five kinds. The kinds are dense signs, Square-like patches, uniform noise, smooth
noise (as for the smooth draws), and mixtures of these. An attack makes these kinds of change. Every version is
encoded with the detector's codec and scored by the attacked model. The surrogate is a CNN that takes pairs of consecutive luma frames, reduces them to the
macroblock grid, and regresses the standardized score. Its loss is the score error plus five times the error of each
version's score change from its clean clip. This change is the local response that a gradient attack follows. We attack the checkpoint
whose predicted changes correlate best with the realized changes on a held-out 10\% of the clips (\cref{supp:surrogates}).

\subsection{Measurements Made without Attacking}
\label{supp:measure}

\para{Notation.} A clip $x\in[0,1]^d$ has $T=11$ frames of $H\times W=512\times512$ pixels. A detector rounds it to
8 bits with $Q$, scores it with $f=h\circ\phi\circ S\circ Q$ (\cref{eq:pipeline}), and flags it when $f(x)\ge\tau$.
A budget $\eps=k/255$ bounds $\norm{\delta}_\infty$. We measure the score's noise $\sigma(x)$, the headroom $z$, the shift $s$, its
direction $s_{\mathrm{odd}}$, the depth $z_{50}$, and $\Delta z_{50}$ as below, with the definitions of
\cref{sec:metrics}. The appendices use a few short names. One \emph{noise unit} is $\sigma(x)$, the unit of headroom, shift, and depth.
The \emph{depth beyond the twin} is $\Delta z_{50}$. A \emph{strong} direction has a 90\% interval over clips above 1
noise unit. The \emph{searches} are Square and SimBA, which keep only score-lowering changes. The \emph{shifted-lottery model} is the
prediction $\Delta z_{50}=s$. The \emph{shift probe} is the one-step measurement of $s$ below. An \emph{exclusive
evasion} is a clip evaded by one group of attacks but not by another. An attack makes $n$ realized checks per budget. Under Gaussian noise its random twin has the depth
$\zeta_n=-\Phi^{-1}(1-2^{-1/n})$, with $\Phi$ the standard normal distribution function.

\para{Clips.} We measure the quantities below on the first 100 flagged clips of each dataset in fold~0 (200 for
\streammv). Every result stated in noise units uses these clips.

\para{Noise unit and headroom.} The noise unit $\sigma(x)$ is the standard deviation of the realized score over 128
dense random $\pm1$-level sign perturbations, and the headroom is $z=(f(x)-\tau)/\sigma(x)$. The spread of local
perturbations, $\sigma_p(x)$, comes from 128 single-patch perturbations (5\% of one frame). An attack with local
perturbations uses $z_A=(f(x)-\tau)/\sigma_A(x)$ with its own spread.

\para{Shift and direction.} Let $u$ be a direction, such as the gradient through a proxy $g$, and let $\eps=1/255$.
Two queries give the changes of one step along $-\sign u$ and along $+\sign u$, $d_u=f(x-\eps\sign u)-f(x)$ and
$d_{-u}=f(x+\eps\sign u)-f(x)$. Sixty-four queries
give the changes $d^\pm_j$ of steps along $\pm r_j$ for 32 random sign directions $r_j$. These 66 queries per clip
define the shift
\begin{equation}
s=\frac{\bar d_{\mathrm{rand}}-d_u}{\sigma(x)},\qquad \bar d_{\mathrm{rand}}=\frac1{32}\sum_jd^+_j ,
\label{eq:supp_shift}
\end{equation}
how much more the step along $u$ lowers the score than a random step. Its odd part
$s_{\mathrm{odd}}=(d_{-u}-d_u)/(2\sigma(x))$ flips with the sign of $u$ and is the direction. Its even part
$s_{\mathrm{even}}=s-s_{\mathrm{odd}}$ is the part achieved by any step with that spatial structure, whatever its sign. A
negated proxy has $s(-u)=s_{\mathrm{even}}-s_{\mathrm{odd}}$. Reported values are medians over clips, so these
identities hold only approximately for the reported numbers. The shifted-lottery model uses $s$, which can differ from the direction.
For example, S3Cal on \mvcnn's
\aigvd clips has $s$~=~2.0 and a direction of 0.75.

\para{Depth.} For an attack, $z_{50}$ is the headroom at which a probit fit of evasion at $1/255$ against $z$ crosses one
half. A probit fit is a regression through the Gaussian distribution function. Each $z_{50}$ carries a 300-sample
bootstrap interval over clips. The depth beyond the twin, $\Delta z_{50}$, is the attack's $z_{50}$ minus that of its
random twin on the same clips, with a paired bootstrap interval. The twin has the attack's number of checks
(\cref{supp:attacks}). A cell is one combination of gradient attack, proxy, detector, and benchmark. Every cell has a
measured twin. The fit does not identify the depth in a cell where the attack or its twin evades more than 95\% or fewer than 5\% of
the clips (n.i.). The twin differs from the attack only in stepping along random vectors instead of the proxy.
Therefore $\Delta z_{50}$ isolates what following the proxy adds.

\subsection{Calibration and Statistics}
\label{supp:stats}

\para{Operating point.} The threshold $\tau$ gives a false-positive rate (FPR) of 5\% on the realized scores of the
2{,}000 real clips of the calibration split. With 100 false positives among 2{,}000 real clips, the true FPR is at
most 5.9\% with 95\% confidence, by the exact one-sided binomial (Clopper--Pearson) bound. Clean scores shift, and unattacked clips appear evaded, when the threshold is
calibrated on scores other than those on which success is measured. An example is a threshold set on
features of the original clips while success is measured on re-encoded clips. We therefore always calibrate and measure
success on the same realized scores.

\para{Attacked clips.} We attack only clips flagged at $\tau$. Every attacked clip thus starts flagged, and robust
accuracy without a budget is 100\%.

\para{Uncertainty.} The five folds vary the readout, the threshold, and the attacked clips. Attack randomness and
surrogate training are seeded per fold. Robust accuracy carries 95\% percentile bootstrap intervals over clips from 2{,}000
resamples (\cref{tab:supp_racc}), and the evasion rates in the figures carry 95\% bootstrap intervals over clips. The depths
$z_{50}$ and $\Delta z_{50}$ carry 300-sample bootstrap intervals (\cref{supp:measure}). \Cref{tab:supp_folds} reports
each fold separately.

\begin{table*}[tbp]
\centering
\caption{\textbf{Robust accuracy per generator} (fold~0, $1/255$). Each entry is the share of a generator's flagged
clips still flagged under a standard gradient evaluation (grad.) or under all attacks (all). Abbreviations as in \cref{tab:supp_clean}.}
\label{tab:supp_pergen}
\footnotesize
\setlength{\tabcolsep}{3.5pt}
\begin{tabular}{@{}ll cccc cccccc@{}}
\toprule
& & \multicolumn{4}{c}{\gvb} & \multicolumn{6}{c}{\aigvd} \\
\cmidrule(lr){3-6}\cmidrule(l){7-12}
Pipeline & & MS & Pika & T2VZ & VC2 & Acc & Cog & Hun & OS & PF & Wan \\
\midrule
\multirow{2}{*}{\streammv} & grad. & 58\% & 16\% & 78\% & 46\% & 9\% & 3\% & 0\% & 30\% & 3\% & 27\% \\
 & all & 0\% & 0\% & 0\% & 0\% & 0\% & 0\% & 0\% & 0\% & 0\% & 0\% \\
\midrule
\multirow{2}{*}{\codecmv} & grad. & 2\% & 6\% & 2\% & 12\% & 3\% & 0\% & 0\% & 0\% & 0\% & 9\% \\
 & all & 0\% & 4\% & 0\% & 2\% & 0\% & 0\% & 0\% & 0\% & 0\% & 0\% \\
\midrule
\multirow{2}{*}{\mvcnn} & grad. & 36\% & 6\% & 36\% & 18\% & 5\% & 21\% & 10\% & 18\% & 8\% & 46\% \\
 & all & 14\% & 0\% & 4\% & 2\% & 0\% & 13\% & 3\% & 8\% & 0\% & 24\% \\
\bottomrule
\end{tabular}
\end{table*}

\subsection{Do the Attacks Find Evasions That Exist?}
\label{supp:soundness}

This test checks whether our attacks find evasions that provably exist. Following~\cite{zimmermann2022increasing}, we
binarize each detector around a perturbation $x'$ of a flagged clip $x$ at budgets of 2 and 8 gray levels, where $x'$
is realized and inside the budget. We replace the readout by the hyperplane through the midpoint of the two realized
feature vectors. Then $x$ scores $+1$, $x'$ scores $-1$, and an evasion provably exists within the budget. A sound
attack must find it. \Cref{tab:supp_bin} reports the share of binarized detectors that each attack evades (4 clips per
dataset and fold, five folds). An attack passes when it evades at least one binarized detector at each budget. The test
thereby exercises its realization, scoring, and early-exit paths. Every attack passes on every pipeline, so the failures
of gradient attacks on the motion-vector detectors do not come from an implementation defect. The test does not show,
however, that a proxy is informative. A binarized detector flips under about half of all random perturbations, so
random draws pass it too (\cref{sec:dispersion}).

\section{Phantom Robustness in Detail}
\label{supp:extended}

\begin{table}[tbp]
\centering
\caption{\textbf{Binarization test}~\cite{zimmermann2022increasing}. Share of binarized detectors evaded by each attack, pooled over budgets of 2 and 8 gray levels,
both benchmarks, and five folds. Binarization plants a provable evasion within the budget. Gradient attacks use the pipeline's gradient, S3, or for \streammv the RAFT proxy.}
\label{tab:supp_bin}
\footnotesize
\setlength{\tabcolsep}{3.5pt}
\begin{tabular}{@{}lccccc@{}}
\toprule
Pipeline & PGD & APGD & Square & SimBA & NES \\
\midrule
\clipdet & 1.00 & 1.00 & .53 & 1.00 & .96 \\
\restrav & .82 & 1.00 & 1.00 & .96 & 1.00 \\
\flowts & .93 & .99 & 1.00 & 1.00 & .97 \\
\cliph & 1.00 & 1.00 & .50 & .90 & .94 \\
\codecmv & .74 & .91 & .89 & .97 & .86 \\
\mvcnn & .81 & .89 & 1.00 & 1.00 & .88 \\
\mvmob & .71 & .89 & .96 & 1.00 & .84 \\
\stream & 1.00 & 1.00 & 1.00 & 1.00 & .96 \\
\streammv & .86 & .96 & 1.00 & 1.00 & .91 \\
\fusl & .81 & 1.00 & 1.00 & .95 & 1.00 \\
\fusor & .96 & 1.00 & .72 & .93 & .93 \\
\bottomrule
\end{tabular}
\end{table}

This section extends the robust-accuracy results of \cref{sec:phantom}. \Cref{supp:racc} shows the phantom against the headroom and adds intervals, headroom strata, and two fusions.
\Cref{supp:gen_folds} breaks the results down by generator and fold, and \cref{supp:lead} gives the rule, fixed in
advance, by which we chose the detector that leads the paper. \Cref{supp:perceptual,sec:ranking,supp:transfer} cover the
perceptual cost of the evasions, the effect on detector comparisons, and the transfer of evasions across encoder
settings.

\subsection{Intervals, Headroom Strata, and Fusions}
\label{supp:racc}

\Cref{fig:zbins} plots the share of clips evaded against their headroom and so shows at which headroom the phantom
occurs. \Cref{tab:supp_racc} repeats the grad.\ and all columns of \cref{tab:main} with 95\% intervals, on all
attacked clips and on clips with $z\geq3$. The set of all attacks includes HopSkipJump, which sees labels only. On the
motion-vector detectors' clips with $z\geq3$, it evades 3\% to 16\%
(\cref{sec:conclusion}).

\Cref{tab:supp_racc} also adds the two fusions of \codecmv. In \fusl, the differentiable \restrav features give the
attacker a gradient, and \fusor inherits the gradient of \clipdet. In both fusions, the gradient evaluation and every
attack family agree to within 2 points. As on the control detectors, the evasions that only one attack family finds come from gradient attacks. They
alone evade 48\% and 80\% of the flagged \gvb clips of \fusl and
\fusor, whereas the searches alone evade at most 1\%.

\subsection{Generators and Folds}
\label{supp:gen_folds}

\Cref{tab:supp_pergen} breaks robust accuracy down by generator. The gradient evaluation reports higher robust
accuracy than all attacks together for every generator on \mvcnn, and for all but HunyuanVideo on \streammv, where
neither leaves a clip flagged. On \codecmv, whose phantom is smallest, the two evaluations tie on 4 of the 10
generators. \Cref{tab:supp_folds} repeats the comparison on folds 1--4. On each of them, we retrain the
readout and redraw the threshold and the attacked clips. The gap of \streammv replicates on every fold, and the two
control detectors show none. On folds 1--4 the gradient evaluation of \codecmv runs through S3 alone, so these folds replicate the fold-0
comparison with S3 alone. On fold~0, S3 alone leaves 8\% of the flagged \gvb clips flagged,
against 6\% with S1 and S2 added.

\subsection{Choosing the Lead Detector in Advance}
\label{supp:lead}

Without a direction, a gradient attack does not escape the lottery even when it checks every iterate. With $n=1{,}000$, PGD
through the RAFT proxy evades 25\% of the \streammv clips with $z\geq3$, about
as many as 1{,}000 random draws (22\%). Square evades
82\% of them (\cref{sec:phantomsub}). The exception is \mvcnn, whose S3Cal proxy has a
weak direction. We therefore decided in advance how to report \mvcnn.

We call a detector a \emph{phantom case} when its standard gradient evaluation reports robustness that all attacks together
remove. Before we ran the calibrated and learned proxies on \mvcnn, we fixed a rule on 2026-10-03. Under this rule, \mvcnn no longer counts as a phantom case if the best
calibrated or learned proxy evades at least 45\% of \gvb's clips with $z\geq3$ at $1/255$ with 1{,}000 checks, or 40\%
with APGD. We applied the rule when 68 of the 80 attack runs had finished.
S3Cal with 1{,}000 checks then evaded 46\%, against 50\% for Square. We therefore lead the paper with \streammv and
report \mvcnn as the detector on which a calibrated proxy nearly closes the gap.

On the complete run, S3Cal evades 41\% with 1{,}000 checks and
22\% with APGD, both below their thresholds. Square evades
50\% of these clips. By the rule, \mvcnn therefore counts as a phantom case, although S3Cal
is close to the 45\% threshold in both the partial and the complete results. S3Cal's measured direction explains why it
comes so close. Its step has a direction of 0.40 noise units on \gvb and a clear shift on
\aigvd ($s$~=~2.0). On \gvb, APGD and PGD with 1{,}000 checks go
0.8 and 0.8 deeper than their twins, more than the model predicts from S3Cal's
shift of 0.1. Both are among the model's misses (\cref{fig:supp_law}).

\subsection{Perceptual Cost}
\label{supp:perceptual}

\begin{table}[tbp]
\centering
\caption{\textbf{Perceptual cost of realized evasions} (fold~0, both benchmarks), as medians over evasions at the
smallest evading budget. LPIPS is a learned perceptual distance, SSIM structural similarity, PSNR peak signal-to-noise
ratio (dB), and VMAF a video quality score. Changed is the share of pixels changed, and $1/255$ the share of evasions at
one gray level.}
\label{tab:supp_perc}
\scriptsize
\setlength{\tabcolsep}{2.2pt}
\begin{tabular}{@{}llcccccc@{}}
\toprule
Pipeline & Attacks & LPIPS $\downarrow$ & SSIM $\uparrow$ & PSNR $\uparrow$ & VMAF $\uparrow$ & changed & $1/255$ \\
\midrule
\streammv & search & 0.0001 & 0.9995 & 60.0 & 99.7 & 7\% & 85\% \\
\streammv & grad. & 0.0075 & 0.9764 & 48.5 & 98.1 & 64\% & 52\% \\
\codecmv & search & 0.0000 & 0.9999 & 66.6 & 99.8 & 2\% & 94\% \\
\codecmv & grad. & 0.0023 & 0.9914 & 48.4 & 98.3 & 92\% & 82\% \\
\mvcnn & search & 0.0001 & 0.9995 & 61.2 & 99.7 & 4\% & 73\% \\
\mvcnn & grad. & 0.0153 & 0.9697 & 43.6 & 97.4 & 70\% & 41\% \\
\bottomrule
\end{tabular}
\end{table}

To check that the evasions behind the phantom are imperceptible, we compare every realized evasion at its
cost-to-evade with its clean clip (\cref{tab:supp_perc}). The metrics are the learned perceptual image patch
similarity (LPIPS, AlexNet features)~\cite{zhang2018unreasonable}, the structural similarity (SSIM)~\cite{wang2004image},
the peak signal-to-noise ratio (PSNR), and the Video Multimethod Assessment Fusion score (VMAF)~\cite{rassool2017vmaf}.
The searches keep only score-lowering changes, and their evasions remove the phantom. These evasions change a few percent of the pixels by one
gray level and are imperceptible by these metrics (\cref{sec:phantomsub}). On \streammv they change a median of
7\% of the pixels, at a PSNR of 60.0\,dB and an SSIM of
0.9995. The evasions behind the phantom are the search evasions at $1/255$ of clips that the
gradient evaluation leaves flagged. On \streammv these 127 evasions change a median of
10\% of the pixels, at a PSNR of 58.3\,dB. The table counts
only realized evasions, so an attack that failed at every budget does not enter it.

\subsection{Effect on Detector Comparisons}
\label{sec:ranking}

Phantom robustness can inflate the apparent advantage of a better detector. \mvcnn replaces \codecmv's 13
statistics by a CNN on the same H.264 field. On \gvb, this replacement adds +18 points of robust accuracy at $1/255$ under the
gradient evaluation, but +3 under all attacks. Thus 83\% of the apparent improvement is
phantom (82\% at $8/255$). Because the two detectors flag different clips, this comparison illustrates the
effect rather than estimating it in general.

\subsection{Transfer across Encoder Settings}
\label{supp:transfer}

The threat model fixes the platform's encoder settings (\cref{sec:threat}). We tested whether evasions found under
these settings carry over to other settings. For this, we took every evasion that Square and SimBA found on fold~0 and that still
verifies at the canonical settings. These are 550 evasions on \codecmv and 755 on
\mvcnn. We re-encoded each evasion, together with its clean clip, under the 30 encoder settings of \cref{supp:radius}.
They span CRFs from 18 to 38, motion-search ranges of 16 or 32 pixels, and the presets ultrafast, medium, and veryslow.
Where the detector still flags the clean clip under another setting, 28\% of the evasions on \codecmv and
24\% on \mvcnn still evade. The median over settings is 19\% and
17\%. Evasions carry over most often to settings with the canonical CRF of 23 (56\% and
43\%).

The settings also change the detectors' decisions on clean clips. Only 40\% and
55\% of the flagged clean clips stay flagged under another setting. Evasions, like a detector's
calibration, are specific to the settings. A robustness evaluation therefore has to use the platform's own settings,
and an attacker who does not know them has to query the platform, as the searches do.

\section{The Shifted Lottery, Measured}
\label{supp:law}

This section gives the evidence for the shifted-lottery model of \cref{sec:dispersion}. A \emph{cell} of the model is one combination of gradient attack, proxy, motion-vector detector, and benchmark. The
\emph{shift probe} measures the shift $s$ of a direction $u$ and its odd part $s_{\mathrm{odd}}$ with 66 queries per clip
(\cref{supp:measure}). \Cref{supp:law_cells} compares every cell with its random twin, and \cref{supp:tails} treats the
heavy tails of the score's noise. \Cref{supp:checks} tests the independence of the realized checks, and
\cref{supp:prereg} reports the predictions fixed before their runs.

\para{Summary.} Across the cells, the depth beyond the twin follows the shift with a correlation of
0.68. The mean error $\Delta z_{50}-s$ rises from 0.05 with 10 checks to
0.17 with 1{,}000. Within the model's scope, 11 of the 12
predictions fixed before their runs held. All 8 predictions for attacks that compound a direction
over many steps missed. The 90\% interval of $\Delta z_{50}$ contains $s$ in 65\% of the 95
combinations, against 90\% for a calibrated model. On the 56 combinations with $|s|<0.5$, the model
errs as much as predicting zero (0.65 against 0.65). Its advantage comes from
the other 39 (0.79 against 1.55), 20 of them
on \mvcnn.

\subsection{Every Cell against the Random Twin}
\label{supp:law_cells}

\begin{figure*}[tbp]
\centering
\includegraphics[width=\textwidth]{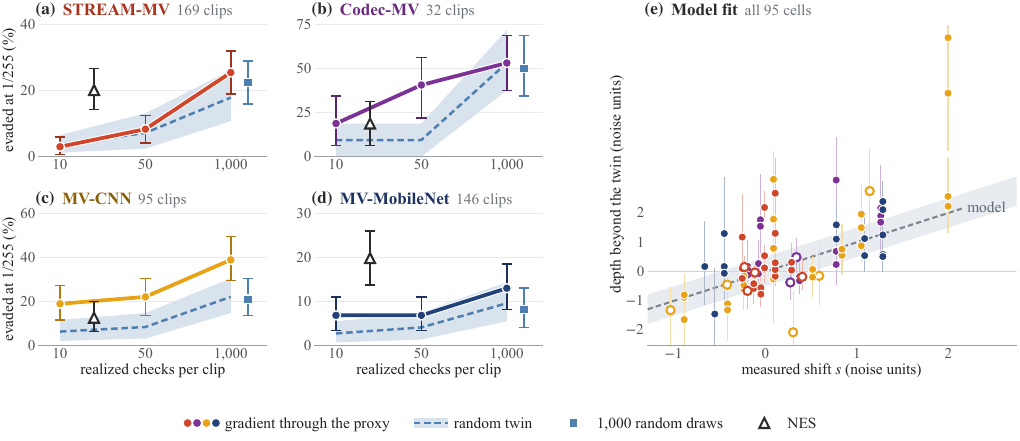}
\caption{\textbf{The lottery in full.} (a)--(d)~The panels of \cref{fig:lottery}a--c for all four detectors, each on
its own scale. Triangles mark NES at its 19 checks. (e)~Depth beyond the twin against the measured shift $s$ for every
cell, with 90\% intervals. Open markers are negated proxies.}
\label{fig:supp_lottery}
\end{figure*}

\begin{figure*}[tbp]
\centering
\includegraphics[width=\textwidth]{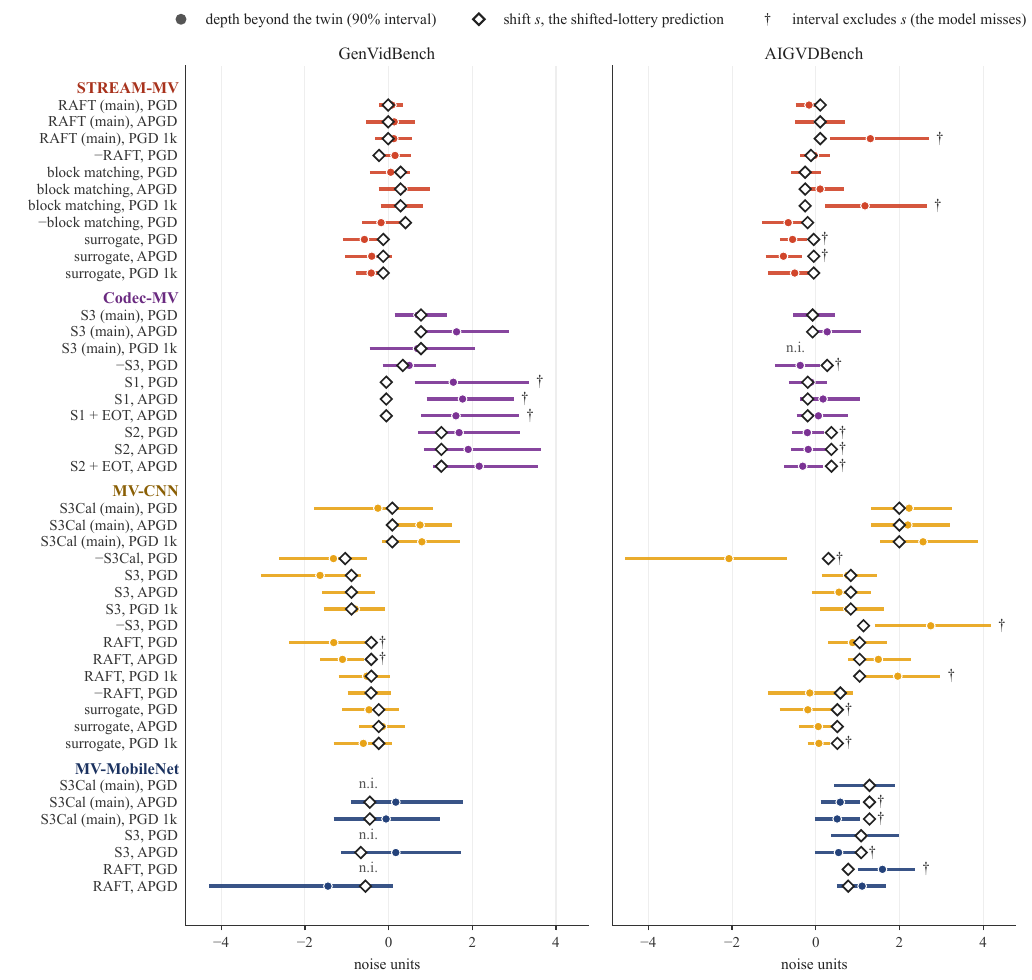}
\caption{\textbf{The shifted-lottery model, cell by cell} ($1/255$). Each row is a gradient attack along a fixed proxy
with 10 checks (PGD), 50 (APGD), or 1{,}000 (PGD 1k). Dots and bars give its depth beyond a random twin with the same
number of checks, $\Delta z_{50}$, with 90\% bootstrap intervals. Diamonds give the shift $s$, the model's prediction. A
dagger ($\dagger$) marks a miss, a cell whose interval excludes $s$, and n.i.\ a cell not identified because almost
every clip evades (\cref{supp:law_cells}).}
\label{fig:supp_law}
\end{figure*}

For every gradient attack along a fixed proxy on a motion-vector detector, \cref{fig:supp_law} compares the depth
beyond the twin $\Delta z_{50}$ (\cref{supp:measure}) with the shift $s$ measured without attacking.
\Cref{fig:supp_lottery} shows the same cells as one scatter, next to the evasion curves of all four detectors. Negated
proxies ran with 10 checks only, and $-$S3 on \mvcnn ran only on \aigvd. The fit does not identify cells where the attack or its twin evades more
than 95\% or fewer than 5\% of the clips. We leave out these 6 cells
and keep 95. Over them, the mean error $\Delta z_{50}-s$ is 0.30 noise units and the mean
absolute error 0.7. The correlation between $\Delta z_{50}$ and $s$ is 0.68. At 10, 50, and
1{,}000 checks, the mean error is 0.05, 0.64, and 0.17 noise units.
The mean absolute error is 0.6, 1.0, and 0.5 at the same numbers of
checks. The 90\% bootstrap interval of $\Delta z_{50}$ contains $s$ in 65\% of the cells, against 90\% for
a perfectly calibrated model. The daggers in \cref{fig:supp_law} mark the cells where it does not.

Leaving out one detector at a time keeps the mean absolute error between 0.61 and
0.78 noise units. The share of intervals that contain $s$ then stays between
62\% and 68\%. \mvcnn's S3Cal and RAFT proxies carry the largest
shifts. Without \mvcnn, $s$ spans only $-$0.7 to 1.3. The correlation then falls to
0.52, while the mean absolute error stays at 0.61. The fitted slope of
$\Delta z_{50}$ on $s$ becomes 0.90, against 1.41 on all cells. The correlation
thus reflects the spread of the shifts more than how closely the model fits, and \mvcnn's cells steepen the slope. For comparison,
predicting no depth beyond the twin on the same cells gives a mean absolute error of 1.0. The interval
of $\Delta z_{50}$ contains 0 in 49\% of the cells.

The largest misses are of two kinds. For negated proxies on \mvcnn's \aigvd clips, the single step of the shift probe
has a large even part (\cref{supp:measure}). This part does not carry over to an iterated attack along $-g$. On \streammv's \aigvd clips, PGD with
1{,}000 checks through the RAFT proxy goes 1.3 deeper than its twin,
against $s$~=~0.1, because its smooth perturbations spread the score more than the twin's dense ones. Smooth
random draws alone go 0.6 deeper than the dense twin. Attacks without a fixed proxy
lie outside the model's scope. For comparison, NES goes $-$0.4 to 3.8 deeper than its twin.
Square, SimBA, and the kept Square proposals of \cref{supp:kept} go 0.5 to 4.4 deeper than their twins where
the fit is identified, and deeper still on \streammv's \aigvd clips.

\subsection{Heavy Tails}
\label{supp:tails}

The Gaussian form of the model sets the absolute depth $\zeta_n$. Real scores have heavier tails, so the null
baselines evade clips above $\zeta_n$ (\cref{fig:lottery}a--c). Square's 1{,}000 proposals, each applied alone to the
clean clip, are independent draws. They have depths $z_{50}$ of 3.2 to 4.8 in their own
noise units, up to about 1.5 noise units beyond $\zeta_{1000}=3.2$ (\cref{tab:supp_x15}). Heavy tails raise
the $z_{50}$ of an attack and of its random twin alike, so they leave the comparison with the twin unchanged
(\cref{supp:proof_lottery}).

\subsection{Distinct Realized Checks}
\label{supp:checks}

\Cref{prop:lottery} assumes independent checks. A check that lands on a clip already checked repeats its score and
adds no new chance to evade. We therefore logged the hash and realized score of every check of PGD through each main
proxy and of its random twin, on fold~0 at $1/255$ with 100 clips per benchmark and detector. We did the same for APGD
through the RAFT proxy on \streammv. On the clips that an attack did not evade, PGD lands a mean of at least
9.9 of its 10 checks on distinct clips. APGD lands a mean of 47.1 of its 50
on distinct clips, because it rechecks its best point when it stalls. These repeated checks change its depth by only
$-$0.02 noise units. Within a clip, the lag-one autocorrelation of the checks' scores is
$-$0.12 to $-$0.01, for the proxies as for their twins, against $-1/9\approx-0.11$ for independent
draws. Repeated or correlated checks therefore do not explain any case in which an attack went less deep than predicted,
including attacks through the surrogates.

\subsection{Predictions Fixed before Their Runs}
\label{supp:prereg}

\para{\streammv on \gvb.} We froze this prediction on 2026-10-04 at 16:05 UTC, with a hash of the prediction file,
before reading any attack result on \streammv's \gvb clips with a measured $z$. It gives the evasion rate at $1/255$
and the depth $z_{50}$ of six attacks on these 100 clips. We calibrated a single offset to $\zeta_n$ on the
1{,}000-check random twin, already measured on the same clips. The prediction used the shift probe's
$s$~=~0.0 but no result of the six attacks. \Cref{tab:supp_prereg} lists the predictions for
PGD through the RAFT proxy and through its negation, for APGD, and for PGD with 1{,}000 checks. As references, it also
lists the 10-check random twin and 1{,}000 random draws. The hashed file does not contain the tolerance of $\pm0.8$ in $z_{50}$ or the bound
$z_{50}>6$ for Square. We wrote both into our plan at the same time. The bound for Square was not
blind, because a search that keeps only score-lowering changes had already evaded 88\% of these clips in an earlier run.

When the prediction was frozen, 3 of the 20 attack runs were writing partial results that had not been read.
We therefore report the outcome on all clips and on the 85 clips of the other 17 runs. All six
predictions held on both sets, with a largest deviation in $z_{50}$ of 0.33 (0.51 on the
smaller set). Square's $z_{50}$ lay beyond 6.

\para{\codecmv's negated S3.} We had not run \codecmv's S3 proxy negated, but its shift probe had already measured
the negated step on the clips to be attacked ($s$~=~0.34 on \gvb and 0.27 on
\aigvd). Before we defined the attack, we predicted that PGD with 10 checks along the negated proxy would go $s$ deeper than
its random twin, to within the model's band of $\pm0.5$. We froze this prediction on 2026-10-07 at 19:45 UTC
with a hash of the prediction file. On \gvb, the attack went 0.49 deeper than its twin (90\% interval $-$0.14
to 1.13), and the prediction held. On \aigvd, it went $-$0.37 deeper ($-$0.98 to
0.11). This lies 0.14 noise units outside the band, so the prediction missed.

\para{A dose-response test of the slope.} We ran PGD along $w\,\mathrm{sign}(u)+(1-w)\,v$, with $u$ a proxy's
gradient and $v$ a Gaussian direction redrawn at every realized check. Each check thus lands on a fresh dense corner of
the blended step. The weight $w$ sets the shift, from that of the random twin at $w=0$ (run in the same job) to that of
$u$ at $w=1$. We measured $s(w)$ with the shift probe. Before any attack ran, we predicted $\Delta z_{50}(w)=s(w)\pm0.5$
at each of four weights and a slope of $1\pm0.5$ (\cref{tab:supp_dose}), and we froze this prediction with a hash of
the prediction file.

On \mvcnn's \aigvd clips, we blended S3Cal's gradient with $w$ from 0.1 to 0.4, for $s$ from 0.0 to 0.8. All
four predictions held, with a mean absolute error of 0.19 and a slope of 0.95. The
frozen file names the first 100 clips of the attack set, a leftover of an earlier design, whereas the probes and the
attack used 200. We score the prediction as written, and all four predictions also hold on the 200 clips.

On \flowts's \gvb clips, we blended its exact gradient ($w$ from 0.03 to 0.2). We had sized the weights for shifts
below 2 noise units. The probes ran before we froze the prediction and instead measured $s$ from
4.8 to 9.9. We froze the prediction at these shifts. The blended direction stays
strong. At every weight, the lower bound of its 90\% interval is at least 3.50 noise units,
against at most 0.54 for the blended directions on \mvcnn. PGD compounds this direction over its
steps. It went 9.0 noise units deeper than the twin at $w=0.03$ and more than 15 at the larger
weights, so all four predictions and the slope missed. By the odds test's rule for a strong direction, fixed before
this run, these blended directions lie outside the model's scope. We drew the scope with that rule, however, only
after this test missed (\cref{sec:dispersion}). Like the control detectors' gradients, these blended directions show
that the model underestimates the depth of an attack that compounds its direction, rather than overstating it.

\begin{table}[tbp]
\centering
\caption{\textbf{NES with 10 times the queries} on \streammv's 100 clips per benchmark ($1/255$). Depth
$z_{50}$ predicted before the runs ($\pm0.5$) and observed, and the share of flagged clips evaded (NES with 10{,}000
queries). Gap closed is the share of the gap from grad.\ to Square that NES closes.}
\label{tab:supp_nes}
\scriptsize
\setlength{\tabcolsep}{2.3pt}
\begin{tabular}{@{}lcccccccc@{}}
\toprule
& \multicolumn{2}{c}{$z_{50}$, 5{,}000} & \multicolumn{2}{c}{$z_{50}$, 10{,}000} & \multicolumn{3}{c}{evaded} & gap \\
\cmidrule(lr){2-3}\cmidrule(lr){4-5}\cmidrule(lr){6-8}
Data & pred. & obs. & pred. & obs. & NES & Square & grad. & closed \\
\midrule
\gvb & 3.47 & 4.35 & 3.70 & 5.32 & 63\% & 87\% & 51\% & 33\% \\
\aigvd & 4.46 & 6.81 & 4.58 & 9.59 & 96\% & 98\% & 94\% & 50\% \\
\bottomrule
\end{tabular}
\end{table}

\para{NES with 10 times the queries.} We froze this prediction on 2026-10-11 at 15:19 UTC, with a hash of the
prediction file, before any run with more queries. From the model alone, it gives the depth of NES with 5{,}000 and
10{,}000 queries on \streammv's 100 clips per benchmark. The prediction was that NES's depth beyond its random twin
would stay at its value for 1{,}000 queries. Its $z_{50}$ would then follow that of the twin stopped after the same number of checks
($\pm0.5$). \Cref{tab:supp_nes} gives the predictions and the outcomes. All four predictions missed. NES went
deeper, because the weak direction that it estimates from the scores compounds over 98 and 196 steps. NES
re-estimates its direction at every step and has no fixed proxy, and we placed it outside the model's scope only after
this test missed. On the same clips, NES with 10{,}000 queries evades 63\% and
96\% of the flagged \gvb and \aigvd clips at $1/255$. Square with 1{,}000 queries evades
87\% and 98\%, and the standard gradient evaluation 51\% and
94\%. NES thus closes 33\% and 50\% of
the gap from the gradient evaluation to Square, at 10 times Square's cost.

\para{Together.} Within the model's scope, 11 of the 12 predictions fixed before
their runs held. Predicting no depth beyond the twin would pass 9 of them, because the 6
predictions on \streammv have $s$ near zero. These six test how the lottery's depth grows with $n$, and the dose
series on \mvcnn therefore provides the test of the shift. Where a direction compounds over many steps, all
8 predictions missed, each by underestimating the depth. They concerned NES with 10 times the
queries and the blended \flowts gradient. NES compounds the weak direction that it estimates from the scores, and the
blended gradient's direction stayed strong. We had meant both as tests within the scope and drew its boundary after
they missed. The boundary excludes attacks without a fixed proxy. It also excludes strong directions, as defined by the odds test's existing
rule. The control detectors' gradients meet this rule as well (\cref{tab:supp_odds}).

\section{No Usable Direction}
\label{supp:mechanism}

This section gives the evidence for \cref{sec:slope}. \Cref{supp:radius} shows that the encoder adds no invariance
that could make phantom robustness real. The best proxies of \codecmv carry almost no direction (\cref{supp:ladder}), and
surrogates learned from the detectors' scores do not recover one (\cref{supp:surrogates}). In \cref{supp:slices}, slices
of the realized score around flagged clips show that a plane explains little of a motion-vector detector's score.
\Cref{supp:domain} shows that the direction is lost where the signal changes domain.

\subsection{The Encoder Adds Almost No Invariance}
\label{supp:radius}

Phantom robustness could be real invariance if the encoder ignored small perturbations. To test this, we measure the
invariance radius of a clip $x$ (\cref{supp:proof_pwc}) along directions $v$ with $\norm{v}_\infty=1$. Along $v$, the
radius is the smallest $\lambda$ for which the motion field of $Q(x+\lambda v)$ differs from that of $Q(x)$. We find it by
bisection on $[0,8/255]$ to a tolerance of $10^{-5}$, after the gates of \cref{supp:realization}. The directions are the
sign of S3's gradient, a Gaussian vector scaled to $\norm{v}_\infty=1$, a coherent shift of the whole clip by one gray
level, and three dense random sign vectors. If the smallest $\lambda$ that we test already changes the field, we report the
radius as censored below it.

\Cref{tab:supp_radius} lists the radius in units of $\frac1{510}$, the lower bound of \cref{prop:pwc}. Along dense sign
directions, the radius equals $\frac1{510}$ for every clip at every encoder setting. At the canonical setting, it also
equals $\frac1{510}$ along the coherent shift and along the sign of S3's gradient. Along the scaled Gaussian direction,
rounding first changes only the few pixels with the largest coordinates, and these changes do not always move a
motion vector. The median radius is then 1.15 times $\frac1{510}$, the only trace of invariance that the
encoder adds, as \cref{prop:pwc} allows.

\subsection{The Three Proxies of \codecmv}
\label{supp:ladder}

We give gradient attacks on \codecmv every advantage (\cref{tab:proxy}). Its three proxies, described in
\cref{supp:proxies}, are a per-frame CNN (S1), a spatiotemporal CNN (S2), and a differentiable motion search (S3). All
three belong to its standard gradient evaluation, and APGD through S1 and S2 also runs there with EOT. APGD through S3
with EOT ran on 100 clips outside this evaluation.

S2 predicts the 13 statistics of held-out clips well ($R^2$ up to 0.78), and its step shifts the realized
score by $s$~=~1.3 noise units on \gvb. Most of that shift does not reverse with the sign, however.
Its direction is therefore only 0.22, like S3's 0.21, and S1 has none
($-$0.07). S1 and S2 fit clip-level statistics, but a one-level change can flip a block's best match,
partition, or skip decision. Existing differentiable codec proxies model rate and decoded pixels, not motion
vectors~\cite{tian2021self,reich2024deep,xu2026differentiable}.

Most of \codecmv's \gvb clips have headroom below 3 (median 1.3). Each attack family therefore
evades many of them. Even 1{,}000 random draws evade 92\% of the 200 \gvb clips on which every proxy and the random twin ran (pooled over
folds, as in \cref{tab:proxy}). With 10 checks, every proxy evades more clips
than its random twin, including S1, whose shift is not positive. PGD evades 70\% of the clips
through S2, 62\% through S1, and 66\% through S3. Along random directions it
evades 52\%. The steps of S1 and S2 are spatially smoother than dense random signs and therefore
move the score more. Smooth random draws show the same effect (\cref{supp:law_cells}). Because of this effect, the \gvb
cells of S1 and S2 also lie above the model's prediction in \cref{fig:supp_law}.

With all three proxies, the standard gradient evaluation leaves 6\% of the flagged \gvb clips
flagged, against 2\% under all attacks. The phantom is small on clips this close to the
threshold. On the clips with $z\geq3$, robust accuracy is 21\% under the gradient evaluation against 7\% under all attacks,
a difference of 4 clips that is not significant ($p=0.125$, exact sign
test).

\subsection{Learned End-to-End Surrogates}
\label{supp:surrogates}

\begin{table}[tbp]
\centering
\caption{\textbf{Invariance radius} of \codecmv over 200 clips, in units of the bound $\frac1{510}$ of
\cref{prop:pwc}. Median and share of clips at exactly $\frac1{510}$, pooled over encoder settings. The canonical setting
is CRF 23, range 16, and the medium preset. All settings combine CRF 18--38, ranges 16 and 32, and the presets
ultrafast, medium, and veryslow.}
\label{tab:supp_radius}
\footnotesize
\setlength{\tabcolsep}{3pt}
\begin{tabular}{@{}llcc@{}}
\toprule
Direction & Settings & Median & At $\frac1{510}$ \\
\midrule
dense sign & all 30 & 1.00 & 100\% \\
coherent shift & canonical & 1.00 & 100\% \\
proxy gradient (S3) & canonical & 1.00 & 100\% \\
Gaussian & canonical & 1.15 & 6\% \\
\bottomrule
\end{tabular}
\end{table}

The surrogates of \cref{supp:proxies} learn which clips score high, but not how one clip's score responds to a gray-level
change. Only the latter gives an attack a direction. On held-out clips, their predicted changes of one clip's score
correlate with the realized changes at only 0.16 on \gvb and 0.16 on \aigvd for
\mvcnn. For \streammv the correlations are 0.10 and 0.05. The same
checkpoints rank clean clips against each other with correlations of 0.65 and
$-$0.20 for \mvcnn. For \streammv these are 0.36 and
0.10. Their shift is at most 0.5 noise units and their direction at most
0.16. PGD along them goes no deeper than its random twin (\cref{tab:supp_directions}).

\subsection{Score Slices}
\label{supp:slices}

\begin{figure*}[tbp]
\centering
\includegraphics[width=\textwidth]{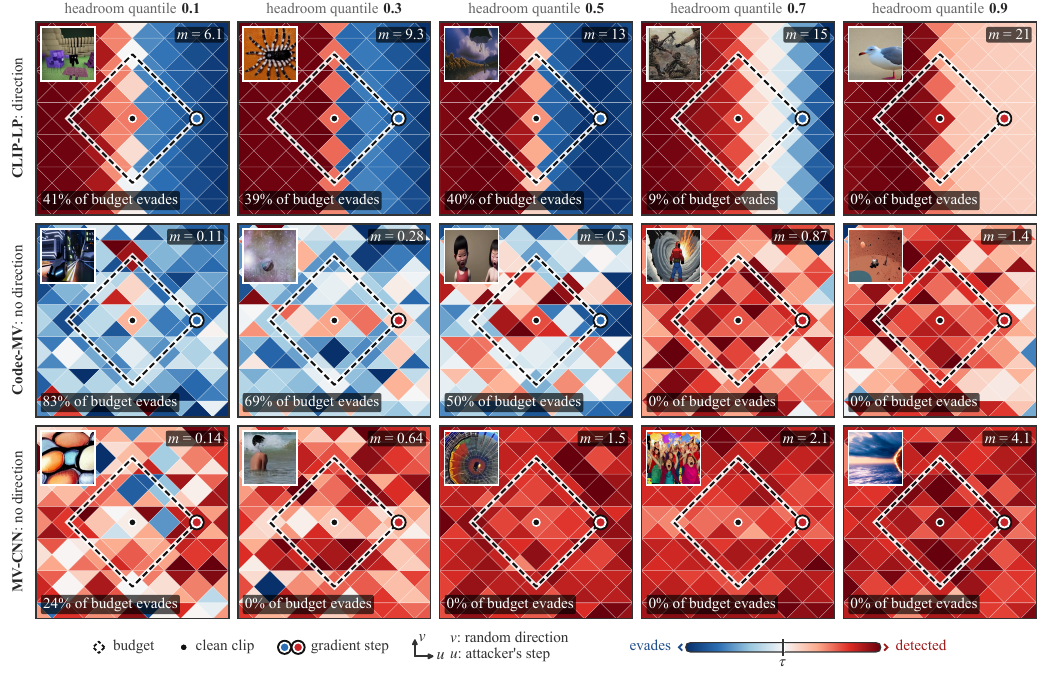}
\caption{\textbf{Realized score slices} around five flagged clips per detector. Columns are headroom quantiles, and the clips at 0.5
are those of \cref{fig:taxonomy}. Insets show each clip's middle frame. Each tile is one realized clip
$x+\eps(a\,u+b\,v)$ with $\eps=2/255$ and a random direction $v$. The step $u$ follows the sign of the exact gradient for
\clipdet and of S3's gradient for the motion-vector detectors (uncalibrated for \mvcnn). Colors are scaled per panel.
Bottom-left labels give the share of the budget that evades. Top-right labels give the score above the threshold,
$m=f(x)-\tau$.}
\label{fig:supp_slices}
\end{figure*}

\Cref{fig:supp_slices} repeats the slices of \cref{fig:taxonomy} for five clips per detector. By a rule fixed before
plotting, they are the clips at the headroom quantiles 0.1, 0.3, 0.5, 0.7, and 0.9 among the first 40 flagged clips of
\gvb fold~0. At quantile 0.1, the rule selects for \codecmv an AI-generated depiction of a real public figure, so
\cref{fig:supp_slices} shows the next clip in headroom order instead.

With $\eps=2/255$, the realized clip depends on $(a,b)$ only through $\mathrm{round}(2(a\pm b))$ and
$\mathrm{round}(2b)$. Every slice is therefore a mosaic of tiles. Each tile is one realized 8-bit clip, so every grid
point of a tile carries the same score. We draw tiles at their exact boundaries. A plane fitted inside the budget explains
74\% to 85\% of the score variance for \clipdet but at most 7\% for
\codecmv and \mvcnn. On the \codecmv clip at quantile 0.3, the S3 step lands in a flagged tile although most of the
budget evades.

\begin{table}[tbp]
\centering
\caption{\textbf{Every advantage for gradient attacks} on \codecmv (\gvb, $1/255$), on the 200 clips
on which every proxy and the random twin ran, pooled over folds. Shift $s$ of one proxy step and share of clips evaded by
PGD with 10 checks and APGD with 50 (subscript 1 for $1/255$). A dash marks an entry that does not apply or a run not
made.}
\label{tab:proxy}
\footnotesize
\setlength{\tabcolsep}{3.3pt}
\begin{tabular}{@{}llccc@{}}
\toprule
Direction & EOT & $s$ $\uparrow$ & PGD$_{1}$ $\uparrow$ & APGD$_{1}$ $\uparrow$ \\
\midrule
\multicolumn{5}{@{}l}{\emph{Reference stages}} \\
exact gradient, \flowts & -- & 11.0 & 100\% & 100\% \\
identity, \cliph & -- & 29.0 & 51\% & 41\% \\
\midrule
\multicolumn{5}{@{}l}{\emph{Directions for the motion search of \codecmv}} \\
random (control) & -- & 0 & 52\% & -- \\
S1 per-frame CNN & \xmark & $-$0.1 & 62\% & 76\% \\
S1 per-frame CNN & \cmark & -- & -- & 76\% \\
S2 3D CNN & \xmark & 1.3 & 70\% & 84\% \\
S2 3D CNN & \cmark & -- & -- & 81\% \\
S3 soft motion search & \xmark & 0.8 & 66\% & 79\% \\
S3 soft motion search & \cmark & -- & -- & 78\% \\
\midrule
best score-based attack, no proxy & -- & -- & \multicolumn{2}{c}{96\%} \\
\bottomrule
\end{tabular}
\end{table}

\subsection{Where the Direction Is Lost}
\label{supp:domain}

Whether a pipeline keeps a direction is not determined by how strongly its codec couples its decisions. H.264 spreads a patch's effect
as widely in \cliph as in \codecmv. In these two pipelines, one patch moves the score 0.57 and
0.75 times as much as dense noise, against 0.11 for \clipdet (\cref{supp:spread}). Yet
\cliph keeps a direction ($s$~=~29.0), whereas \streammv, whose encoder changes few
vectors per patch, has none. In our pipelines, the codec that decodes back to pixels passed the pixel-space gradient
through, and the codecs that only yield vectors did not.

We do not model why the codecs that only yield vectors lose the direction. Our measurements show only that they do in
these pipelines, for every proxy that we built.

\section{Why Searches Escape the Lottery, and Changes That Do Not Add Up}
\label{supp:keep}

This section gives the evidence for \cref{sec:accum}. We first show why changes do not add up behind H.264
(\cref{supp:addup}). We then compare the same Square proposals kept and not kept (\cref{supp:kept}) and take one joint
step along the best proposals (\cref{supp:joint}). The last two subsections measure the encoder's footprint
(\cref{supp:footprint}) and the spread of local perturbations (\cref{supp:spread}).

\subsection{Why Changes Do Not Add Up behind H.264}
\label{supp:addup}

\begin{figure}[tbp]
\centering
\includegraphics[width=\linewidth]{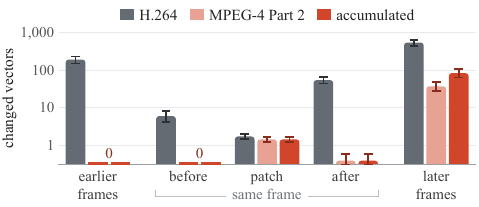}
\caption{\textbf{Footprint of one patch.} Motion vectors changed by one $\pm1$-level $32\times32$ patch, by location
(mean over patches, 95\% intervals). Only H.264 also changes vectors before the patch and in earlier frames.}
\label{fig:supp_footprint}
\end{figure}

H.264's motion search starts from neighboring vectors and earlier frames, and its rate control couples all decisions.
One $\pm1$-level $32\times32$ patch therefore changes a median of 267 vectors over
6 frames. In 58\% of the cases, it also changes vectors coded before the patch
(\cref{fig:supp_footprint}). To test whether gains add up, we score each of Square's 1{,}000 proposals on the clean clip.
We then take one joint step along the $k$ best improving, disjoint ones. At $k=100$, this step achieves
0.007 of the sum of their single drops on \codecmv, 0.006 on \mvcnn, and
0.013 on \cliph. It achieves 0.28 on \flowts, which has no codec. On \streammv, whose
MPEG-4 Part~2 encoder keeps changes more local, it achieves 0.14 (\cref{fig:mechanism}c,
\cref{supp:joint}).

\subsection{Kept versus Not Kept}
\label{supp:kept}

We compare three experimental arms on the clips of \cref{supp:measure}, each making 1{,}000 realized queries at $1/255$
(\cref{fig:mechanism}b). Each proposal sets one square patch of one frame to $x\pm\eps$ per channel, following Square's
schedule of patch sizes. \emph{Kept} applies Square's proposals to the best clip so far and keeps each one if the score
drops. This arm is Square with all 1{,}000 queries. \emph{Not kept} applies the same proposal sequence (same seed) to the clean
clip, one at a time. Its best score is therefore the best of 1{,}000 independent draws. \emph{Dense} draws independent
dense random-sign perturbations. Kept and not kept thus differ only in whether gains are kept.

\Cref{tab:supp_x15} gives each arm's $z_{50}$ in its own noise units. These are the patch spread $\sigma_p$ for the
proposals, kept or not, and the dense spread $\sigma$ for dense draws. For pairs of proposals on different frames, the sum
of their single changes predicts their joint change only on \streammv (median $R^2$ of 0.98), not on
\mvcnn (0.34) or \codecmv (0.06). Larger sets add up on none (\cref{supp:joint}). A
fourth arm applies the 10 best proposals of each round together without testing the joint step. We call it commit
ten best (\cref{supp:attacks}). On \streammv, whose encoder keeps changes local, even this arm evades
68\% of the clips with $z\geq3$.

\subsection{One Joint Step along the Best Proposals}
\label{supp:joint}

We regenerate the 1{,}000 proposals of the kept arm from the same seed and score each one alone on the clean clip. We rank the improving ones by
their gain. Going down the ranking, we drop a proposal if its patch overlaps one already selected in the same frame. We
then apply the top $k$ that remain jointly in one step, for $k\in\{1,3,10,30,100,\text{all}\}$ (\cref{fig:mechanism}c).
At $k=1$ the joint step is a single proposal, and it reproduces its measured drop exactly because the pipelines are
deterministic.

After dropping overlaps, a median of 290 proposals remain on \mvcnn and 230
on \streammv. With all of them, the summed single changes predict a drop of 35 (\mvcnn) and
8 (\streammv) times the clip's score above the threshold, $f(x)-\tau$. The joint step achieves drops of
0.21 and 0.91 times that score.

As a check, we run the same step on the control detectors \flowts and \cliph, using the first 15 clips per dataset, at
$1/255$ and $4/255$. At $k=100$, the joint step achieves 0.28 ($1/255$) and
0.17 ($4/255$) of the predicted drop on \flowts. On \cliph it achieves only
0.013 and 0.029, as little as on \codecmv and \mvcnn. Yet \cliph has a
direction ($s$~=~29.0). The joint step therefore measures how changes add up through the
codec, not whether a direction exists. At some $k$, the joint step evades at $1/255$ on 43\% of the \flowts clips and
0\% of the \cliph clips.

\subsection{The Encoder's Footprint}
\label{supp:footprint}

To see which motion vectors one patch changes, we draw 40 random $32\times32$ patches in each of
50 fold-0 clips, each patch in one frame. A patch changes every pixel in it by $\pm1$ level, with one sign per
channel. We compare the H.264 motion fields of the patched and the clean clip macroblock by macroblock. We do so under the canonical
settings and under settings that each remove one coupling of the encoder's decisions (\cref{fig:supp_footprint}).

Under the canonical settings, one patch changes a median of 267 vectors over 6
frames. A median of 1 of them lies inside the patch. Of the patches, 58\% change
vectors earlier in raster order or in earlier frames, and 88\% change vectors more than four macroblocks
away. Constant quantization removes the coupling through rate control (median 58), and so does disabling the
macroblock tree (100). Without B-frames, the change propagates through more reference frames
(622). With every coupling removed, changes no longer reach earlier frames
(2\%) but still spread forward (median 273).

STREAM's MPEG-4 Part~2 stage keeps the effect of a patch far more local, as the same patches show on 50 clips of \streammv's attack
set. One patch changes a median of 9 vectors over 3 frames, none of them
earlier in raster order or in earlier frames (0\%). Vectors in later frames change for
73\% of the patches. \streammv reads the vectors accumulated to the I-frame, and there the changes cover
22 vectors over 4 frames.

\subsection{Spread of Local Perturbations}
\label{supp:spread}

The farther the effect of one patch reaches, the more it moves the score compared with dense noise. We measure this as the
ratio of the single-patch spread $\sigma_p$ to the dense spread $\sigma$. Without a codec, the ratio is
0.11 for \clipdet, 0.17 for \restrav, and 0.18 for \flowts. Behind
MPEG-4 Part~2, it is 0.28 for \stream and 0.30 for \streammv. Behind H.264, it is
0.57 for \cliph, 0.66 for \mvcnn, and 0.75 for \codecmv. \cliph
shares H.264's spread and keeps a direction, whereas \streammv has a local footprint and no direction. The spread therefore
explains why changes do not add up behind H.264, not why there is no direction.

On the motion-vector detectors, the spread growth $\sigma_4/\sigma_1$ is only 1.14 (\streammv),
1.03 (\codecmv), and 1.05 (\mvcnn). On the differentiable detectors, it is
1.81 (\clipdet), 2.29 (\restrav), and 2.17 (\flowts). On a motion-vector detector, the odds
that one check evades therefore barely grow with the budget (\cref{tab:pipelines}).
\section{The Odds Test, Detector by Detector}
\label{supp:odds}

We apply the odds test of \cref{sec:protocol} to every detector and benchmark (\cref{tab:supp_odds}). A strong direction compounds over steps, so the test trusts a gradient evaluation along it even where some flagged
clips lie beyond the model's depth, as on most control detectors. We computed the 90\% interval of each direction from
20{,}000 bootstrap resamples, with a seed fixed per detector, benchmark, and proxy. No verdict near the bar of 1 noise
unit therefore depends on Monte Carlo noise.

The test agrees with the full evaluation on 17 of the 18 pairs. Here, agreement means that the test
flags exactly the pairs on which the searches have exclusive evasions. The test agrees on 15 pairs if we score it against whether the grad.\ and all columns of
\cref{tab:main} agree. The two counts differ because on \cliph, PGD with 1{,}000 checks evades clips that the standard
gradient evaluation leaves flagged. The baseline rule flags every pipeline whose proxy is not the identity, and it agrees on
18 pairs. On the held-out JPEG/DCT detector, it errs on both benchmarks, where the test is correct
(\cref{sec:protocol}). All verdicts follow the direction alone, because every motion-vector proxy leaves at least 9\% of the
flagged clips beyond its depth. The strongest motion-vector proxy is S3Cal on
\mvcnn's \aigvd clips, with a direction of 0.75 (90\% interval 0.37 to
1.10). Among the control directions that the test trusts, the weakest has a lower bound of 1.03. Any threshold for a strong
direction between 0.37 and 1.03 noise units therefore gives the same verdicts.

The test's one false alarm is \flowts on \aigvd, the pair with the lowest clean AUC
(0.54). No search beats the gradient evaluation of this pair, but with only
70 flagged clips, the interval of its direction is too wide to lie above 1 noise unit.

\para{A prospective check on \mvmob.} The window of thresholds comes from the pairs on which the test is scored.
\mvmob therefore gives the test its only prospective check. Before any attack on \mvmob ran, we froze the test's verdict
on it (2026-10-12, 05:54 UTC, with a hash of the verdict file). We computed this verdict from \mvmob's headroom and
shift probes. None of its three proxies has a strong
direction. The strongest is S3Cal on \aigvd, with $s_{\mathrm{odd}}=0.18$ (90\% interval 0.04 to 0.32). The model's depth
leaves 49\% to 98\% of the flagged clips beyond it, so the test flags \mvmob on both benchmarks. Both verdicts held, since
the searches had exclusive evasions on 13\% of the flagged \gvb clips and
15\% of the flagged \aigvd clips (\cref{tab:supp_odds,tab:main}).

\begin{table}[tbp]
\centering
\caption{\textbf{The odds test, detector by detector} (fold~0, $1/255$). The deciding proxy is one that the
test trusts, if any, else the one with the strongest direction, shown with its direction $s_{\mathrm{odd}}$ and 90\%
interval. Depth is the model's $\zeta_{50}+s$ for APGD's 50 checks, and beyond is the share of flagged clips past it.
Only kept is the share that only the searches evade (\cref{tab:main}).}
\label{tab:supp_odds}
\scriptsize
\setlength{\tabcolsep}{2.0pt}
\begin{tabular}{@{}llcccll@{}}
\toprule
Detector & Proxy & $s_{\mathrm{odd}}$ [90\% interval] & depth & beyond & verdict & only kept \\
\midrule
\multicolumn{7}{@{}l}{\emph{\gvb}} \\
\clipdet & gradient & 61.62 [55.66, 70.03] & 60.5 & 66\% & trust & 0\% \\
\restrav & gradient & 10.66 [9.11, 13.78] & 51.3 & 20\% & trust & 0\% \\
\flowts & gradient & 1.74 [1.03, 4.69] & 13.2 & 31\% & trust & 0\% \\
\cliph & identity & 30.44 [27.54, 33.34] & 31.3 & 53\% & trust & 0\% \\
\stream & identity & 31.44 [25.63, 39.86] & 36.2 & 38\% & trust & 0\% \\
\codecmv & S3, S2 & 0.21 [0.07, 0.37] & 3.0 & 28\% & flag & 2\% \\
\mvcnn & S3Cal & 0.40 [0.16, 0.59] & 2.3 & 71\% & flag & 10\% \\
\mvmob & S3Cal & 0.14 [$-$0.09, 0.20] & 1.8 & 98\% & flag & 13\% \\
\streammv & RAFT & 0.05 [$-$0.07, 0.16] & 2.2 & 71\% & flag & 35\% \\
\midrule
\multicolumn{7}{@{}l}{\emph{\aigvd}} \\
\clipdet & gradient & 73.47 [64.47, 78.51] & 97.9 & 22\% & trust & 0\% \\
\restrav & gradient & 12.93 [8.25, 16.21] & 53.7 & 2\% & trust & 0\% \\
\flowts & gradient & 1.18 [0.10, 2.04] & 5.0 & 43\% & flag & 0\% \\
\cliph & identity & 33.66 [30.26, 34.98] & 39.8 & 13\% & trust & 0\% \\
\stream & identity & 21.70 [19.33, 26.75] & 27.7 & 15\% & trust & 0\% \\
\codecmv & S2 & 0.10 [$-$0.01, 0.25] & 2.6 & 9\% & flag & 2\% \\
\mvcnn & S3Cal & 0.75 [0.37, 1.10] & 4.2 & 30\% & flag & 4\% \\
\mvmob & S3Cal & 0.18 [0.04, 0.32] & 3.5 & 49\% & flag & 15\% \\
\streammv & RAFT & 0.07 [$-$0.15, 0.17] & 2.3 & 33\% & flag & 11\% \\
\bottomrule
\end{tabular}
\end{table}

\subsection{What to Run Where the Test Flags}
\label{supp:complete}

Where the odds test flags the gradient evaluation (\cref{sec:protocol}), we recommend a \emph{family-complete}
evaluation. It adapts long-standing advice~\cite{carlini2019evaluating,croce2022evaluating} to nondifferentiable
stages in four steps. First, it realizes every adversarial clip through the full pipeline and sets the threshold on
real clips scored the same way. Second, it runs every attack family, including a search that keeps only score-lowering changes, such as
Square or SimBA. The search makes at least 1{,}000 queries. This matches the 1{,}000 realized checks of the most thorough gradient
attack. Third, it checks that the search has converged. On the clips that all attacks leave flagged, it runs the
search again from a new random start with 10{,}000 queries and adds this run to the attacks. Clips that this run evades
show that the first search stopped short. The check runs only on clips that stay flagged, so it costs least where the
attacks already succeed. Fourth, it reports robust accuracy per budget under all attacks
together, with each family's exclusive evasions. A family-complete evaluation costs at most 23 CPU-hours for 1{,}000 queries on 200 clips.

AutoAttack~\cite{croce2020reliable} already pairs APGD with Square. These two attacks leave
14\% of \streammv's flagged \gvb clips flagged, against 0\% under all attacks. On \mvcnn's \gvb and \aigvd clips they
leave 22\% and 26\%, against 5\% and
9\% under all attacks. On \mvmob's \aigvd clips they leave 20\%, against
3\%. Yet only one audited evaluation of video detectors runs a search that keeps only score-lowering changes, and it attacks frame-level face detectors~\cite{pinhasov2024xai} (\cref{supp:audit}).

\section{How Published Forensic Detectors Are Evaluated}
\label{supp:audit}

To measure how often published evaluations rely on gradient attacks alone (\cref{sec:related,sec:protocol}), we audited
27 papers from 2020 to 2026, 9 of them on video detectors. A paper qualifies if it attacks a detector of
manipulated or AI-generated media and mainly studies the robustness of such detectors to evasion. We found 22 papers by targeted
searches rather than a systematic database search, and five more in a later literature
check~\cite{lachner2026injecting,musso2026benchmarking,meng2024ava,sturza2026evaluating,mamede2026what}. We read every
paper in full except the three marked $^\ddagger$. \Cref{tab:robustness_audit} records each paper's attack families and
how nondifferentiable processing enters its evaluation.

Query-based attacks here are NES, decision-based attacks, Square, and SimBA. Fifteen papers run no query-based
attack and rely on white-box gradient, transfer, universal, or handcrafted perturbations. Four use NES as their only
query-based attack, three on video
detectors~\cite{hussain2021adversarial,hussain2022exposing,prashnani2025generalizable} and one on image
detectors~\cite{mavali2026adversarial}. A fifth runs NES and a score-based genetic search over face
attributes~\cite{meng2024ava}. In one, the only query-based attack is decision-based~\cite{hooda2024d4}. Six run a
search that keeps only score-lowering changes, three on AI-generated image detectors~\cite{guo2026ai,xie2026take,zhang2025adversarially},
two on face image detectors~\cite{sturza2026evaluating,mamede2026what}, and one on frame-level face
detectors~\cite{pinhasov2024xai}. That last search bypasses the H.264 compression of the detectors' input.

No paper attacks a compressed-domain detector. Where compression enters an evaluation, it is applied only after the attack, written into the
quantized H.264 coefficients after a white-box attack~\cite{lachner2026injecting}, or modeled by differentiable
pixel-domain proxies, some under EOT~\cite{hussain2021adversarial,derosa2024exploring,budhkar2026deployment}. Five evaluations attack through nondifferentiable or random processing with EOT or a
differentiable approximation~\cite{neekhara2021adversarial,hussain2021adversarial,hussain2022exposing,derosa2024exploring,budhkar2026deployment}.
Three of them run no query-based attack, and two run only NES. Only one paper explicitly claims that motion features make a detector robust to gradient
attacks, based on a single NES attack of at most 25 steps~\cite{prashnani2025generalizable}. On our motion-vector
detectors, NES with 19 steps removes at most 19\% of the phantom (\cref{sec:slope}).

On one image detector, Square evaded 60--82\% of the images at a budget where gradient attacks evaded at most
4\%~\cite{xie2026take}. That paper leaves this gap unexplained, and SimBA was weak on the same detector. The detector
has no codec stage, so we do not count the gap as evidence for the mechanism of \cref{sec:why}.

\begin{table*}[tbp]
\centering
\footnotesize
\setlength{\tabcolsep}{3.5pt}
\caption{\textbf{Attack families in 27 published robustness evaluations of forensic detectors} (2020--2026). WB is white-box gradient attacks, TR transfer, UAP universal perturbations, NES score-based
gradient estimates, Keep greedy score-based searches (Square, SimBA), DEC label-only attacks, and Other semantic,
generative, or handcrafted perturbations or purification. Pipeline stage gives where nondifferentiable processing
enters (``after'' means only after the attack). $^\dagger$Preprint. $^\ddagger$Verified only from the challenge website,
abstract, poster, or code. $^{*}$Spectral masks, optimizer not stated.
$^{\S}$Square inside AutoAttack, run on the source models to make transfer examples.}
\label{tab:robustness_audit}
\resizebox{\textwidth}{!}{%
\begin{tabular}{@{}lllccccccc@{}}
\toprule
Paper & Detectors attacked & Pipeline stage & WB & TR & UAP & NES & Keep & DEC & Other \\
\midrule
\multicolumn{10}{@{}l}{\emph{Video detectors}}\\
Neekhara \etal~\cite{neekhara2021adversarial} & face, frame-level & EOT (crop, resize) & \cmark & \cmark & \cmark & & & & \\
Hussain \etal~\cite{hussain2021adversarial} & face, frame + 3D CNN & EOT proxies; codec after & \cmark & & & \cmark & & & \\
Hussain \etal~\cite{hussain2022exposing} & face, frame + 3D CNN & EOT proxies; codec after & \cmark & \cmark & \cmark & \cmark & & & \\
Shahriyar \& Wright~\cite{shahriyar2022evaluating} & face, CNN+LSTM & -- & \cmark & \cmark & & & & & \\
PhaseForensics~\cite{prashnani2025generalizable} & face, phase motion & not attacked & & & & \cmark & & & \\
Pinhasov \etal~\cite{pinhasov2024xai} & face, frame-level & H.264 input, not attacked & \cmark & & & \cmark & \cmark & & \\
SpInShield$^\dagger$~\cite{gu2026exposing} & face, spatiotemporal & codec benign only & \cmark$^{*}$ & & & & & & \cmark \\
Lachner \emph{et al.}$^\ddagger$~\cite{lachner2026injecting} & generated, 3D CNN, ViT & H.264 coefficients after & \cmark & & & & & & \\
Musso$^\ddagger$~\cite{musso2026benchmarking} & generated, CNN, ViT, flow & -- & \cmark & \cmark & \cmark & & & & \\
\midrule
\multicolumn{10}{@{}l}{\emph{Face-forgery and deepfake image detectors}}\\
Gandhi \& Jain~\cite{gandhi2020adversarial} & CNN (+ DIP defense) & deep image prior (DIP) not attacked & \cmark & \cmark & & & & & \\
Jia \etal~\cite{jia2022exploring} & CNN, frequency & -- & \cmark & \cmark & & & & & \\
Hou \etal~\cite{hou2023evading} & CNN, frequency & -- & \cmark & \cmark & & & & & \\
AADD-2025$^\ddagger$~\cite{battiato2025adversarial} & CNN (2 hidden) & -- & \cmark & \cmark & & & & & \cmark \\
AVA~\cite{meng2024ava} & CNN, frequency, commercial & -- & \cmark & & & \cmark & & & \cmark \\
Sturza \& Preda~\cite{sturza2026evaluating} & CNN, frame-level & -- & \cmark & \cmark & & & \cmark & & \\
Mamede \emph{et al.}$^\dagger$~\cite{mamede2026what} & CNN, transformer & -- & \cmark & \cmark & & & \cmark$^{\S}$ & & \\
\midrule
\multicolumn{10}{@{}l}{\emph{AI-generated image detectors}}\\
Carlini \& Farid~\cite{carlini2020evading} & CNN, frequency & 8-bit/JPEG after & \cmark & \cmark & \cmark & & & & \\
Saberi \etal~\cite{saberi2024robustness} & watermark & substitute model & & \cmark & & & & & \cmark \\
Abdullah \etal~\cite{abdullah2024analysis} & CNN, CLIP & -- & & \cmark & & & & & \cmark \\
De Rosa \etal~\cite{derosa2024exploring} & CNN, CLIP & EOT (compression, resize) & \cmark & \cmark & \cmark & & & & \\
D4~\cite{hooda2024d4} & DCT ensemble & benign post-proc. & & & & & & \cmark & \cmark \\
Diao \etal~\cite{diao2026vulnerabilities} & 17 detectors & JPEG after & \cmark & \cmark & & & & & \cmark \\
Mavali \etal~\cite{mavali2026adversarial} & CLIP, CNN, commercial (HIVE) & JPEG/resize after & \cmark & \cmark & \cmark & \cmark & & & \\
Guo \etal~\cite{guo2026ai} & passive, watermark & -- & \cmark & & & & \cmark & \cmark & \\
Xie \etal~\cite{xie2026take} & CNN, CLIP, API & JPEG as perturbation & \cmark & & & & \cmark & & \cmark \\
TRIM$^\dagger$~\cite{zhang2025adversarially} & CNN, CLIP (+defense) & rand.\ preproc.\ not attacked & \cmark & & & & \cmark & & \cmark \\
Budhkar \etal~\cite{budhkar2026deployment} & CLIP, CNN & differentiable approx. & \cmark & & \cmark & & & & \\
\midrule
\multicolumn{3}{@{}l}{Papers using the family (of 27)} & 23 & 16 & 7 & 6 & 6 & 2 & 9 \\
\bottomrule
\end{tabular}}
\end{table*}

\section{Qualitative Examples}
\label{supp:gallery}

\begin{figure*}[p]
\centering
\includegraphics[width=\textwidth]{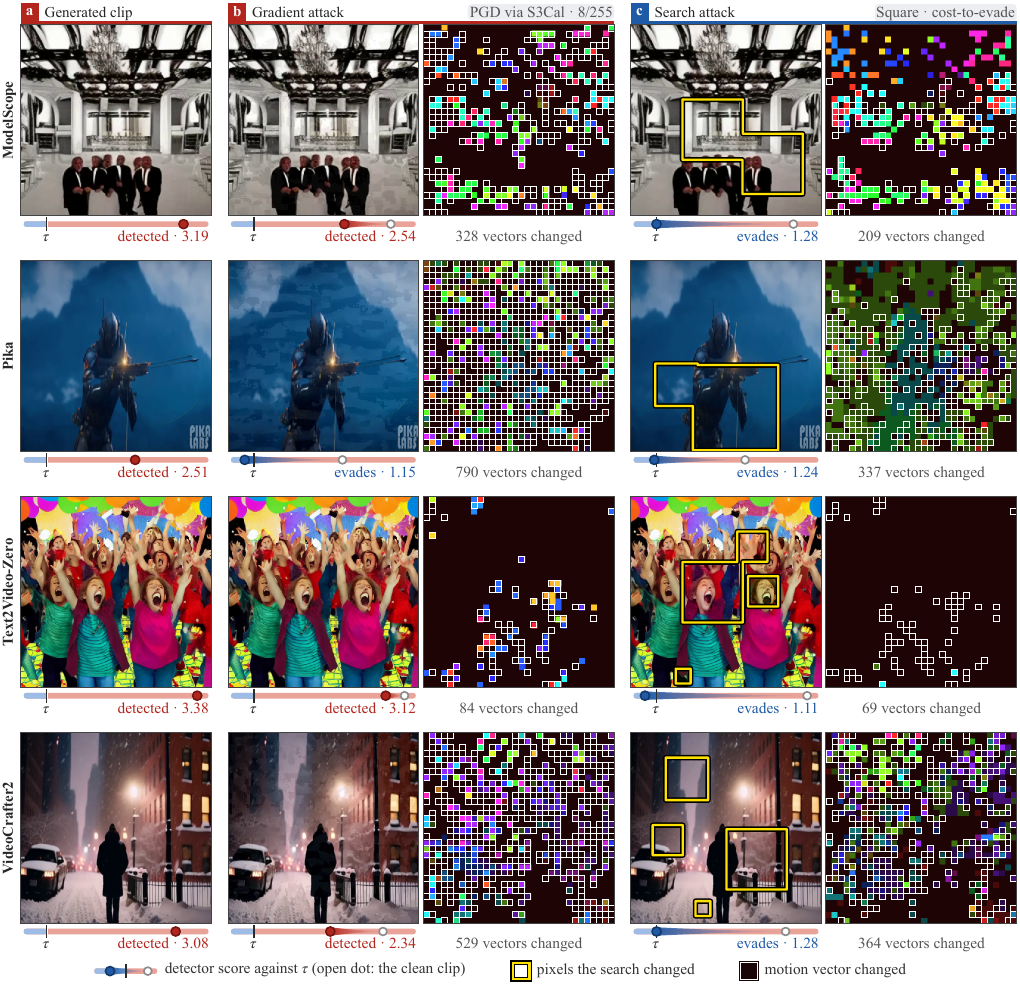}
\caption{\textbf{Qualitative examples on \gvb} (\mvcnn, fold 0, one clip per generator, chosen by the rule of
\cref{supp:gallery}). (a)~The generated clip. (b)~PGD through
S3Cal at $8/255$. (c)~Square at its cost-to-evade, one gray level except on Text2Video-Zero (12
levels). Yellow outlines mark the pixels that Square changed. Each attack is shown next to the motion field of the frame
that Square changed most. White outlines there mark blocks whose motion vector changed. The gauge under each frame
shows the detector's score against its threshold $\tau$, with a trail from the clean score (open dot).}
\label{fig:supp_gallery}
\end{figure*}

\begin{figure*}[p]
\centering
\includegraphics[width=\textwidth,height=0.86\textheight,keepaspectratio]{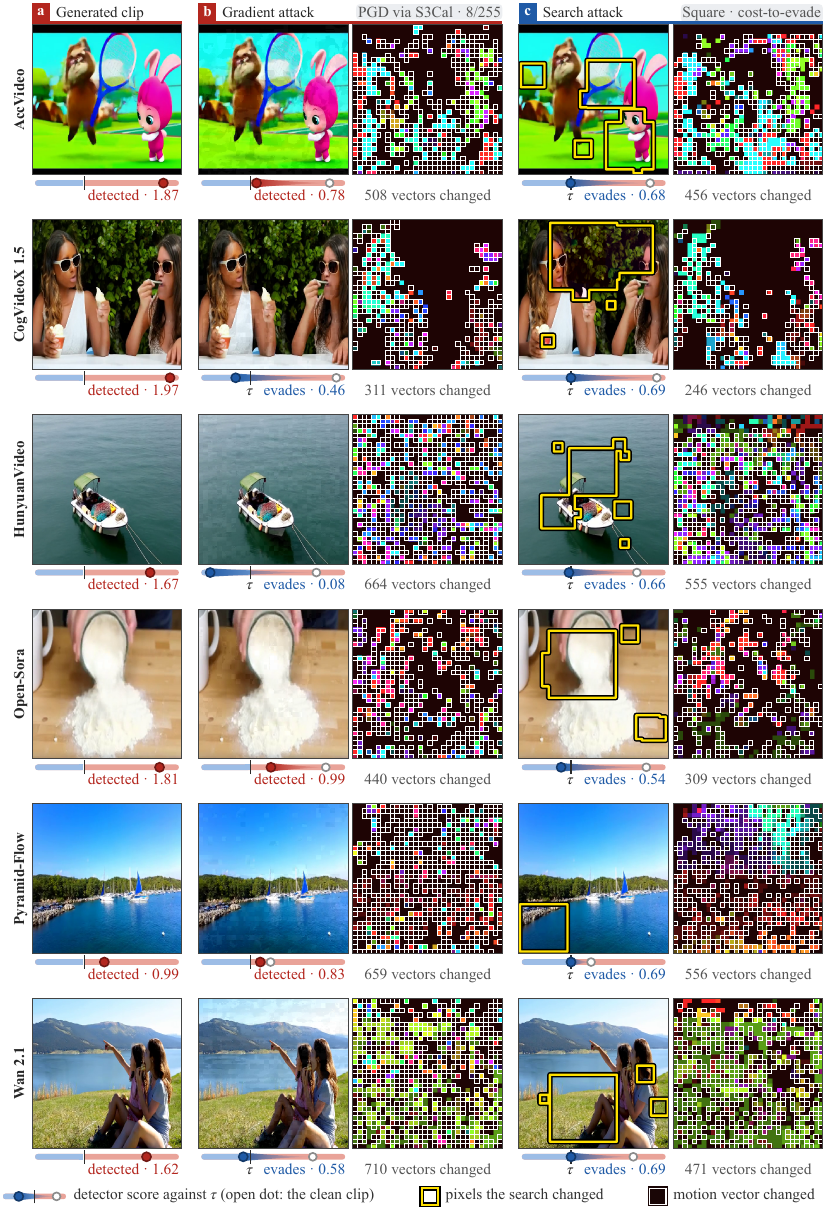}
\caption{\textbf{Qualitative examples on \aigvd}, one clip per generator, as in \cref{fig:supp_gallery}. Square needed 12 gray levels on CogVideoX1.5 and one on the other clips.}
\label{fig:supp_gallery_aigvd}
\end{figure*}

\Cref{fig:supp_gallery,fig:supp_gallery_aigvd} illustrate \cref{sec:phantomsub} with one evasion of \mvcnn per
generator. We fixed the rule for choosing the clips before we calibrated S3. For each generator, we take the clips that Square evades but PGD through the uncalibrated S3 does not evade at
$8/255$. Among them, we show the clip at the median query count.

Square changes a few patches of one frame by one gray level (12 levels on two clips). PGD through S3Cal at $8/255$
adds visible noise, yet on most clips only Square evades. S3Cal has a weak direction
(\cref{sec:slope}), and PGD through it evades one of the four \gvb clips and three of the six \aigvd clips. The evasions are imperceptible in normal viewing, but the motion
field changes visibly. One gray level changes hundreds of motion vectors, including vectors in frames that Square did not touch
(\cref{supp:footprint}).

\section{Compute and Software}
\label{supp:compute}

Experiments ran on two shared clusters with NVIDIA V100 32\,GB and A100 40\,GB GPUs and on CPU nodes. The GPUs ran
gradient attacks and surrogate training and computed the appearance features. The V100s supplied 76\%
of the GPU-hours and the A100s 23\%. The CPU nodes ran encoding, motion-vector parsing, and the
score-based and decision-based attacks.
We list software versions in the code release. We used about 20{,}500 GPU-hours and 92{,}500 CPU core-hours in all runs of the project,
including exploratory, failed, and canceled ones. They are in \url{\GHURL}.

\section{More on Phantom Robustness}
\label{supp:more_phantom}

\para{Proxy coverage.} We run \mvcnn's RAFT proxy with PGD only. On \codecmv, the extra proxies add
checks. S3 alone leaves 8\% and 3\% flagged, against
6\% and 3\% with all three.

Before these runs, we fixed a rule that decides whether \mvcnn counts as showing phantom robustness (\cref{supp:lead}). It
excludes \mvcnn if a calibrated or learned proxy with 1{,}000 checks evades at least 45\% of its \gvb clips with
$z\geq3$. When 68 of the 80 attack runs had finished, S3Cal evaded 46\%, and the rule excluded \mvcnn. On the complete
run it evaded 41\% of 58 clips (95\%
interval 29\% to 53\%), so \mvcnn
counts. The rule's 45\% lies inside this interval. Whether a stronger gradient evaluation removes \mvcnn's phantom is
thus within sampling error, and we call it marginal.

\Cref{tab:supp_folds} replicates the gradient evaluation and all attacks on folds 1--4.

\begin{table}[tbp]
\centering
\caption{\textbf{Replication on folds 1--4} ($1/255$, \gvb unless marked), under grad.\ and all attacks.
On \streammv, all is PGD and APGD through RAFT, their random twins, Square, and SimBA. On \codecmv, grad.\ uses S3
alone.}
\label{tab:supp_folds}
\footnotesize
\setlength{\tabcolsep}{4pt}
\begin{tabular}{@{}l cc cc cc cc@{}}
\toprule
& \multicolumn{2}{c}{fold 1} & \multicolumn{2}{c}{fold 2} & \multicolumn{2}{c}{fold 3} & \multicolumn{2}{c}{fold 4} \\
\cmidrule(lr){2-3}\cmidrule(lr){4-5}\cmidrule(lr){6-7}\cmidrule(lr){8-9}
Pipeline & grad. & all & grad. & all & grad. & all & grad. & all \\
\midrule
\flowts & 0\% & 0\% & 0\% & 0\% & 0\% & 0\% & 0\% & 0\% \\
\restrav & 0\% & 0\% & 0\% & 0\% & 0\% & 0\% & 0\% & 0\% \\
\codecmv & 20\% & 8\% & 23\% & 7\% & 22\% & 5\% & 20\% & 4\% \\
\streammv & 60\% & 10\% & 66\% & 12\% & 64\% & 14\% & 74\% & 18\% \\
\streammv\ (\aigvd) & 32\% & 0\% & 32\% & 0\% & 37\% & 2\% & 20\% & 2\% \\
\bottomrule
\end{tabular}
\end{table}

\section{Details of the Model and the Proxies}
\label{supp:model_details}
\label{supp:prereg_tab}

\para{What the model assumes.} Applying \cref{prop:lottery} to a real attack takes four assumptions. First, the checks
behave as independent draws. Almost all logged checks land on distinct clips, with scores as uncorrelated as
random draws (\cref{supp:checks}). Second, the attack moves whether or not a step lowered the score. Third, every check has the shift of one step. This fails for a large direction, whose 90\% interval over clips
lies above 1, because PGD compounds it over its steps. The model therefore covers only attacks along a fixed proxy
whose direction is not this large. Fourth, attack and twin share the noise distribution, so that heavy tails cancel. Smooth
perturbations break this, because they spread the score more than the dense twin does (\cref{supp:law_cells}).

We also fixed 20 predictions before their attacks ran (\cref{tab:supp_prereg}). Within the model's
scope, 11 of 12 held. On the 6 that tell the model from
predicting $\Delta z_{50}=0$, 2 on \codecmv and the dose series of \cref{tab:supp_dose}, the model passed
5 and the null 3. We froze our first 6 predictions, on
\streammv, with a tolerance of $\pm0.8$ in $z_{50}$ written in our plan, and all later ones with $\pm0.5$, the band of
\cref{fig:lottery}d. We score each with its own tolerance. Within $\pm0.5$, the 6 still hold on all
100 clips (largest deviation 0.33, and 0.51 on the clips of runs not yet
started).

\para{The budget.} The budget enters the model through $\sigma_A$, $s$, and $n$. For motion vectors,
$\sigma_4/\sigma_1$ is only 1.03 to 1.14, against 2.17 for \flowts
(\cref{tab:pipelines}), so each realized check gains little from a larger budget. A gradient evaluation still evades more
at larger budgets, because sweeping the budgets upward adds checks. On \streammv's \gvb clips
it leaves 50\%, 39\%, and 30\% flagged at
$1/255$, $4/255$, and $8/255$, against 0\% under all attacks at $8/255$.

\Cref{tab:supp_dose} gives the dose-response test, and \cref{tab:supp_directions} lists every proxy that we built for the motion-vector detectors with its shift, direction, and depth beyond the twin.

\begin{table}[tbp]
\centering
\caption{\textbf{The dose-response test} (fold~0, $1/255$). The shift $s(w)$ of a blend with gradient
weight $w$ predicts the observed $\Delta z_{50}$ over $w=0$ (with its 90\% interval). Held means within $\pm0.5$, and
$\geq$15 marks values beyond 15.}
\label{tab:supp_dose}
\scriptsize
\setlength{\tabcolsep}{3pt}
\begin{tabular}{@{}lccll@{}}
\toprule
$w$ & $s(w)$ & $\Delta z_{50}$ & [90\% interval] & held \\
\midrule
\multicolumn{5}{@{}l}{\emph{\mvcnn, \aigvd, S3Cal}} \\
0.10 & 0.0 & 0.1 & [$-$0.2, 0.3] & held \\
0.20 & 0.2 & 0.6 & [0.2, 1.0] & held \\
0.30 & 0.5 & 0.8 & [0.3, 1.4] & held \\
0.40 & 0.8 & 0.9 & [0.4, 1.4] & held \\
\midrule
\multicolumn{5}{@{}l}{\emph{\flowts, \gvb, exact gradient}} \\
0.03 & 4.8 & 9.0 & [5.5, 11.7] & missed \\
0.07 & 6.4 & $\geq$15 & [$\geq$15, $\geq$15] & missed \\
0.12 & 8.0 & $\geq$15 & [$\geq$15, $\geq$15] & missed \\
0.20 & 9.9 & $\geq$15 & [$\geq$15, $\geq$15] & missed \\
\bottomrule
\end{tabular}
\end{table}

\begin{table}[tbp]
\centering
\caption{\textbf{Every proxy we built} for the motion-vector detectors ($1/255$, units of $\sigma$).
Here $\Delta z_{50}$ is for PGD with 10 checks, or NES with its own 19. NES has no fixed direction (n/a). The label n.i.\ marks a depth
not identified because almost no clip or every clip evades.}
\label{tab:supp_directions}
\footnotesize
\setlength{\tabcolsep}{3.2pt}
\begin{tabular}{@{}lcccccc@{}}
\toprule
& \multicolumn{2}{c}{shift $s$} & \multicolumn{2}{c}{direction} & \multicolumn{2}{c}{$\Delta z_{50}$} \\
\cmidrule(lr){2-3}\cmidrule(lr){4-5}\cmidrule(lr){6-7}
Proxy & GVB & AIGVD & GVB & AIGVD & GVB & AIGVD \\
\midrule
\multicolumn{7}{@{}l}{\emph{\streammv}} \\
RAFT (main) & 0.0 & 0.1 & 0.05 & 0.07 & 0.1 & $-$0.2 \\
\quad negated & $-$0.2 & $-$0.1 & $-$0.05 & $-$0.07 & 0.2 & 0.0 \\
block matching & 0.3 & $-$0.3 & $-$0.07 & $-$0.02 & 0.0 & $-$0.2 \\
surrogate & $-$0.1 & 0.0 & $-$0.13 & 0.06 & $-$0.6 & $-$0.6 \\
NES & n/a & n/a & n/a & n/a & 1.3 & 1.2 \\
NES, patches & n/a & n/a & n/a & n/a & n.i. & $-$1.5 \\
\midrule
\multicolumn{7}{@{}l}{\emph{\codecmv}} \\
S3 (main) & 0.8 & $-$0.1 & 0.21 & $-$0.14 & 0.7 & $-$0.1 \\
\quad negated & 0.3 & 0.3 & $-$0.21 & 0.14 & 0.5 & $-$0.4 \\
S1 (learned) & $-$0.1 & $-$0.2 & $-$0.07 & 0.06 & 1.5 & $-$0.1 \\
S2 (learned) & 1.3 & 0.4 & 0.22 & 0.10 & 1.7 & $-$0.2 \\
NES & n/a & n/a & n/a & n/a & 0.6 & 0.4 \\
\midrule
\multicolumn{7}{@{}l}{\emph{\mvcnn}} \\
S3 & $-$0.9 & 0.8 & $-$0.37 & $-$0.16 & $-$1.6 & 0.8 \\
S3Cal (main) & 0.1 & 2.0 & 0.40 & 0.75 & $-$0.3 & 2.2 \\
\quad negated & $-$1.0 & 0.3 & $-$0.40 & $-$0.75 & $-$1.3 & $-$2.1 \\
RAFT & $-$0.4 & 1.0 & 0.12 & 0.21 & $-$1.3 & 0.9 \\
surrogate & $-$0.2 & 0.5 & 0.02 & 0.16 & $-$0.5 & $-$0.2 \\
NES & n/a & n/a & n/a & n/a & $-$0.4 & 1.4 \\
\midrule
\multicolumn{7}{@{}l}{\emph{\mvmob}} \\
S3 & $-$0.7 & 1.1 & $-$0.07 & 0.08 & n.i. & 1.1 \\
S3Cal (main) & $-$0.5 & 1.3 & 0.14 & 0.18 & n.i. & 1.2 \\
RAFT & $-$0.6 & 0.8 & $-$0.04 & $-$0.05 & n.i. & 1.6 \\
NES & n/a & n/a & n/a & n/a & n.i. & 3.8 \\
\bottomrule
\end{tabular}
\end{table}

\para{The direction is likely lost where the signal changes domain.} A search changes many small patches, and the stream
carries their effect to later frames. In the frame of \cref{fig:teaser}e, which Square left untouched, more than a third
of \streammv's accumulated motion vectors changed. A single patch, by contrast, changes vectors only near itself under
MPEG-4 Part~2, whereas H.264 also changes vectors before it and in earlier frames (\cref{fig:supp_footprint}). H.264
spreads a patch's effect as widely in \cliph as in \codecmv, yet \cliph keeps a direction (\cref{supp:mechanism}). The
spread therefore appears not to decide whether a pipeline keeps a direction. In our pipelines, only
codecs that decode back to pixels pass the pixel-space gradient through.

\para{Through H.264, proposals do not add up.} H.264's motion search starts from neighboring vectors and earlier frames, and
its bit allocation (rate control) couples all decisions. One $\pm1$-level patch therefore changes a median of
267 vectors over 6 frames (\cref{fig:supp_footprint}). One joint step along the
100 best proposals achieves only 0.007 of their summed drop on \codecmv and
0.006 on \mvcnn (\cref{fig:mechanism}c, \cref{supp:keep}).

\begin{table}[tbp]
\centering
\caption{\textbf{Predictions fixed before the attacks} on \streammv's \gvb clips ($1/255$). Held means
within $\pm0.8$ of the predicted $z_{50}$, or beyond 6 for Square, whose rate was not predicted (dash). The last column
uses the 85 clips of runs not yet started at the freeze.}
\label{tab:supp_prereg}
\scriptsize
\setlength{\tabcolsep}{2.2pt}
\begin{tabular}{@{}lcccccc@{}}
\toprule
& \multicolumn{2}{c}{evaded, all} & \multicolumn{3}{c}{$z_{50}$} & $z_{50}$ \\
\cmidrule(lr){2-3}\cmidrule(lr){4-6}
Attack & pred. & obs. & pred. & obs. & held & 17 runs \\
\midrule
PGD, RAFT proxy & 19\% & 14\% & 1.40 & 1.08 & yes & 0.98 \\
PGD, negated proxy & 19\% & 15\% & 1.42 & 1.12 & yes & 1.10 \\
APGD, RAFT proxy & 29\% & 26\% & 2.11 & 2.01 & yes & 2.05 \\
PGD, 1{,}000 checks & 41\% & 42\% & 3.10 & 3.40 & yes & 3.40 \\
PGD, random directions & 19\% & 17\% & 1.41 & 1.31 & yes & 1.32 \\
1{,}000 random draws & 41\% & 43\% & 3.11 & 3.44 & yes & 3.62 \\
Square & -- & 87\% & $>6$ & 7.49 & yes & 7.51 \\
\bottomrule
\end{tabular}
\end{table}

\end{document}